\documentclass[12pt,letterpaper]{article}

\usepackage[nodisplayskipstretch]{setspace} 
\usepackage[margin=1in]{geometry}

\usepackage[dvipsnames,svgnames]{xcolor}
\usepackage{amsmath, bbm, amssymb, amsfonts, graphicx, pdflscape, mathtools, amsthm, upgreek,bm,pgfplots,csvsimple,multirow, multicol, booktabs, import, placeins, subcaption}
\usepackage[dont-mess-around]{fnpct} 
\let\originalleft\left
\let\originalright\right
\renewcommand{\left}{\mathopen{}\mathclose\bgroup\originalleft}
\renewcommand{\right}{\aftergroup\egroup\originalright}

\usepackage{etoolbox}
\newcommand{\zerodisplayskips}{%
  \setlength{\abovedisplayskip}{1.5ex}%
  \setlength{\belowdisplayskip}{1.5ex}%
  \setlength{\abovedisplayshortskip}{1.5ex}%
  \setlength{\belowdisplayshortskip}{1.5ex}}
\appto{\normalsize}{\zerodisplayskips}
\appto{\small}{\zerodisplayskips}
\appto{\footnotesize}{\zerodisplayskips}

\usepackage{tikz}
\usetikzlibrary{shapes.geometric, arrows, fit, positioning}
\usepackage[multiple]{footmisc}
\usepackage{verbatim}
\usepackage[notlof,notlot,nottoc]{tocbibind}
\usepackage{microtype}

\usepackage{amsfonts}
\usepackage{amssymb}
\usepackage[T1]{fontenc}
\usepackage[utf8]{inputenc}

\usepackage[backend=biber,sorting=ynt,style=authoryear-comp,giveninits=true,maxbibnames=9,citetracker=true,maxcitenames=2,uniquename=false,uniquelist=false,natbib,isbn=false,doi=false,url=false,eprint=false]{biblatex}
\DeclareFieldFormat{pages}{#1} 
\renewbibmacro{in:}{} 

\usepackage{verbatim}
\usepackage{accents}
\newcommand{\ubar}[1]{\underaccent{\bar}{#1}}

\usepackage{needspace}

\usepackage{comment}
\usepackage{enumitem}
    \setlist[itemize]{noitemsep,nolistsep}
    \setlist[enumerate,1]{noitemsep,nolistsep,label=(\arabic*)}
    \setlist[enumerate,2]{noitemsep,nolistsep,label=(\alph*)}
    \setlist[enumerate,3]{noitemsep,nolistsep,label=(\roman*)}
\usepackage{tocvsec2}
\usepackage{threeparttable}
\usepackage[page,title,toc]{appendix}
\usetikzlibrary{calc, cd}
\setlist{noitemsep, topsep=0pt}
\usepackage[skip = 10pt]{caption}
\allowdisplaybreaks[1]
\allowdisplaybreaks[1]

\usepackage{titlesec}
\titleformat{\section}{\centering\normalfont\scshape}{\thesection.}{1em}{}
\titleformat{\subsection}{\centering\normalfont\itshape}{\thesubsection.}{1em}{}
\titleformat{\subsubsection}{\normalfont}{\thesubsubsection.}{1em}{}
\titlespacing*{\subsection}{0em}{1em}{0.5em}
\titlespacing*{\subsubsection}{0em}{1em}{0.5em}

\makeatletter
\renewcommand{\paragraph}{%
	\@startsection{paragraph}{4}%
	{\z@}{1.5ex \@plus 1ex \@minus .2ex}{-0.7em}%
	{\normalfont\normalsize\bfseries}%
}
\makeatother

\definecolor{clemson-orange}{RGB}{234,106,32}\definecolor{chicago-maroon}{RGB}{128,0,0}\definecolor{northwestern-purple}{RGB}{82,0,99}
\definecolor{cornell-red}{RGB}{179,27,27}
\definecolor{sauder-green}{RGB}{171,180,0}\definecolor{gray}{RGB}{192,192,192}\definecolor{lawngreen}{RGB}{0,250,154}
\definecolor{Blue}{RGB}{86,180,233}
\definecolor{Orange}{RGB}{230,159,0}
\definecolor{Green}{RGB}{0,158,115}
\definecolor{GmailBlue}{RGB}{42, 93, 176} 
\usepackage[
	colorlinks=true,
        citecolor=GmailBlue,
	linkcolor=GmailBlue,
	urlcolor =GmailBlue,
]{hyperref}

\usepackage{pgfplots}
\usepgfplotslibrary{groupplots,colorbrewer}
\pgfplotsset{compat=newest}
\pgfplotsset{cycle list/Set1}
\usepackage{tikz}
\usetikzlibrary{matrix,calc,shapes,arrows.meta,positioning}
\tikzset{
    vertex/.style = {shape=circle,draw, minimum size = 1.8em, inner sep = 0pt},
    edge/.style = {->,> = latex}
}

\usepackage[capitalize,noabbrev,nameinlink]{cleveref}

\theoremstyle{plain}
  \newtheorem{theorem}{Theorem}
  \newtheorem{lemma}{Lemma}
  \newtheorem{proposition}{Proposition}
  \newtheorem{corollary}{Corollary}

\theoremstyle{definition}
  \newtheorem{assumption}{Assumption}

  \newtheorem{example}{Example}
  \newtheorem{remark}{Remark}

\theoremstyle{remark}

\crefname{equation}{equation}{equations}
\Crefname{equation}{Equation}{Equations}
\AtBeginEnvironment{appendices}{\crefalias{section}{appendix}}
\AtBeginEnvironment{appendices}{\crefalias{subsection}{appendix}}
\AtBeginEnvironment{appendices}{\crefalias{subsubsection}{appendix}}
\crefname{appsec}{appendix}{appendices}
\Crefname{appsec}{Appendix}{Appendices}
\Crefname{appendices}{Appendix}{Appendices}
\crefname{appendices}{appendix}{appendices}
\crefname{assumption}{assumption}{assumptions}
\Crefname{assumption}{Assumption}{Assumptions}
\crefname{condition}{condition}{conditions}
\Crefname{condition}{Condition}{Conditions}
\Crefname{lemma}{Lemma}{Lemmata}
\Crefname{footnote}{Footnote}{Footnotes}
\crefname{footnote}{footnote}{footnotes}

\renewcommand{\phi}{\varphi}

\def\R{\mathbb{R}}

\def\id{\mathrm{id}} 

\DeclareMathOperator*{\argmax}{argmax}

\DeclareMathOperator{\diag}{diag}

\DeclareMathOperator{\sign}{sgn} 

\DeclareMathOperator{\Leb}{Leb}

\DeclareMathOperator{\IC}{IC}

\newcommand{\de}{\mathop{}\!\mathrm{d}}

\newcommand{\budget}{B}
\newcommand{\apply}{\alpha}

\newcommand{\headercref}[2]{\texorpdfstring{\Cref{#2}}{#1 \ref{#2}}}

\title{Optimal Demand-Driven Budgets\thanks{\protect We thank Andy Choi, Nathan Hancart, Stephan Lauermann, Eduardo Perez-Richet, Quitz{\'e} Valenzuela-Stookey, and audiences at Bocconi and the 2026 FSI Como workshop. Both authors acknowledge financial support by the European Research Council (HEUROPE 2022 ADG, GA No. 101055295 – InfoEcoScience).
}}
\author{Marco Ottaviani\thanks{\protect Bocconi University, Department of Economics and IGIER, {\href{mailto:marco.ottaviani@unibocconi.it}{marco.ottaviani@unibocconi.it}}.} \and Justus Preusser\thanks{\protect Bocconi University, Department of Economics and IGIER, {\href{mailto:justus.preusser@unibocconi.it}{justus.preusser@unibocconi.it}}.}}

\hypersetup{
	pdftitle={Optimal Demand-driven Budgets},
	pdfauthor={Marco Ottaviani, Justus Preusser}
}

\begin{document}

\maketitle
 
\begin{abstract}
Non-market resources, such as grants and cash transfers, are often allocated via costly ordeals and noisy evaluation. The demand for such resources, i.e. the number of applicants bearing the ordeal, may be informative about the underlying economic state. We study how the available budget is optimally driven by demand. If the state is public, optimal budgets allow more lenient evaluation when the applicant population is more favorable. If the state is hidden, optimal budgets screen agents via their heterogeneous beliefs about the endogenous demand. In both cases, optimal budgets are super-proportional, i.e. the budget-per-applicant increases in aggregate demand. 
\end{abstract}

\section{Introduction}
How does the supply of nonmarket resources, such as research grants, unemployment insurance, or cash transfers, optimally depend on the demand for such resources?
These resources are not allocated on the basis of prices but, frequently, using costly ordeals and evaluations.\footnote{For empirical work on noisy evaluations and targeting via costly ordeals in the context of allocating social aid, see e.g. \citet{kleven2011transfer}, \citet{alatas2012targeting}, \citet{alatas2016self}, and \citet{hanna2018universal}. In the context of science funding, see e.g. \citet{myers2024tradeoffscompetitiongrantcontests} and references therein for survey evidence on the costs of applying for grants.}
In practice, the available resource budget is also tied to demand, i.e. the number of agents who choose to bear the ordeal.
For example, a scientific funding institution may interpret a large number of proposals from a given field as suggesting a high breakthrough probability in that field and, therefore, approves a higher budget. Likewise, a policymaker deciding on unemployment insurance duration or the scope of cash transfers may interpret a large volume of applications to indicate a rise in unemployment or worsening economic prospects.
The signal contained in the demand informs about economic conditions affecting all individuals, in contrast to signals about individuals.

At a first glance, tying the budget to demand may seem to ensure that more resources are allocated when economic conditions favor allocation, e.g. when the probability of a scientific breakthrough or the unemployment rate are high.
However, this intuition is incomplete: a positive shock can leave both applications and funding unchanged. We next illustrate this phenomenon for a practical, intuitive rule: setting the budget proportionally to applications to ensure that, say, two out of three applicants receive funding no matter how many apply. 

\begin{example}\label{example:intro}
    Consider a scientific field, consisting of a unit mass of agents with heterogeneous projects.
    Each agent seeks funding from an evaluator, who only wishes to select the best projects.
    Formally, each agent privately knows the merit $\theta\in\mathbb{R}$ of their project, distributed standard normally.
    The evaluator's payoff from funding a type $\theta$ agent equals $\theta$, while the agent's payoff from funding equals $1$.
    To become eligible for funding, an agent must apply at a cost $c$, capturing the cost of writing a proposal and filling out forms. Here, let $c$ be uniformly distributed on $[0, 1]$. 
    For each applicant, the evaluator sees a signal $x = \theta + \varepsilon$ about merit, where $\varepsilon$ is independent standard normal noise.
    
    The evaluator's available budget is given by a proportional rule: there is funding for two out of three applicants. That is, if the mass of applicants is $m$, the budget is $\frac{2}{3}m$.    
    
    In this example, the evaluator will simply exhaust the budget by funding all applicants whose signal lies above a standard $\hat{x}$. 
    For a type $\theta$ agent, the funding probability thus equals:
    \begin{equation*}
        \mathbb{P}(\theta+\varepsilon\geq \hat{x})=\Phi(\theta-\hat{x}),
    \end{equation*}
    where $\Phi$ is the CDF of the standard normal distribution.
    The agent applies if this probability exceeds their application cost.
    Since costs are uniform on $[0,1]$, the fraction of agents of type $\theta$ who apply is also $\Phi(\theta-\hat{x})$.
    Of those who apply, a fraction $\Phi(\theta-\hat{x})$ receive funding. So, the fraction of all type $\theta$ agents who are ultimately funded is $\Phi(\theta-\hat{x})^2$.

    Here, there is an equilibrium with standard $\hat{x} = 0$.\footnote{The only other equilibrium is that no agent applies. Thus, the equilibrium described here is the only non-trivial equilibrium to consider.}
    That is, the standard $\hat{x}$ induces applications for which $\hat{x}$ itself exhausts the budget.
    Formally, given $\hat{x} = 0$ we calculate
    \begin{equation*}
        \text{Mass of applicants}
            =\int_{\mathbb{R}}\Phi(\theta)\de\Phi(\theta)
            =\frac{1}{2},\qquad
        \text{Spent budget}
            =\int_{\mathbb{R}}\Phi(\theta)^2\de\Phi(\theta)
            =\frac{1}{3}.
    \end{equation*}
    Since half of the agents apply, $m = \frac{1}{2}$, the proportional rule provides a budget of $\frac{2}{3}m=\frac{1}{3}$, exactly financing the spent budget.
    Thus, $\hat{x} = 0$ constitutes an equilibrium.
    
    Now suppose there is a public shock to the economy: merit increases by $\omega > 0$ throughout the field, i.e. an agent whose merit was previously $\theta$ now has merit $\theta + \omega$.

    Basic economic intuition suggests that, since the shock increases the evaluator's payoff from each funded applicant by $\omega$, any optimal budget rule allocates more budget among the agents after the shock. Our main analysis will confirm this intuition.
    In stark contrast, we find that under the proportional rule the budget spent in equilibrium is \emph{invariant} to the shock $\omega$. This is true for any positive value of $\omega$.\footnote{For negative shocks, the evaluator may no longer be willing to spend the entire budget. We handle this case in the general analysis.} 
    
    Indeed, following the shock, we obtain a new equilibrium by raising the standard from $0$ to $\omega$.
    To see this, consider an agent whose type before the shock was $\theta$. Their new type is $\theta + \omega$. 
    If the new standard is $\omega$, this agent is funded with probability $\Phi((\theta + \omega)-\omega) = \Phi(\theta)$.
    That is, raising the standard in lockstep with the shock holds all funding probabilities fixed. 
    Therefore, all application decisions and the spent budget are also held fixed, and we obtain an equilibrium.

    One can modify the example to fit the allocation of a fixed budget across multiple fields. Suppose the share of the budget allocated to each field is proportional to the number of applications in that field. 
    Such a rule is used, for example, by the European Research Council to allocate budgets across separate scientific fields.
    As above, a shock to the merit distribution in one of the fields leaves the entire equilibrium budget allocation unchanged. Thus, the allocation is invariant to the relative merits of the fields.
\end{example}
The example highlights two effects.
On the one hand, favorable economic conditions may indeed induce more applications and, thereby, result in a higher budget.
On the other hand, each agent understands that the other agents, with whom they are competing for the budget, are more likely to be evaluated positively and, therefore, the agent may be less willing to bear the application costs.
The total effect depends on how exactly the budget responds to the endogenous demand.

We therefore study the optimal design of demand-driven budgets when the demand is endogenous and informative about underlying economic conditions. 
We show that optimal budgets respond superproportionally to demand: the budget-per-applicant increases in the number of applicants. 
In contrast, subproportional rules lead to tougher evaluations even when there are more deserving agents and, in certain environments, induce an allocation that is invariant to the underlying economic conditions.
This comparison rests on agents co-ordinating on a favorable equilibrium. When robustness to equilibrium selection is a concern, we can make a case for the proportional rule.
Our broader theoretical contribution is to understand the screening properties of demand-driven budgets.

Our model generalizes the setup from \Cref{example:intro} with regards to the distributions of types, signals, applications costs, and the evaluator's payoffs, and the observability of the shock.
As in the example, a budget rule specifies the budget that the evaluator may allocate as a function of the number of applicants.
We consider both equilibrium outcomes under a fixed rule and the optimal design of a rule from the evaluator's perspective.

The underlying economic conditions, about which applications may be informative, are captured by a state that determines the type distribution; in \Cref{example:intro}, this is the shock $\omega$.
In higher states, the type distribution is more favorable in the sense of likelihood ratio dominance, i.e. there are more agents that the evaluator would like to approve, and each agent understands that they are competing against stronger agents.
The state may be revealed by the equilibrium number of applications if this number varies with the state.

In the first part of the paper, the state is public (as in \Cref{example:intro}); in the second part, it is hidden.
A public state captures large-scale events such as a pandemic, following which a grant-funding agency may wish to respond to the disease burden by funding more biomedical research and the government may be more willing to extend unemployment insurance or cash transfer programs.
A hidden state captures subtler fluctuations in the environment that are unobserved by individuals but possibly revealed by aggregate behavior. 
For example, research trends become apparent when observing all applications in a field, while a rise in unemployment is indicated by the volume of applications for unemployment insurance.

The budget implicitly lets the evaluator (partially) commit to an allocation rule, namely by preventing the evaluator from approving those agents who, while desirable to approve ex interim, can be induced to apply only by lowering the evaluation standards for all agents.
With this partial commitment in mind, we can distinguish two roles of the budget.
First, the budget has a purely allocative role. When the endogenous application behavior happens to reveal the state and thereby makes the budget state-contingent, the budget allows the evaluator to be more lenient in states in which the type distribution is more favorable and agents know they face stronger competition. 
Second, the budget has a screening role when agents have heterogeneous beliefs about the pool of agents. Namely, by providing enough budget such that high application numbers lead to more lenient evaluation, the budget rule incentivizes those types to apply that expect to face a tougher competition.
The public-state environment isolates the budget's allocative role. With a hidden state, agents have heterogeneous beliefs about the budget and, therefore, the budget also has a screening role.

\paragraph{Public state.} Here, equilibria take simple forms. 
The evaluator approves each applicant for whom the evaluator's signal exceeds an evaluation standard. 
This approval rule implies that higher types enjoy higher approval probabilities.
The evaluation standard depends on the budget rule and the realized public state.

We first show that all optimal budget rules induce evaluation standards that decrease in the state, under natural regularity conditions (\Cref{prop:optimal_cs}). Lowering the standard unambiguously increases each type's approval probability.
When the state is high, this increase is more likely to affect the agents that the evaluator wishes to approve. As a result, when the state is high, optimal evaluation standards are lower.
Given that optimal standards decrease in the state, applications are also higher in high states, making the budget effectively state-contingent. 
In fact, under natural conditions, the supporting budget must be superproportional (\Cref{cor:baseline_superprop_optimum}).

When the optimal spent budget is superproportional, we immediately conclude that subproportional budgets cannot generally be optimal. To provide a contrasting perspective, we then study equilibria under subproportional budget rules (\Cref{prop:subprop_cs}). For a fixed evaluation standard, a higher state raises the average approval probability since higher types, who are more likely to pass the standard, become relatively more likely. But a subproportional rule does not provide a higher budget per applicant as applications increase. We show that, in order to keep the budget constraint intact, the evaluation standard becomes more stringent, i.e. it increases in the state, which is exactly opposite to the optimal response. When signals and states are additive (as in \Cref{example:intro}), the spent budget is in fact invariant to the state whenever the budget is spent in equilibrium.

So far, the results appear to undermine the case for the proportional rule, despite its intuitive appeal and practical use.
The comparison so far, however, relies on favorable equilibrium selection.
When signals and states are additive, every budget rule supporting an optimal equilibrium also admits a continuum of other equilibria (\Cref{prop:uncountably_many_eq}), whereas each (sub)proportional rule induces a unique equilibrium with positive participation.
If the evaluator expects equilibria to be selected adversely, proportional or fixed budgets emerge as optimal (\Cref{prop:adverse_optimality}).
The proportional rule's lack of responsiveness illustrated above can therefore be understood as the price of robustness to equilibrium selection.

\paragraph{Hidden state.} Agents now have heterogeneous beliefs along two dimensions: the evaluation signal (as before) and the state. The state, in turn, affects the type distribution among the other agents and, thereby, the available budget through those agents' applications. As a key implication, agents now have heterogeneous beliefs about the available budget. 

For suboptimal budget rules, this belief heterogeneity can disrupt monotone application incentives. 
For example, if the budget is fixed independent of the application number and higher types are more likely to apply, then more agents will apply in higher states, requiring the evaluator to set a more stringent evaluation standard to meet the fixed budget.
But then high types may a expect lower approval probability precisely because they assign more weight to high states where the evaluation standard is stringent (\Cref{example:adverse_beliefs}).

Given agents' belief heterogeneity, the demand-driven budget becomes a screening device. Our main result for the hidden-state case (\Cref{thm:aggregate_uncertainty_equilibrium}) is that there is an optimal budget rule and equilibrium with the following structure. The budget is superproportional. High agent-types are more likely to apply. In high states, there are more applications and these induce a lower evaluation standard. To understand the incentives, note that if higher types are more likely to apply, then a high application number indicates a more favorable state. The evaluator is then more willing to lower the evaluation standard, which is feasible under the superproportional budget. Anticipating these standards, an agent expects a more lenient standard when many others apply, i.e. when the state is higher. Since higher types assign higher probability to higher states, higher types expect a higher approval probability. Thus, the monotone application strategy is justified, closing the circle of best replies.
The main difficulty is to show that this equilibrium structure is optimal among all equilibria that are induced by some budget rule and that may have non-monotone applications and evaluation standards.

\paragraph*{Related literature.}
\citet{adda2024grantmaking} develop a model of scientific grant allocation with costly applications, noisy evaluation, and a fixed budget rule.\footnote{\citet{azoulay20224,carnehl2025designing} survey economic problems in grant funding.}
Our public-state model builds on this environment, allowing for heterogeneous application costs and a state that shifts the type distribution. 
Our contribution is to study the optimal design of the budget rule and the responsiveness of subproportional rules. Adda and Ottaviani focus on the effect of evaluation noise on applications.
\citet{azrieli2026exclusion} studies a dynamic version of Adda and Ottaviani's model in which rejected agents are temporarily excluded from reapplying. 
Our policy lever is instead a budget rule that responds to contemporaneous applications. 

In the literature on large contests,\footnote{See e.g. \citet{olszewski2016large,morgan2018ponds,morgan2022limits,azrieli2026success,bolge2026extremepointslargecontests}.} agents exert effort to obtain a prize, while the contest designer seeks to maximize total effort. In our model, the application decision is akin to effort in that it lets the agent obtain a coveted resource. However, the evaluator does not inherently value applications. Instead, applications screen agents and may reveal information about the state.

The idea that costly ordeals can serve as a screening device goes back to \citet{nichols1982targeting}. Recent work studies mechanism design when costly ordeals are the designer's (only) screening instrument.\footnote{See \citet{chakravarty2013optimal,yoon2011optimal,hartline2008optimal,condorelli2012money,dworczak2026allocate,yang2025comparison,yang2025costly}. \citet{hancart2025optimal,alonso2025recruiting} study settings in which agents apply to one of two firms, generating endogenous application costs.}
A related literature on mechanism design without transfers studies how a designer leverages external signals or correlation in the agents' private information.\footnote{See \citet{kattwinkel2020allocation,kattwinkel2023costless,kattwinkel2022mechanisms,silva2024information,pereyra2023optimal,hancart2025optimal,bloch2023selecting,niemeyer2026optimal}.} While we focus on the design of a budget, an extension discusses a mechanism design approach. Our contribution to that literature is to endogenize the set of participating agents.

In work motivated by macroeconomic policy, \citet{angeletos2009policy} study how taxes contingent on aggregate fundamentals and activity can guide the actions taken by a population of agents, e.g. firm investments.\footnote{See also \citet[Section 5.2]{angeletos2023wall}.} In their model, agents hold private information about fundamentals before to acting and, hence, about the behavior of other agents. Angeletos and Pavan show that inducing efficient behavior may require conditioning taxes on aggregate activity. In our hidden-state model, we similarly study a policy contingent on aggregate behavior to guide agents with heterogeneous beliefs about a state and the behavior of other agents. Differently, we explain the structure of optimal rules for allocating nonmarket resources, without taxes or monetary transfers as instruments for steering incentives. Also, in \citet{angeletos2009policy}, the tax can be directly conditioned on (a summary statistic of) the fundamental state. In contrast, in our hidden-state model the budget can only be conditioned on applications. It is a property of optimal budgets and equilibria that applications reveal the state and thereby allow the budget to be effectively state-contingent.

The hidden-state model is more broadly related to work on the feedback effect in financial markets, which studies how decisions respond to the information contained in endogenous aggregate outcomes, e.g. a policymaker's intervention in response to the price of an asset. See \citet{bond2012real,goldstein2023information} for surveys. 
Perhaps closest to us are \citet{valenzuela2024market}, who take a design and implementation approach to such a setting.\footnote{See also \citet[Section 5.1]{kattwinkel2020allocation}, who shows how the management of a firm can commit to a demand schedule in an exogenous, future market to solve an internal allocation problem.}
They study which mappings from underlying states to decisions a designer can implement when the designer can only condition their decision on a price that is determined in a rational expectations equilibrium and that correctly anticipates the designer's decision. Poggi and Valenzuela-Stookey highlight the importance of equilibrium uniqueness and study implementation as well as optimal policies with unique equilibria. In our model, the application number plays the role of the price (the endogenous aggregate). Naturally, in  our nonmarket market setting the economic trade-offs, that shape optimal policies under favorable or adverse equilibrium selection, are quite different from those studied in the aforementioned literature. 

Finally, the hidden-state model shares with \citet{murto2025affiliated} the idea that uncertainty about one's competition can have (advantageous or adverse) effects on the pool of agents participating in a given mechanism. Murto and Välimäki study entry into a fixed common-value auction and note that participation need not be monotonic. We show how in our setting uncertainty about one's competition can be used to help screen the agents, and we find that optimal rules induce monotone participation incentives.

\section{Public state}\label{sec:public_state}
In this section, we set up and analyze the model with a public state. We turn to the hidden state case in \Cref{sec:hidden_state}.
\subsection{Setup}
\paragraph*{Environment.}
There are an evaluator and a unit mass of agents.
The evaluator can allocate a good among the agents, who each desire at most one unit.
An agent gets a payoff of $1$ from being allocated, and a payoff of $0$ from not being allocated.

To become eligible for a good, an agent must apply, which entails a privately known cost $c \in C = [0, 1]$. Costs are independent across agents and drawn from a distribution $H$ with a strictly positive density on $[0, 1]$. Since the benefit of receiving the good is normalized to one, one may interpret $c$ as the cost-benefit ratio. In particular, the model also captures situations where the benefit is privately known.

The mass of available goods is described by a budget $\budget\colon [0, 1]\to [0, 1]$ that specifies for each application number $m\in [0, 1]$ the available mass of goods $\budget(m)$.

Each agent has a private type $\theta \in \Theta = [\ubar{\theta}, \bar{\theta}]$ whose distribution depends on the realization $\omega\in \Omega = [\ubar{\omega}, \bar{\omega}]$ of a state.
For now, the state is public.
The joint distribution of types and states is given by a continuous, strictly positive, strictly logsupermodular density $g$.

For each applicant, the evaluator observes the realization of a signal $x\in X = [\ubar{x}, \bar{x}]$. 
Conditional on applicant type $\theta$ and state $\omega$, the signal is drawn according to a continuous, strictly positive, strictly logsupermodular density $f(\cdot\mid\theta)$.
Notice that the signal is independent of the state $\omega$ conditional on the type $\theta$.
We often write $\bar{F}(\cdot\mid\theta) = 1 - F(\cdot\mid\theta)$ for the survival function. 

The log-supermodularity assumptions on $g$ and $f$ capture that in higher states there are more high types, and high types are more likely to generate a high evaluation signal.

The evaluator gets a payoff of $u(\theta, x, \omega) \in \mathbb{R}$ when allocating to a type $\theta$ agent with signal realization $x$ and when the state is $\omega$, and a payoff of $0$ when not allocating in this event.
The payoff $u(\theta, x, \omega)$ may be negative, reflecting opportunity costs of using the resource.
Moreover, $u$ is increasing in all arguments, and strictly increasing in the type $\theta$.\footnote{Throughout the paper, ``increasing'' means ``weakly increasing.''}
Further ahead, we describe some other regularity conditions on $u$ and the various distributions. 

\paragraph*{Timing and equilibrium.}
Fix a budget rule $\budget$.
First, the public state realizes.
Next, agents simultaneously choose whether to apply, privately knowing their application costs and types (and the public state).
Finally, the evaluator draws a signal for each applicant and distributes the available goods $\budget(m)$ among the agents, where $m$ is the realized application number.

For the agents, an \emph{application strategy} is a measurable function $\apply\colon C\times \Theta\times\Omega \to [0, 1]$, specifying an application probability for each cost, type, and state.
For the evaluator, an \emph{allocation} is a measurable function $q\colon X\times \Omega\to [0, 1]$, specifying an allocation probability for each signal and state.
Agents apply to maximize their allocation probability net of application costs.
Thus, the application strategy $\apply$ is a \emph{best reply to $q$ given $\budget$} if, for all $c\in C$, $\theta\in\Theta$, and $\omega\in\Omega$,\footnote{Bold letters denote random variables.}
\begin{equation*}
    \apply(c, \theta, \omega) \in\argmax_{\tilde{\apply}\in [0, 1]}
    \tilde{\apply} 
    \mathbb{E}_{\bm{x}}[q(\bm{x}, \omega) - c\mid \theta, \omega]
    .
\end{equation*}
To describe the evaluator's best reply, we first describe feasibility.
In state $\omega$, the induced application number and the spent budget, respectively, are given by
\begin{equation*}
    m(\apply, q, \omega) = \mathbb{E}_{\bm{c}, \bm{\theta}}[\apply(\bm{c}, \bm{\theta}, \omega)\mid\omega]
    \quad\mbox{and}\quad
    b(\apply, q, \omega) = \mathbb{E}_{\bm{c}, \bm{\theta}, \bm{x}}[\apply(\bm{c}, \bm{\theta}, \omega)q(\bm{x}, \omega)\mid\omega].
\end{equation*}
Budget feasibility means that, for all $\omega\in\Omega$,
\begin{equation}\label{eq:feasibility}
    \tag{F}
    \underbrace{b(\apply, q, \omega)}_{\mbox{allocated mass}} \leq \underbrace{B(m(\apply, q, \omega))}_{\mbox{available mass}}
    .
\end{equation}
The evaluator's expected utility is given by
\begin{equation*}
    U(\apply, q) = \mathbb{E}_{\bm{c}, \bm{\theta}, \bm{x}, \bm{\omega}}[u(\bm{\theta}, \bm{x}, \bm{\omega}) \apply(\bm{c}, \bm{\theta}, \bm{\omega}) q(\bm{x}, \bm{\omega})]
    .
\end{equation*}
The allocation $q$ is a \emph{best reply to $\apply$ given $\budget$} if it maximizes $U(\apply, \cdot)$ subject to \eqref{eq:feasibility}.
The pair $(\apply, q)$ is an \emph{equilibrium given $\budget$} if $q$ and $\apply$ are mutual best replies given $\budget$, and $(\apply, q)$ is an \emph{equilibrium} if it is an equilibrium for at least one $\budget$.
Let $\mathcal{E}$ be the set of equilibria.
Say $(\apply, q) \in \mathcal{E}$ is \emph{optimal} if it maximizes the evaluator's utility $U$ across $\mathcal{E}$.
In the appendix, we show existence.
This optimality notion assumes that the equilibrium is selected favorably for the evaluator, a point to which we return in \Cref{sec:public_state:multiplicity}.

For every budget $\budget$, it is an equilibrium for no agent to apply and the evaluator to reject with certainty.
Let us say an equilibrium is \emph{non-trivial} if in all states $\omega$ a non-zero set of agents apply, i.e. $\apply(\cdot, \cdot, \omega)$ does not equal zero almost everywhere. 

\paragraph*{Evaluation standards.}
As a preliminary result, we observe that the evaluator allocates to all agents with a signal above a state-dependent \emph{evaluation standard} $\hat{x}(\omega)$.
Formally, given allocation $q$ and measurable $\hat{x} \colon \Omega\to X$, say that $q$ \emph{follows standard} $\hat{x}$ if almost all $x\in X$ and $\omega\in\Omega$ satisfy $q(x, \omega) = \mathbbm{1}_{x \geq \hat{x}(\omega)}$.

The logic is familiar.
Since signals and types are affiliated, and since the evaluator's payoff $u$ is increasing, the evaluator allocates to the agents with the highest signal realizations until either the budget is exhausted or the evaluator's payoff conditional on the signal realization turns negative. 
The following incentive-compatibility constraint is therefore necessary for the standard $\hat{x}(\omega)$ in state $\omega$, provided some agents apply:
\begin{equation}\label{eq:evaluator_IC}
    \tag{IC}
    \mathbb{E}_{\bm{\theta}}[\apply(\bm{\theta}) u(\bm{\theta}, \hat{x}(\omega), \omega) \mid \bm{x} = \hat{x}(\omega), \bm{\omega} = \omega] \geq 0
    .
\end{equation}
That is, the evaluator's payoff conditional on a signal equal to the evaluation standard $\hat{x}(\omega)$ must be weakly positive.

\begin{lemma}\label{lemma:threshold_eq}
    In all non-trivial equilibria, the allocation follows a standard satisfying \eqref{eq:evaluator_IC}.
\end{lemma}

Given standard $\hat{x}$, for a type $\theta \in\Theta$ agent the probability of being allocated in state $\omega\in\Omega$ equals $\bar{F}(\hat{x}(\omega)\mid \theta)$.
Thus, an agent with type $\theta$ and cost $c$ applies if and only if $\bar{F}(\hat{x}(\omega)\mid\theta) \geq c$.\footnote{The tie-breaking is irrelevant since the cost distribution $H$ is continuous.}
Integrating out the costs, the application probability of type $\theta$ in state $\omega$ equals $H(\bar{F}(\hat{x}(\omega)\mid\theta))$.
This probability is increasing in $\theta$ since, by affiliation, $F(\cdot\mid\theta)$ FOSD-increases in $\theta$.

It follows that the application number, spent budget, and the evaluator's expected payoff in state $\omega$, respectively, are given by
\begin{align}\label{eq:restated_eq_objects}
    \begin{aligned}
    m(\hat{x}(\omega), \omega) = &\mathbb{E}_{\bm{\theta}}[H(\bar{F}(\hat{x}(\omega)\mid\bm{\theta})) \mid \omega]
    \\
    b(\hat{x}(\omega), \omega) = &\mathbb{E}_{\bm{\theta}}[H(\bar{F}(\hat{x}(\omega)\mid\bm{\theta})) \bar{F}(\hat{x}(\omega)\mid\bm{\theta}) \mid \omega]
    \\
    U(\hat{x}(\omega), \omega) = &\mathbb{E}_{\bm{\theta}}[u(\bm{\theta}, \bm{x}, \omega) H(\bar{F}(\hat{x}(\omega)\mid\bm{\theta})) \mathbbm{1}_{\bm{x} \geq \hat{x}(\omega)} \mid \omega]
    .
    \end{aligned}
\end{align}
At this stage, we do not know how applications vary with the state, as we have said nothing on how $\hat{x}$ varies with the state.

\paragraph*{Regularity assumptions.}

Some results use additional assumptions on costs, types, and signals.
Here, we state these assumptions and invoke them as needed.

The first assumption concerns the dependence of the evaluator's payoff on the signal.
Given $\theta\in\Theta$, a standard $x\in X$, and state $\omega$, let
\begin{equation*}
    \tilde{u}(\theta, x, \omega) = \mathbb{E}_{\bm{x}}[u(\theta, \bm{x}, \omega)\mid \theta, \bm{x} \geq x]
\end{equation*}
be the evaluator's expected payoff conditional on approving using standard $x$.
\begin{assumption}\label{assumption:regular_interdependence}
    For any state $\omega\in\Omega$ and any two standards $x, x'\in X$, if $x < x'$, then
    \begin{equation}\label{eq:regular_interdependence_difference}
        \theta\mapsto \tilde u(\theta, x, \omega) H(\bar{F}(x\mid\theta)) \bar{F}(x\mid\theta) - \tilde u(\theta,x', \omega) H(\bar{F}(x'\mid\theta)) \bar{F}(x'\mid\theta)
    \end{equation}
    is strictly single-crossing from below.
\end{assumption}
This difference equals the change in the evaluator's payoff from lowering the standard from $x'$ to $x$ (when anticipating type $\theta$'s application incentives). Lowering the standard unambiguously raises the probability of approving type $\theta$. The single-crossing property asserts that this raised probability benefits the evaluator if $\theta$ is sufficiently high. This property is non-obvious from the primitives since the payoff conditional on approving, $\tilde u(\theta, x, \omega)$, is \emph{lower} under the lower standard $x$. Thus, the assumption gives a sense in which the signal must not affect the payoff too much conditional on the type.

\Cref{assumption:regular_interdependence} holds in the important special case in which the evaluator's payoff is pinned down by the type, $u(\theta, x, \omega) = u(\theta)$.
In this case, also $\tilde u(\theta, x, \omega) = u(\theta)$ and the difference of interest simplifies to
\begin{equation*}
    u(\theta)\left(H(\bar{F}(x\mid\theta)) \bar{F}(x\mid\theta) - H(\bar{F}(x'\mid\theta)) \bar{F}(x'\mid\theta) \right),
\end{equation*}
which is strictly single-crossing since $u$ is strictly increasing while the term in parenthesis is strictly positive (since $x < x'$ and $H$ has full support).

The second assumption concerns the agents' application probability.
\begin{assumption}\label{assumption:cost_regularity}
    The application probability $(x, \theta)\mapsto H(\bar{F}(x\mid\theta))$ is logsupermodular.
\end{assumption}
To interpret \Cref{assumption:cost_regularity}, note that decreasing the standard (in some fixed state) from $x^{\prime}$ to $x$ increases the application probability for all types $\theta$, i.e. if $x^{\prime} > x$, then
\begin{equation*}
    \frac{H(\bar{F}(x\mid\theta))}{H(\bar{F}(x^{\prime}\mid\theta))} \geq 1.
\end{equation*}
\Cref{assumption:cost_regularity} asserts that the increase is relatively lower for high types, i.e. if $x^{\prime} > x$ and $\theta^{\prime} > \theta$, then 
\begin{equation*}
    \frac{H(\bar{F}(x\mid\theta))}{H(\bar{F}(x^{\prime}\mid\theta))} \geq \frac{H(\bar{F}(x\mid\theta^{\prime}))}{H(\bar{F}(x^{\prime}\mid\theta^{\prime}))}
    .
\end{equation*}
This assumption is natural in that for any given standard higher types are already more likely to apply than lower types and, hence, reducing the standard tends to have a smaller effect on higher types.
\begin{example}\label{example:conditions_for_lspm_application}
Each of the following implies \Cref{assumption:cost_regularity}.

A sufficient (but not necessary) condition is that $H$ is geometrically concave, i.e. $\ln\circ H\circ \exp$ is concave. Equivalently, $H$ admits a density $h$ such that the elasticity $c h(c) / H(c)$ is weakly decreasing in $c \in (0, 1]$. To establish logsupermodularity, consider the partial derivative:
\begin{equation*}
    \frac{\partial \ln H(\bar{F}(x \mid \theta))}{\partial x} = - \bar{F}(x\mid\theta) \frac{h(\bar{F}(x\mid\theta))}{H(\bar{F}(x\mid\theta))} \frac{f(x\mid\theta)}{\bar{F}(x\mid\theta)}.
\end{equation*}
Logsupermodularity of $f$ implies that $\bar{F}(x\mid\theta)$ increases in $\theta$, so that the elasticity $\bar{F}(x\mid\theta) h(\bar{F}(x\mid\theta)) / H(\bar{F}(x\mid\theta))$ decreases, by geometric concavity. The hazard rate $f(x\mid\theta) / \bar{F}(x\mid\theta)$ decreases in $\theta$, by logsupermodularity of $f$. Thus, $\partial \ln H(\bar{F}(x \mid \theta)) / \partial x$ increases in $\theta$.

Another sufficient condition is that costs are degenerate---$H(c) = \mathbbm{1}_{c \geq c_{0}}$ for some $c_{0} \in (0, 1)$ and all $c\in [0, 1]$---although this is ruled out by our assumption that $H$ has a density. For degenerate costs, logsupermodularity of $H(\bar{F}(x\mid\theta)) = \mathbbm{1}_{\bar{F}(x\mid\theta) \geq c_{0}}$ follows since $\bar{F}(x\mid\theta)$ decreases in $x$ but increases in $\theta$ (by logsupermodularity of $f$).
\end{example}

The next assumption entails that the type density is logconcave, and that the evaluator's signal is a location experiment, i.e. conditional on type $\theta$ the signal is given by $\bm{x} = \theta + \bm{\varepsilon}$ for a random variable $\bm{\varepsilon}$.
\begin{assumption}\label{assumption:additive_logcav}
    In all states $\omega\in\Omega$, the type density $g(\cdot\mid\omega)$ is strictly logconcave.
    Moreover, $X = \mathbb{R}$ and there exists a CDF $\Phi_{X}$ with a strictly positive, strictly logconcave density $\phi_{X}$ on $\mathbb{R}$ such that all $\theta\in\Theta$ and $x\in X$ satisfy $F(x\mid\theta) = \Phi_{X}(x - \theta)$. 
\end{assumption}

The next assumption entails that the state $\omega$ additively shifts the type distribution, i.e. conditional on state $\omega$ each agent's type is given by $\bm{\theta} = \omega + \bm{\eta}$, where $\bm{\eta}$ is a random variable with a strictly positive, strictly logconcave density.
\begin{assumption}\label{assumption:additive_states}
    It holds $\Theta=\mathbb{R}$ and there exist a CDF $\Phi_{\Theta}$ with a strictly positive, strictly logconcave density $\phi_{\Theta}$ on $\mathbb{R}$ such that all $\theta\in\Theta$ and $\omega\in\Omega$ satisfy $G(\theta\mid\omega) = \Phi_{\Theta}(\theta - \omega)$.
\end{assumption}

Finally, to rule out trivialities we assume throughout that for all $\omega\in\Omega$ there exists $x$ such that
\begin{equation}\label{assumption:non_triviality}
    \mathbb{E}_{\bm{\theta}}\left[u(\bm{\theta}, x, \omega) H(\bar{F}(x \mid\bm{\theta})) \mid \bm{x} = x, \bm{\omega} = \omega\right]
    > 0.
\end{equation}
This inequality says that the evaluator is willing to allocate at some standards $x$ (the candidate standards are sufficiently high ones). If this inequality fails in some state $\omega$, one can show (using also \Cref{assumption:cost_regularity}) that the evaluator allocates to no agent in state $\omega$, in any equilibrium. Hence, such a state may as well be excised from the model. After doing so, it is natural to focus on non-trivial equilibria (i.e. in all states, the evaluator sometimes allocates, inducing some agents to apply).

\subsection{Optimal budgets}

In this section, we analyze how optimal budgets react to application numbers.
Our first key comparative statics result answers how in optimal equilibria the evaluation standard changes across states: the standard is more lenient in higher states.
\begin{proposition}\label{prop:optimal_cs}
    Let \Cref{assumption:regular_interdependence,assumption:cost_regularity} hold.
    If $\hat{x}$ is the evaluation standard of an optimal equilibrium, then $\hat{x}(\omega)$ is decreasing in the state $\omega$, whereas the application number $m(\hat{x}(\omega), \omega)$ and spent budget $b(\hat{x}(\omega), \omega)$ are increasing in $\omega$.
\end{proposition}

It is instructive to consider a relaxed problem: in each state, choose a standard to maximize the evaluator's utility $U(x, \omega)$ as defined in \eqref{eq:restated_eq_objects}, subject only to \eqref{eq:evaluator_IC}. The utility $U(x, \omega)$ already anticipates the agents' best replies to the standard.
We verify that solutions to this problem are attainable in equilibrium via a suitable budget.

The key observation for \Cref{prop:optimal_cs} is a single-crossing property for the relaxed problem.
Fix a state $\omega$ and a candidate standard $x^{\prime}$.
A given type $\theta$ is allocated with ex-ante probability $H(\bar{F}(x^{\prime}\mid\theta)) \bar{F}(x^{\prime}\mid\theta)$.
The evaluator's payoff conditional on allocating to type $\theta$ is $\tilde u(\theta, x', \omega)$.
Lowering the standard $x'$ to some $x$ unambiguously increases the allocation probability.
\Cref{assumption:regular_interdependence} asserts that this increased allocation probability benefits the principal if and only if $\theta$ is sufficiently high.
If the state now increases from $\omega$ to some $\omega'$, then high types become more likely and, thus, the principal is more likely to benefit via this effect of lowering the standard.
There is a second benefit of raising the allocation probability when the state is high, since the payoff $u(\theta, x'', \omega)$ conditional on any fixed signal realization $x''$ also increases in $\omega$.
This reasoning delivers that if the evaluator prefers the lower standard $x$ to $x^{\prime}$ conditional on state $\omega$, then the evaluator also prefers $x$ to $x^{\prime}$ in all states $\omega^{\prime}$ higher than $\omega$.
The final step is to note that increasing the state also relaxes the evaluator's incentive constraint \eqref{eq:evaluator_IC}.
Therefore, in the relaxed problem optimal standards are decreasing in the state.

When $\hat{x}$ decreases in the state, the application number must increase in the state: evaluation becomes more lenient, and there are relatively stronger types who pass any given evaluation standard at a higher rate.
The increasing application number means that applications reveal the state. In particular, one can construct an application-contingent budget rule to implement the given solution to the relaxed problem.

\begin{remark}
    If \Cref{assumption:regular_interdependence} fails and the difference in \eqref{eq:regular_interdependence_difference} is instead always strictly single-crossing from above, and, additionally, the payoff $u$ does not depend on the state, then the reasoning of \Cref{prop:optimal_cs} instead delivers that in the relaxed problem the optimal standard is increasing in the state. For example, this occurs if \Cref{assumption:cost_regularity} holds and $u(\theta, x, \omega)$ only depends on $x$ and is strictly increasing in $x$. 
\end{remark}

To prepare for an upcoming result for suboptimal budget rules, we next analyze how the agents' rents change in the state.
Given standard $x\in X$ and state $\omega\in\Omega$, let $A(x, \omega)$ be the average allocation probability:
\begin{equation}\label{eq:average_allocation_probability}
    A(x, \omega) = \frac{b(x, \omega)}{m(x, \omega)}
    =
    \frac{\int_{\Theta} H(\bar{F}(x\mid\theta)) \bar{F}(x\mid\theta) \de G(\theta\mid\omega)}{\int_{\Theta} H(\bar{F}(x\mid\theta)) \de G(\theta\mid\omega)},
\end{equation}
provided the denominator is non-zero ($x < \bar{x}$), so that some agents apply.

The average allocation probability determines how quickly the budget must grow as the state and applications change.
The next result shows that under \Cref{assumption:additive_logcav} the average allocation probability $A(\hat{x}(\omega), \omega)$ increases in the state $\omega$ at the optimum.

\begin{corollary}\label{cor:baseline_superprop_optimum}
    Let \Cref{assumption:regular_interdependence,assumption:cost_regularity,assumption:additive_logcav} hold.
    If $\hat{x}$ is the evaluation standard of an optimal equilibrium, then $A(\hat{x}(\omega), \omega)$ is increasing, strictly so whenever $\hat{x}(\omega) > \ubar{x}$.
\end{corollary}
Therefore, any supporting budget $\budget$ that is fully exhausted in each state must be \emph{super-proportional}: the budget-per-applicant $\budget(m) / m$ increases in applications $m$.

\Cref{cor:baseline_superprop_optimum} captures a key implication of applicant heterogeneity: fixing $\omega$, the average $A(x, \omega)$ is strictly decreasing in $x$.
There are two opposing effects.
First, a higher standard $x$ reduces the allocation probability $\bar{F}(x \mid \theta)$ of all types. Second, there is a selection effect. The lower winning probability induces fewer agents to apply, $H(\bar{F}(x \mid \theta))$ decreases. Since low types are the least eager to apply, reducing applications concentrates the applicant pool on the highest types. Since higher types pass the evaluation standard at a higher rate, the selection raises the average allocation probability.
The overall effect thus depends on how quickly winning probabilities change across types as the standard $x$ increases.
For additive signals and logconcave type densities (\Cref{assumption:additive_logcav}), we show that the former effect dominates: raising the standard $x$ reduces the average allocation probability $A(x, \omega)$.\footnote{\citet[Proposition 2A]{adda2024grantmaking} establish a precedent of this result when all agents have the same deterministic application cost and the type distribution has an increasing hazard rate. We allow heterogeneous costs but strengthen monotonicity of the hazard rate to logconcavity of the density.}
To complete the proof of the corollary, we observe that for fixed $x$ also $A(x, \omega)$ increases in $\omega$ since in higher states higher types are relatively more likely, and higher types enjoy higher allocation probabilities.

\subsection{Subproportional budgets}\label{sec:public_state:subproportional}
We now contrast optimal equilibria with equilibria under budget rules that are  commonly observed in practice.

Say a budget $\budget\colon [0, 1]\to [0, 1]$ is \emph{subproportional} if the budget-per-applicant $\budget(m) / m$ is weakly decreasing in $m$ on $(0, 1]$.
Examples are a constant budget---$\budget(m) = \budget(0)$---or a proportional budget that promises to allocate to a fixed portion $p_{0}$ of applicants---$\budget(m) = p_{0} m $ for some $p_{0} \in [0, 1]$.
We focus on subproportional budgets that are \emph{non-trivial}: $\budget(m) > 0$ for at least one $m \in (0, 1]$.
We also assume here that the average allocation probability $A$ defined in \eqref{eq:average_allocation_probability} satisfies 
\begin{equation}\label{eq:non_trivial_limit_average_allocation_probability}
    \forall\omega\in\Omega,\quad
    \limsup_{x\to\bar{x}} A(x, \omega) = 0
\end{equation}
This condition is sufficient for a non-trivial, continuous subproportional budget to admit a non-trivial equilibrium, i.e. a non-zero mass of agents apply in each state.

\Cref{cor:baseline_superprop_optimum} already indicates that subproportional rules cannot generally implement optimal equilibria.
We now examine the structure of equilibria in more detail.

\begin{proposition}\label{prop:subprop_cs}
    Let \Cref{assumption:additive_logcav,assumption:cost_regularity} and \eqref{eq:non_trivial_limit_average_allocation_probability} hold.
    Let $\budget$ be continuous, subproportional, and non-trivial.
    Then, $\budget$ admits a unique non-trivial equilibrium. There exists a threshold state $\omega_{0} \in \Omega$ such that:
    \begin{itemize}
        \item in all states $\omega \in [\ubar{\omega}, \omega_{0})$, the budget constraint \eqref{eq:feasibility} is slack but the evaluator's \eqref{eq:evaluator_IC} binds, and the evaluation standard $\hat{x}(\omega)$ is decreasing for $\omega\in [\ubar{\omega}, \omega_{0})$;
        \item for all $\omega \in (\omega_{0}, \bar{\omega}]$, the budget constraint \eqref{eq:feasibility} binds but the evaluator's \eqref{eq:evaluator_IC} is slack, and the evaluation standard $\hat{x}(\omega)$ is increasing in $\omega$, strictly so whenever $\hat{x}(\omega) > \ubar{x}$.
    \end{itemize}
\end{proposition}
A comparison of \Cref{prop:subprop_cs,prop:optimal_cs} shows that, in the pertinent cases in which the budget constraint binds, a subproportional budget induces an equilibrium evaluation standard $\hat{x}(\omega)$ that adjusts in the direction that is exactly opposite to what is optimal.

To explain \Cref{prop:subprop_cs}, first consider low states $\omega$. The type distribution $g(\cdot\mid\omega)$ may be so unfavorable that the evaluator does not exhaust the budget.
Raising the state makes the type distribution more favorable, relaxing the evaluator's \eqref{eq:evaluator_IC} constraint. Thus, the evaluator is willing to lower the standard.

In high states, the type distribution is so favorable that the evaluator exhausts the budget.
Consider a proportional budget: $B(m) = p_{0} m$ for $p_{0} \in (0, 1]$.
Feasibility requires
\begin{equation*}
    \forall\omega\in\Omega,\quad
    p_{0} = A(\hat{x}(\omega), \omega).
\end{equation*}
Fixing standard $x = \hat{x}(\omega)$, the average allocation probability $A(x, \omega)$ increases in $\omega$ since higher types are more likely to pass the fixed standard, and $\omega$ makes such types more likely.
Thus, all else equal, raising $\omega$ leads to overspending the budget.
As already argued, under \Cref{assumption:additive_logcav}, $A(x, \omega)$ is decreased by increasing $x$: to reduce the average allocation probability, the evaluator makes evaluations more stringent.
Thus, the evaluation standard $\hat{x}(\omega)$ must increase in $\omega$.

The suboptimality of subproportional budgets is particularly stark when the state additively shifts the type distributions (\Cref{assumption:additive_states}): in this case, the equilibrium spent budget is entirely independent of the state whenever the budget constraint binds.
The key observation is that the spent budget $b(x, \omega)$ at standard $x$ and state $\omega$ is pinned down by the difference $x - \omega$.
Indeed, a change of variables shows: 
\begin{align*}
    b(x, \omega) = &\int_{\Theta} H(\bar{F}(x\mid\theta)) \bar{F}(x\mid\theta) g(\theta\mid\omega)\de \theta \\
    =& \int_{\mathbb{R}} H(\bar\Phi_{X}(x - \theta)) \bar\Phi_{X}(x - \theta) \phi_{\Theta}(\theta - \omega) \de \theta \\
    = &\int_{\mathbb{R}} H(\bar\Phi_{X}(r)) \bar\Phi_{X}(r) \phi_{\Theta}(x - \omega - r) \de r
    .
\end{align*}
Likewise, the application number $m(x, \omega)$ is pinned down by $x- \omega$. 
Intuitively, fixing any probability $p$, \Cref{assumption:additive_states} implies that the $p$-quantile of the type distribution is affine in the state, $G^{-1}(p\mid\omega) = \omega + \Phi_{\Theta}^{-1}(p)$. Since also signals are location experiments (\Cref{assumption:additive_logcav}), the allocation probability of the $p$-quantile of types is held constant if one increases the standard $x$ in lockstep with $\omega$ to hold $x - \omega$ constant.
It follows that in the unique equilibrium, for states above $\omega_{0}$ where the budget constraint binds, the evaluation standard $\hat{x}(\omega)$ must increase in lockstep with the state to hold $\hat{x}(\omega) - \omega$ constant in $\omega$. Therefore, the spent budget is also constant across these states.

\subsection{Equilibrium multiplicity}\label{sec:public_state:multiplicity}

While subproportional budget rules cannot sustain optimal equilibria, these budgets induce unique (non-trivial) equilibria, as seen in \Cref{prop:subprop_cs}.
In this section, we argue that all optimal budget rules necessarily lead to equilibrium multiplicity. Moreover, if the evaluator is concerned with adverse equilibrium selection, the evaluator finds proportional rules optimal. Here, we maintain all of \Cref{assumption:regular_interdependence,assumption:cost_regularity,assumption:additive_states,assumption:additive_logcav}.

To make this point, we focus on optimal budget rules and equilibria such that the budget is exhausted in all states, i.e. \eqref{eq:feasibility} binds. This focus is natural in that any excess budget can always be pruned.
\begin{proposition}\label{prop:uncountably_many_eq}
    Let \Cref{assumption:regular_interdependence,assumption:cost_regularity,assumption:additive_states,assumption:additive_logcav} hold.
    Let the cost distribution have full support on $[0, 1]$.
    Let $(\apply, q)$ be an optimal equilibrium supported by a budget $\budget$ that is exhausted in all states, and such that in each state $\omega$ the evaluation standard $\hat{x}(\omega)$ is finite.\footnote{That is, the evaluator does not approve all agents ($\hat{x}(\omega) = -\infty$). The assumption \eqref{assumption:non_triviality} already rules out approving no agent ($\hat{x}(\omega) = \infty$).}
    Then, $\budget$ admits uncountably many non-trivial equilibria.
\end{proposition}
The key observation of the proof is that, as seen in \Cref{sec:public_state:subproportional}, both the application number $m(x, \omega)$ and spent budget $b(x, \omega)$ are pinned down by the difference $x - \omega$.
We can then rearrange the equilibrium standard $\hat{x}$ across states without disturbing budget feasibility. For example, defining $\hat{y}(\omega') = \hat{x}(\omega) - \omega + \omega'$ means that standard $\hat{y}(\omega')$ in state $\omega'$ leads to the same application number and spent budget as $\hat{x}(\omega)$ in state $\omega$.
Since optimal standards $\hat{x}$ are decreasing, there are uncountably many such rearrangements. 
Missing from this argument is only the \eqref{eq:evaluator_IC}-constraint; we handle this by choosing $\hat{y} \geq \hat{x}$ to slacken \eqref{eq:evaluator_IC}.

Which budget rules are optimal if the evaluator is concerned about adverse equilibrium selection?
To analyze this question, recall that every budget rule admits a trivial equilibrium in which no agent applies and the evaluator never allocates.
Since the evaluator's equilibrium utility is weakly positive in every state (the evaluator could reject all applicants for a sure payoff of $0$), the trivial equilibrium, which yields a utility of zero, is a worst-possible equilibrium.
We thus focus on non-trivial equilibria in which in all states a non-zero mass of agents apply.
Specifically, say a budget $\budget$ is \emph{admissible} if it is continuous and satisfies
\begin{equation}\label{eq:budget_admissibility}
\liminf_{m\searrow 0} \frac{\budget(m)}{m} > 0.
\end{equation}
This holds, for example, for any subproportional rule that is not constantly zero.
Together with \eqref{eq:non_trivial_limit_average_allocation_probability}, admissibility implies that $\budget$ has at least one non-trivial equilibrium.
Let $\hat{X}(\budget)$ be the set of standards $\hat{x}$ belonging to some non-trivial equilibrium of $B$.

With adverse equilibrium selection, the evaluator's problem is to choose an admissible budget $\budget$ to maximize the following guarantee:
\begin{equation*}
    \ubar{U}(\budget) = \inf_{\hat{x}\in\hat{X}(\budget)} \mathbb{E}_{\bm{\omega}}[U(\hat{x}(\bm{\omega}), \bm{\omega})].
\end{equation*}

\begin{proposition}\label{prop:adverse_optimality}
    Let \Cref{assumption:cost_regularity,assumption:additive_states,assumption:additive_logcav} and \eqref{eq:non_trivial_limit_average_allocation_probability} hold.
    There exists an admissible proportional budget $\budget^{\ast}$ that maximizes $\ubar{U}$ across admissible budgets, i.e. $\budget^{\ast}(m) = p_{0} m$ for some $p_{0}\in [0, 1]$ and all $m\in [0, 1]$.
\end{proposition}
Given an arbitrary admissible budget $\budget$, the proof constructs a proportional budget $\budget^{\ast}$ whose unique non-trivial equilibrium is also an equilibrium under $\budget$.
Hence, under $\budget^{\ast}$ the evaluator is better off than in an adversely selected non-trivial equilibrium of $\budget$.
To achieve this construction in all states simultaneously, we leverage that the difference between the standard and state pins down applications and budgets.

The optimal proportional budget $\budget^{\ast}$ is immune to adverse equilibrium selection. The cost of this immunity is that, as observed earlier, \Cref{assumption:additive_logcav,assumption:additive_states} imply that the equilibrium spent budget of $\budget^{\ast}$ is constant across states (in which the budget constraint binds), in contrast to optimal budgets under favorable equilibrium selection (\Cref{prop:optimal_cs}).  
The fact that the spent budget is constant in the state also reveals that proportional budgets are not uniquely optimal for maximizing the guarantee $\ubar{U}$. For example, there is also an optimal budget that does not respond to applications at all.

\section{Hidden state}\label{sec:hidden_state}

In this section, the state $\omega$ is hidden. 
Such a state reflects shocks to the environment that are unobserved by individuals but can be inferred from aggregate behavior. 
Since agents update from their private type about the state, agents now have heterogeneous beliefs about the strength of the other agents competing for the budget.
This belief heterogeneity gives the budget rule an incentive role. 

The feedback between the budget and applications can work in either direction. Under suboptimal budgets, we show that high applications may lead to stricter evaluation, discouraging precisely high types who believe their competition is also strong. Our main result for the hidden-state model is that optimal budgets reverse this feedback.

\subsection{Setup}

\paragraph*{Environment.}
The main difference to the model from \Cref{sec:public_state} is that the realized state is now hidden.
We also modify the environment in three respects.

For tractability, we assume that the agent's type $\theta$ pins down the evaluator's payoff $u(\theta)$ from allocating to that agent. This assumption clarifies that the evaluator's key concern is reducing the informational asymmetry regarding $\theta$. Let $\theta_{0}\in (\ubar{\theta}, \bar{\theta})$ be the unique type such that $u(\theta_{0}) = 0$, so that the evaluator wishes to allocate exactly to types above $\theta_{0}$.

We allow for more general distributions of types, signals, and states by dropping the conditional independence of signals and states conditional on the type. Let the joint CDF of types, signals, and states be $F$, with strictly positive, continuous density $f$. The density $f$ is logsupermodular in all three arguments, and strictly logsupermodular in $(\theta, x)$ and $(\theta, \omega)$. 
We assume $\Theta$, $X$, and $\Omega$ are all compact subsets $\mathbb{R}$.

\paragraph*{Timing and solution concept.}
A \emph{budget rule} is still a measurable function $\budget\colon [0, 1]\to [0, 1]$ specifying a budget for each application number.
In contrast to before, for the agents an \emph{application strategy} is a measurable function $\apply\colon C\times \Theta\to [0, 1]$ that takes only costs and types as arguments.

The evaluator observes the application number and, for each applicant, a signal. 
From these observations, the evaluator can infer the state (provided a non-zero mass of agents apply).
Intuitively, the share of realized signals above some arbitrary interior threshold is strictly increasing in the state since in higher states higher types are more likely, and since higher types pass the threshold at a higher rate.\footnote{Fix $\apply$ such that $\int_{C} \apply(c, \theta) \de H(c) \neq 0$ for a non-zero set of $\theta$. The share of signals above $y\in (\ubar{x}, \bar{x})$ is 
\begin{equation*}
    \frac{\int_{C\times\Theta} \mathbbm{1}_{x \geq y}  f(\theta, x\mid\omega) \left(\int_{C} \apply(c, \theta) \de H(c)\right)\de (\theta, x)}{\int_{C\times\Theta} f(\theta, x\mid\omega) \left(\int_{C} \apply(c, \theta) \de H(c)\right) \de (\theta, x)},
\end{equation*}
which strictly increases in $\omega$ given the (strict) logsupermodularity assumptions on $f$.} In the optimal equilibrium we derive, the state is also more directly revealed by the application number. (Note that the budget $\budget$ still only depends on the application number.)

Given that the evaluator infers the state, an allocation rule is a measurable function $q\colon\Omega\times X\to [0, 1]$ that is feasible given the budget, analogously to the baseline model.
The induced application number and spent budget, respectively, in state $\omega$ are
\begin{align*}
    m(\apply, \omega) &= \mathbb{E}_{\bm{c}, \bm{\theta}}[\apply(\bm{c}, \bm{\theta})\mid\omega],
    \\
    b(\apply, q, \omega) &= \mathbb{E}_{\bm{c}, \bm{\theta}, \bm{x}}[\apply(\bm{c}, \bm{\theta})q(\bm{x}, \omega)\mid\omega]
    .
\end{align*}
Feasibility requires that, for all $\omega\in\Omega$,
\begin{equation}\label{eq:hidden_feasibility}
    \tag{F'}
    b(\apply, q, \omega) \leq B(m(\apply, \omega))
    .
\end{equation}
The evaluator's utility is given by
\begin{equation*}
    U(\apply, q) = \mathbb{E}_{\bm{c}, \bm{\theta}, \bm{x}}[u(\bm{\theta}) \apply(\bm{c}, \bm{\theta}) q(\bm{x}, \bm{\omega})].
\end{equation*}
The allocation $q$ is a \emph{best reply to $\apply$ given $\budget$} if $q$ maximizes $U(\apply, \cdot)$ subject to \eqref{eq:hidden_feasibility}.
Any best reply is again characterized by an evaluation standard $\hat{x}(\omega)$.\footnote{We prove this fact for the relevant equilibrium that we construct in \Cref{thm:aggregate_uncertainty_equilibrium}, but this fact generalizes.} 
At this stage, how $\hat{x}(\omega)$ varies with $\omega$ is non-obvious as the feasible budget varies with the state, as per \eqref{eq:hidden_feasibility}.

As a central object of the analysis, given an allocation $q$ and a type $\theta\in\Theta$, we define
\begin{equation*}
    \phi(\theta, q) = \mathbb{E}_{\bm{x}, \bm{\omega}}[q(\bm{x}, \bm{\omega})\mid\theta]
\end{equation*}
as $\theta$'s allocation probability conditional on applying. 
The application strategy $\apply$ is a \emph{best reply to $q$} if any type $\theta$ with cost $c$ applies ($\apply(c, \theta) = 1$) if and only if $c \leq \phi(\theta, q)$, and abstains otherwise. 
Integrating out costs, type $\theta$'s application probability equals $H(\phi(\theta, q))$.
Application incentives are increasing if $\phi(\theta, q)$ is increasing in $\theta$. Note that, unlike in the public-state case, it is non-obvious whether $\phi(\theta, q)$ is increasing in $\theta$. Higher types are more likely to pass any given standard, but they also assign more probability to higher states. If higher states are associated with more stringent standards, this belief-effect may reduce the allocation probability.

A pair $(\apply, q)$ is an \emph{equilibrium} given $\budget$ if $q$ is feasible given $\budget$ and a best reply to $(\apply, \budget)$, and $\apply$ is a best reply to $q$.
Let $\mathcal{E}^{\prime}$ be the set of pairs $(\apply, q)$ that constitute an equilibrium for at least one budget $\budget$.
A pair $(\apply, q)$ is \emph{optimal} if it maximizes $U$ across $\mathcal{E}^{\prime}$. The appendix shows existence.

\subsection{Adverse application incentives under suboptimal budgets}

With a hidden state, agents have heterogeneous beliefs not only about how they will be evaluated, but also have heterogeneous beliefs about the state and the other applicants.
High types assign relatively more likelihood to high states of the world in which, accordingly, there are also many other high types.
In particular, higher types consider it relatively more likely that there are many other competing high types (provided those types apply).

While agents do not inherently care about the state or the number of other applicants, agents care about how much budget is available.
Thus, the impact of belief heterogeneity depends on the budget.
Here, we illustrate via an example that heterogeneous beliefs can disrupt agents' monotone application incentives.
A key part of the characterization of optimal budget rules is to rule out such adverse effects.

\begin{example}\label{example:adverse_beliefs}
    Suppose that application costs are deterministically equal to $c \in (0, 1)$, and that the evaluator always allocates the full budget (e.g. let $u\geq 0$). 
    
    Let there be two states of the world, $\ubar{\omega}$ and $\bar{\omega}$ with $\ubar{\omega} < \bar{\omega}$, and only two types, $\ubar{\theta}$ and $\bar{\theta}$ with $\ubar{\theta} < \bar{\theta}$.   
    The states are equally likely ex-ante. The mass of type $\bar{\theta}$ agents is $p\in (1/2, 1)$ in state $\bar{\omega}$, and it is $1-p$ in state $\ubar{\omega}$.
    Thus, states and types are positively correlated.
    Since states are equally likely, $p$ is also the posterior belief of a type $\bar{\theta}$ (resp. $\ubar{\theta}$) agent that the state is $\bar{\omega}$ (resp. $\ubar{\omega}$).
    Finally, suppose that the state does not affect the signal distribution conditional on the type.

    Suppose the evaluator sets a fixed budget $B\in (0, 1)$ independent of applications.
    We show that it may not be an equilibrium for only high types to apply.
    
    Suppose only high types apply.
    The application number in state $\bar{\omega}$ is $p$, whereas in state $\ubar{\omega}$ it is only $1 - p$.
    To clear the budget, the evaluator sets standards $\bar{y}$ and $\ubar{y}$, respectively, upon inferring that the state is $\bar{\omega}$ or $\ubar{\omega}$, respectively.
    Budget clearing means
    \begin{equation}\label{eq:example_budget}
        B = p (1 - F(\bar{y}\mid\bar{\theta})) = (1 - p)(1 - F(\ubar{y}\mid\bar{\theta})).
    \end{equation}
    Since $p > 1 - p$, the standard is tougher in the high state, $\bar{y} > \ubar{y}$.
    
    Adverse application incentives may now arise since a high type $\bar{\theta}$ assigns a higher probability, namely $p$, to being in the high state and facing the stringent standard $\bar{y}$ than does the low type, whose belief is $1 - p$.
    The effect is stronger the stronger the correlation between types and states, as captured by $p$.
    
    Concretely, since only high types find it optimal to apply, the winning probability of high types must exceed the winning probability of low types:
    \begin{equation}\label{eq:example_IC}
        p (1 - F(\bar{y}\mid\bar{\theta})) + (1 - p)(1 - F(\ubar{y}\mid\bar{\theta}))
        \geq
        (1 - p) (1 - F(\bar{y}\mid\ubar{\theta})) + p(1 - F(\ubar{y}\mid\ubar{\theta}))
        .
    \end{equation}
    We now argue that this inequality is violated whenever the budget $B$ is small and $p$ is sufficiently high.
    By budget clearing \eqref{eq:example_budget}, the winning probability of $\bar{\theta}$ on the left side of \eqref{eq:example_IC} is simply $2B$.
    Also, solving \eqref{eq:example_budget} for the evaluation standards, we get $\bar{y} = F^{-1}(1 - B/p\mid\bar{\theta})$ and $\ubar{y} = F^{-1}(1 - B/(1 - p)\mid\bar{\theta})$. Thus, the incentive constraint \eqref{eq:example_IC} rearranges to
    \begin{equation*}
        2B \geq (1 - p) (1 - F(F^{-1}(1 - B/p\mid\bar{\theta})\mid\ubar{\theta})) + p(1 - F(F^{-1}(1 - B/(1 - p)\mid\bar{\theta})\mid\ubar{\theta}))
        .
    \end{equation*}
    After dividing by $B$, taking the limit for $B\to 0$, and rearranging, we obtain
    \begin{equation}\label{eq:binary_example_condition}
        2 \frac{f(\bar{x}\mid\bar{\theta})}{f(\bar{x}\mid\ubar{\theta})} \geq \frac{1 - p}{p} + \frac{p}{1-p} 
        .
    \end{equation}
    Thus, to sustain the above strategies for a small budget $B$, the highest signal $\bar{x}$ must be sufficiently informative (left side of \eqref{eq:binary_example_condition}) compared to the correlation between states and types as measured by $p$ (right side of \eqref{eq:binary_example_condition}). This inequality fails for $p$ close to $1$.
    When it fails, then for sufficiently small fixed budgets $B$ it is not an equilibrium for only $\bar{\theta}$ agents to apply.
\end{example}

\subsection{Optimal budget rules}

We now show that optimal budgets reverse the adverse feedback from \Cref{example:adverse_beliefs}. The evaluator uses a superproportional budget to make high applications compatible with lower evaluation standards and induces monotone application incentives.
\begin{proposition}\label{thm:aggregate_uncertainty_equilibrium}
    Let $(\apply, q)$ be an optimal equilibrium. Then:
    \begin{itemize}
        \item The allocation $q$ follows a decreasing evaluation standard, i.e. there exists a decreasing function $\hat{x}\colon\Omega\to X$ such that $q(x, \omega) = \mathbbm{1}_{x\geq\hat{x}(\omega)}$ for almost all $x\in X$ and $\omega\in\Omega$.
        \item Each agent's allocation probability $\phi(\theta, q)$ is increasing in type $\theta$, so that applications are monotone.
        \item The application number $m(\omega, \apply)$ is increasing in the state, strictly so whenever $\hat{x}(\omega) > \ubar{x}$.
        \item The spent budget is superproportional on the set of on-path application numbers; i.e. $b(\omega, \apply, q) / m(\omega, \apply)$ is increasing in $\omega$.
    \end{itemize}
\end{proposition}

This equilibrium is sustained by the following incentives.

Consider the evaluator's perspective. 
The evaluator infers the state from the realized signal distribution; in fact, here also the application number increases in the state and, hence, reveals it. Conjecturing that high agent-types are more likely to apply ($\apply(c, \theta)$ increases in $\theta$ for each $c$), the evaluator therefore believes that the type distribution among \emph{applicants} is also more favorable when the state is high, i.e. when facing many applicants. Thus, the evaluator is more eager to allocate following high application numbers, as reflected in the standard's decreasing with the state.

To close the circle of best replies, consider an agent's perspective.
Again conjecturing that other agents are more likely to apply when their types are high and that the evaluator allocates more leniently when many apply, the focal agent expects a more lenient standard when the state is high.
Since higher types are indicative of higher states, the agent's monotone application strategy is justified.
Formally, since $\hat{x}$ is decreasing, the allocation probability $q(x, \omega) = \mathbbm{1}_{x\geq \hat{x}(\omega)}$ is increasing in both $x$ and $\omega$. By affiliation between $\theta$, $x$, and $\omega$, it follows that type $\theta$'s expected allocation probability, $\phi(\theta, q) = \mathbb{E}_{\bm{x}, \bm{\omega}}[q(\bm{x}, \bm{\omega})\mid \theta]$, increases in $\theta$.

This intuition explains how the equilibrium is sustained. We next sketch why such an equilibrium is optimal among all equilibria.
The main challenge in the argument is that perturbing the allocation rule $q(x, \omega)$ at any fixed pair $(x, \omega)$ affects agents' ex-ante application incentives and, therefore, also the evaluator's payoffs at other pairs $(x', \omega')$. Our argument thus modifies the entire allocation $q$ at once rather than locally.

Let $(\apply, q)$ be an equilibrium.
For all $\theta$, recall that $\phi(\theta, q) = \mathbb{E}_{\bm{x}, \bm{\omega}}[q(\bm{x}, \bm{\omega})\mid\theta]$ is type $\theta$'s allocation probability conditional on applying.
Type $\theta$'s ex-ante allocation probability equals
\begin{equation*}
    \underbrace{H(\phi(\theta, q))}_{\substack{\mbox{agent} \\ \mbox{applies}}} \underbrace{\phi(\theta, q)}_{\substack{\mbox{evaluator} \\ \mbox{allocates}}}.
\end{equation*}
We can write the evaluator's utility as:
\begin{equation*}
    U(\apply, q) = \mathbb{E}_{\bm{c}, \bm{\theta}}[u(\bm{\theta}) \apply(\bm{c}, \bm{\theta}) q(\bm{x}, \bm{\omega})]
    =\mathbb{E}_{\bm{\theta}}[u(\bm{\theta}) H(\phi(\bm\theta, q))\phi(\bm\theta, q)]
    .
\end{equation*}
Analogously, for a \emph{decreasing} evaluation standard $\tilde{x}$ to be chosen in a moment, define $\phi(\theta, \tilde{q}) = \mathbb{P}[\bm{x} \geq \tilde{x}(\bm{\omega}) \mid\theta]$.
So, the underlying allocation rule is given by $\tilde{q}(x, \omega) = \mathbbm{1}_{x\geq\tilde{x}(\omega)}$.
We show that one can choose $\tilde{x}$ such that the difference $\theta\mapsto\phi(\theta, \tilde{q}) - \phi(\theta, q)$ weakly single-crosses from below at type $\theta_{0}$,\footnote{That is, the difference is weakly negative on $[\ubar{\theta}, \theta_{0}]$, and weakly positive on $[\theta_{0}, \bar{\theta}]$.} where $\theta_{0}$ denotes the unique type at which the evaluator's payoff $u$ crosses zero.
Intuitively, by affiliation, allocating for high realizations of $x$ and $\omega$ benefits high types more than it benefits low types.
As a key implication, the difference $\theta\mapsto\phi(\theta, \tilde{q}) - \phi(\theta, q)$ is also weakly single-crossing when weighted by the application probabilities, yielding the actual allocation probabilities.
That is, since $H$ is increasing, also $\theta\mapsto H(\phi(\theta, \tilde{q}))\phi(\theta, \tilde{q}) - H(\phi(\theta, q)) \phi(\theta, q)$ weakly single-crosses from below at type $\theta_{0}$.
In particular, this argument does not rely on any structure of the original equilibrium $(\apply, q)$ which may admit non-monotonic applications and allocations.
Since $u(\theta)$ and $H(\phi(\theta, \tilde{q}))\phi(\theta, \tilde{q}) - H(\phi(\theta, q)) \phi(\theta, q)$ both weakly single-cross zero from below at $\theta_{0}$, we find that \emph{all} types $\theta$ satisfy
\begin{equation*}
    u(\theta)\left(H(\phi(\theta, \tilde{q}))\phi(\theta, \tilde{q}) - H(\phi(\theta, q)) \phi(\theta, q)\right) \geq 0.
\end{equation*}
Integrating over types, we find $U(\tilde\apply, \tilde q) \geq U(\apply, q)$, where $\tilde{\apply}$ is the (essentially unique) best reply to $\tilde{q}$.
Thus, the evaluator prefers $(\tilde{\apply}, \tilde{q})$ to $(\apply, q)$.

It remains to show that $(\tilde{\apply}, \tilde{q})$ is an equilibrium, i.e. to construct a budget $\tilde\budget$ such that $\tilde q$ is a best reply for the evaluator.
We first verify that $(\tilde{\apply}, \tilde{q})$ induces application numbers $m(\omega, \tilde{\apply})$ that increase in the state, meaning conditioning the budget on applications is tantamount to conditioning on the state. In particular, there is a budget rule that in each state provides enough budget to sustain $\tilde{q}$.
This budget must be superproportional in application numbers since in higher states the evaluation is more lenient and since types are better on average.
Finally, we show that the evaluator's incentive constraints are also relaxed when passing from $(\apply, q)$ to $(\tilde{\apply}, \tilde{q})$. This step intuitively uses that the constructed standard $\tilde{x}$ induces more favorable selection of applicants in each state.
Thus, we conclude that $(\tilde{\apply}, \tilde{q})$ is indeed an equilibrium.

\section{Discussion}

We discuss two directions for extensions, focusing here on the case where the evaluator's payoff $u(\theta)$ is pinned down by the agent's type $\theta$.

\subsection{Multiple groups and non-linear costs}
A maintained assumption thus far is that the evaluator allocates goods among a single group of agents and does not wish to allocate to everyone. 
In practice, the evaluator may face multiple groups simultaneously subject to a global budget constraint. The evaluator then designs a rule for splitting the budget across groups as a function of the profile of application numbers. For example, when allocating scientific grants, a funding institution may have to split a fixed budget across multiple unrelated scientific fields. When designing a cash transfer program, a central government may have to split a fixed budget across multiple communities.

\Cref{appendix:multiple_group} extends the key comparative statics for the public state model to include multiple groups.
There is a new effect. To sustain a standard $x_{i}$ in a group $i$ as the state $\omega_{i}$ for that group increases, the evaluator requires more budget since higher types pass $x_{i}$ at a higher rate. If the value of the budget that is available for other groups is concave in the budget, it follows that it becomes marginally more costly to sustain $x_{i}$ for group $i$ as $\omega_{i}$ increases. This creates a force favoring \emph{more stringent} standards in higher states.

We identify regularity conditions on the distributions of application costs, types, and signals under which we obtain comparative statics for the budget analogous to the single-group model. The regularity conditions imply that the value of allocating budget to a group is indeed concave. We find that optimal budget rules allocate more budget to a given group if that group's state increases or the states of other groups decrease. In contrast, subproportional rules allocate budgets across groups in a state-\emph{in}dependent way under an analogue of \Cref{assumption:additive_states}, i.e. such rules completely ignore the relative strengths of the groups' type distributions. We also develop direct analogues of the results on equilibrium multiplicity and robustness to adverse equilibrium selection.

The same reasoning can be applied to a setting in which the evaluator faces a single group but has a convex cost for the total spent budget.

With a hidden state, the analysis is trickier and beyond the scope of this paper. Within each field, agents' incentives and the evaluator's payoffs are pinned down by each type's expected allocation probability, integrating out the states, types and signals of other fields. This suggests a reduced-form approach in the spirit of \citet{border1991implementation}. However, this setting appears to fall outside the cases for which variants of Border's theorem are known. The issue is that budget-feasibility must hold for each profile of states, integrating out signals and types; meanwhile, interim-expected allocation probabilities depend on type, integrating out all states and signals, and the types of other fields. 

\subsection{Commitment to general mechanisms}

In the preceding analysis, the evaluator can commit to a budget, but not to how they allocate a given budget.
\Cref{appendix:commitment} considers the full mechanism design problem where the evaluator commits to a menu of allocations, where each allocation maps the realized application number and signal realization to an allocation probability.

With a public state, such an evaluator can do better than in the baseline model only in so far as the incentive-constraint \eqref{eq:evaluator_IC} can be dropped. In particular, we show that the evaluator optimally commits to a singleton menu that specifies for each state a decreasing evaluation standard, analogous to the no-commitment case (\Cref{prop:optimal_cs}).\footnote{In fact, in some environments one can show that the evaluator's \eqref{eq:evaluator_IC} constraint is satisfied in any solution to the commitment-problem. Hence, in these environments commitment has no value. For example, this occurs in both environments described in \Cref{example:conditions_for_lspm_application}.} The finding that a singleton menu suffices is reminiscent of earlier results in the literature with an exogenous set of participating agents; see \citet[Theorem 2]{kattwinkel2020allocation}, \citet[Proposition 1]{silva2024information}, and \citet{hancart2025optimal}. Our extension offers a contribution by endogenizing the set of participating agents.

With a hidden state, optimal mechanisms may admit a richer structure. The evaluator may optimally commit to a non-singleton menu of allocations. We prove that each allocation in the menu is deterministic and more likely to allocate when the number of other applications and the signal realization are high. The applications reveal the state, causing the state to be revealed endogenously and, effectively, be contractible. Thus, the structure of each allocation in the menu is analogous to the single allocation from the equilibrium from \Cref{thm:aggregate_uncertainty_equilibrium}.

The difference between the public state and the hidden state settings lies in the dimensionality of the evaluator's private information. With a public state, the evaluator can only condition on the signal and they allocate deterministically above a standard. A menu of standards cannot induce self-selection as all agents would select the smallest standard. Hence, the principal may as well offer a singleton menu. With a hidden state, the evaluator can condition both on the state and the signal since, optimally, applications reveal the state. The evaluator allocates deterministically on an upper set, i.e. if allocation occurs following some state-signal pair, then it also occurs for all component-wise higher state-signal pairs. Importantly, since upper sets in the state-signal space are not totally ordered, not all agents need pick the same upper set from a menu of upper sets. Hence, the evaluator has additional richness to leverage when screening the agents. \citet{silva2024information} provides a related example showing that multi-dimensional signals may allow for richer screening between an evaluator and an agent. We contribute a characterization of optimal mechanisms as menus of upper sets in a setting in which, in contrast to Silva's model, the set of participating agents is endogenous.

\appendix

\section{Proofs for the public-state model (\headercref{Section}{{sec:public_state}})}\label{appendix:proofs:public_state}

\subsection{Auxiliary results}

For all $y, y^{\prime}\in X$ and $\omega\in\Omega$, define $\hat{u}(y, y^{\prime}, \omega)$ by
\begin{equation}\label{eq:posterior_payoff_def}
    \hat{u}(y, y^{\prime}, \omega) = \int_{\Theta} u(\theta, y', \omega) H(\bar{F}(y \mid\theta)) f(y^{\prime}\mid\theta) \de G(\theta\mid\omega).
\end{equation}
This equals the evaluator's allocation payoff conditional on state $\omega$ and signal realization $y'$ if agents expect evaluation standard $y$. 
Further, define $\hat{U}(y, y', \omega) $ by 
\begin{align}\label{eq:deviation_utility}
    \begin{aligned}
    \hat{U}(y, y', \omega) = &\int_{X} \mathbbm{1}_{x \geq y'} \hat{u}(y, x, \omega)  \de x \\ = &
    \int_{\Theta}\int_{X} \mathbbm{1}_{x\geq y'} u(\theta, x, \omega) H(\bar{F}(y\mid\theta))  f(x\mid\theta) \de x \de G(\theta\mid\omega).
    \end{aligned}
\end{align}
This equals the evaluator's utility conditional on state $\omega$, when the agents expect standard $y$ and the evaluator follows standard $y'$.
When $y = y'$, we often write $\hat{U}(y, y, \omega) = \hat{U}(y, \omega)$.

\begin{lemma}\label{lemma:posterior_u_SCP}
    Let $y, y^{\prime}\in X$ and $\omega\in\Omega$.
    The payoff $\hat{u}(y, \cdot, \omega)$ is strictly single-crossing from below; consequently, $\hat{U}(y, \cdot, \omega)$ is quasiconcave.
    The payoff $\hat{u}(y, y^{\prime}, \cdot)$ is strictly single-crossing from below.
    If \Cref{assumption:cost_regularity} holds, then $\hat{u}(\cdot, y^{\prime}, \omega)$ is single-crossing from below.
\end{lemma}

\begin{proof}[Proof of \Cref{lemma:posterior_u_SCP}]
    Since $u$ is strictly increasing in $\theta$ and increasing in all arguments, the lemma follows from Theorem 2.2 of \citet{karlin1980classes}.
    Namely, for single-crossing of $\hat{u}(y, \cdot, \omega)$ and $\hat{u}(y, y^{\prime}, \cdot)$, respectively, we use that $f$ and $g$, respectively, are strictly logsupermodular.
    Meanwhile, for single-crossing of $\hat{u}(\cdot, y^{\prime}, \omega)$, we use that $H(\bar{F}(y \mid\theta))$ is logsupermodular in $(y, \theta)$ under \Cref{assumption:cost_regularity}.
\end{proof}

For all $y, y' \in X$ and $\omega\in\Omega$, let
\begin{equation*}
    A(y, y', \omega) = \frac{\int_{\Theta} H(\bar{F}(y\mid\theta)) \bar{F}(y'\mid\theta) \de G(\theta\mid\omega)}{\int_{\Theta} H(\bar{F}(y\mid\theta)) \de G(\theta\mid\omega)}.
\end{equation*}
This equals the average allocation probability in state $\omega$ if the agents expect evaluation standard $y$ and the evaluator uses standard $y'$.

\begin{lemma}\label{lemma:superprop_award}
    For all $y\in X$, the ratio $A(y, y',\omega)$ is decreasing in $y'$ and increasing in $\omega$.
    If \Cref{assumption:additive_logcav} holds, then for all $\omega$ the ratio $y\mapsto A(y, y, \omega)$ is strictly decreasing.
\end{lemma}

\begin{proof}[Proof of \Cref{lemma:superprop_award}]
    Clearly, $A(y, y', \omega)$ decreases in $y'$ since $\bar{F}(y'\mid\theta)$ decreases in $y'$.
    Increasingness of $A(y, y', \omega)$ in $\omega$ follows from logsupermodularity of $g$ and since $H(\bar{F}(y\mid\theta))$ is increasing in $\theta$.
    Next, under \Cref{assumption:additive_logcav}, we have $\bar{F}(y\mid\theta) = \bar\Phi_{X}(y-\theta)$ for all $y\in X$, $\theta\in \Theta$.
    A change of variables now shows:
    \begin{align*}
    A(y, \omega) = 
        \frac{\int_{\Theta} H(\bar{F}(y\mid\theta)) \bar{F}(y\mid\theta) g(\theta\mid\omega) \de \theta}{\int_{\Theta} H(\bar{F}(y\mid\theta)) g(\theta\mid\omega) \de \theta}
        = &\frac{\int_{\mathbb{R}} H(\bar{\Phi}_{X}(y - \theta)) \bar{\Phi}_{X}(y - \theta) g(\theta\mid\omega) \de \theta}{\int_{\mathbb{R}} H(\bar{\Phi}_{X}(y - \theta)) g(\theta\mid\omega) \de \theta}
        \\
        = &\frac{\int_{\mathbb{R}} H(\bar{\Phi}_{X}(r)) \bar{\Phi}_{X}(r) g(y - r\mid\omega) \de r}{\int_{\mathbb{R}} H(\bar{\Phi}_{X}(r)) g(y - r\mid\omega) \de r}
        .
    \end{align*}
    The last ratio is strictly decreasing in $y$ since $g(y - r\mid\omega)$ is strictly logsupermodular in $(y, r)$ (by log-concavity; \Cref{assumption:additive_logcav}) while $\bar{F}$ is strictly decreasing.
\end{proof}

\subsection{Proof of \headercref{Lemma}{{lemma:threshold_eq}}}\label{appendix:public_state:threshold_eq}
    Let $\omega\in\Omega$ be arbitrary.
    For all $\theta$, let $\apply(\theta) = \int_{C} \apply(c, \theta) \de H(c)$ be type $\theta$'s expected application probability.
    Find $y\in X$ such that
    \begin{equation}\label{eq:rearrange_to_standard}
        \int_{\Theta}\int_{X} \apply(\theta)\left(\mathbbm{1}_{x\geq y} - q(x, \omega)\right) \de F(x\mid\theta)\de G(\theta\mid\omega) = 0.
    \end{equation}
    Since $q(\cdot, \omega)$ is feasible given $(\alpha, \budget)$ in state $\omega$, also $x\mapsto \mathbbm{1}_{x\geq y}$ is feasible in state $\omega$.
    
    We now argue that the evaluator prefers $\mathbbm{1}_{x\geq y}$ to $q(\cdot, \omega)$ in state $\omega$.
    The map $x\mapsto \mathbbm{1}_{x\geq y} - q(x, \omega)$ is weakly single-crossing at $y$.
    Hence, also the integral
    \begin{equation}\label{eq:rearrange_to_standard_SC}
        \theta\mapsto \int_{X}\left(\mathbbm{1}_{x\geq y} - q(x, \omega)\right) \de F(x\mid\theta)
    \end{equation}
    is single-crossing since $f$ is logsupermodular; let $\theta^{\dagger}$ be a single-crossing point of the integral (\eqref{eq:rearrange_to_standard} implies existence).
    In fact, since $f$ is strictly logsupermodular, the map is strictly single-crossing from below if $\mathbbm{1}_{x\geq y}\neq q(x, \omega)$ for a non-zero set of $x$.    
    For the evaluator's utility, we now claim:
    \begin{align}
        &\int_{\Theta} \int_{X} u(\theta, x, \omega) \apply(\theta) \left(\mathbbm{1}_{x\geq y} - q(x, \omega)\right)\de F(x\mid\theta)\de G(\theta\mid\omega)
        \nonumber
        \\
        \geq &\int_{\Theta}  u(\theta, y, \omega)  \int_{X}  \apply(\theta) \left(\mathbbm{1}_{x\geq y} - q(x, \omega)\right)\de F(x\mid\theta)\de G(\theta\mid\omega)
        \nonumber
        \\
        \geq & u(\theta^{\dagger}, y, \omega) \int_{\Theta} \int_{X} \apply(\theta) \left(\mathbbm{1}_{x\geq y} - q(x, \omega)\right)\de F(x\mid\theta)\de G(\theta\mid\omega)
        \label{eq:rearrange_to_standard_strict}
        \\
        = & 0.
        \nonumber
    \end{align}
    Indeed, the first inequality holds since $u$ is increasing while $\mathbbm{1}_{x\geq y} - q(x, \omega)$ weakly single-crosses $0$ from below at $y$; the second inequality holds since $u$ is increasing while \eqref{eq:rearrange_to_standard_SC} single-crosses $0$ from below at $\theta^{\dagger}$; the final equality follows from \eqref{eq:rearrange_to_standard}.
    
    In fact, since $u$ is strictly increasing, the inequality in \eqref{eq:rearrange_to_standard_strict} is strict if $\mathbbm{1}_{x\geq y}\neq q(x, \omega)$ for a non-zero set of $x$.
    Since $q(\cdot, \omega)$ is optimal for the evaluator, we conclude $q(x, \omega) = \mathbbm{1}_{x\geq y}$ for almost all $x$.
    In particular, the evaluator follows standard $\hat{x}(\omega) = y$ in state $\omega$.

    Finally, \eqref{eq:evaluator_IC} holds since else the evaluator would strictly prefer to not allocate following signal realizations in a neighborhood of $\hat{x}(\omega)$ (withholding goods is always budget feasible).
    \qed

\subsection{Proof of \headercref{Proposition}{{prop:optimal_cs}}}\label{appendix:public_state:optimal_cs}

    \textbf{Step 1. A relaxed problem}

    Consider the following family of problems, one for each state $\omega\in\Omega$:
    find $y\in X$ to maximize
    \begin{equation}\label{eq:relaxed_objective}
        U(y, \omega) = \int_{\Theta} \int_{X} u(\theta, x, \omega) H(\bar{F}(y\mid\theta)) \mathbbm{1}_{x\geq y} \de F(x\mid\theta) \de G(\theta\mid\omega).
    \end{equation}
    subject to 
    \begin{equation}\label{eq:relaxed_IC}
        \int_{\Theta} u(\theta, y, \omega) H(\bar{F}(y\mid\theta)) f(y\mid\theta) \de G(\theta\mid\omega) \geq 0.
    \end{equation}

    We next observe that in all equilibria and for all states $\omega$, the evaluator's utility conditional on state $\omega$ is at most the value of the above problem.
    Indeed, if the equilibrium evaluation standard is $\hat{x}(\omega)$, the evaluator's utility equals \eqref{eq:relaxed_objective} at $y = \hat{x}(\omega)$.
    Moreover, the evaluator's best reply implies that conditional on $y = \hat{x}(\omega)$ the evaluator weakly prefers allocating to withholding a good (withholding is always budget-feasible), implying \eqref{eq:relaxed_IC}.
    
    The remaining proof strategy is to, first, characterize solutions to the relaxed problem, and, second, show that all solutions to the relaxed problem are attainable in equilibrium. It follows that all evaluation standards of optimal equilibria must correspond to solutions of the relaxed problem, which will yield the desired comparative statics.

    For the next steps, fix $\hat{x}\colon\Omega\to X$ solving the relaxed problem.

    \medskip
    \textbf{Step 2. Characterizing the relaxed problem.}

    We show that $\hat{x}$ is decreasing. 
    
    First, we establish a key single-crossing property: for all $y, y^{\prime}\in X$ such that $y < y^{\prime}$, the difference $U(y, \omega) - U(y^{\prime}, \omega)$ is single-crossing from below in $\omega$.
    Take $\omega < \omega'$.
    We have
    \begin{align*}
        & U(y, \omega) \\
        & = \int_{\Theta} \int_{X} u(\theta, x, \omega) H(\bar{F}(y\mid\theta)) \mathbbm{1}_{x\geq y} f(x\mid\theta) g(\theta\mid\omega) \de x \de \theta \\
        & = \int_{\Theta} \tilde{u}(\theta, y, \omega) H(\bar{F}(y\mid\theta)) \bar{F}(y\mid\theta) g(\theta\mid\omega) \de \theta.
    \end{align*}
    Thus,
    \begin{align}
        &U(y, \omega) - U(y^{\prime}, \omega)
        \nonumber
        \\
        &=
        \int_{\Theta} \left(\tilde{u}(\theta, y, \omega) H(\bar{F}(y\mid\theta)) \bar{F}(y\mid\theta) - \tilde{u}(\theta, y', \omega) H(\bar{F}(y'\mid\theta)) \bar{F}(y'\mid\theta)\right) g(\theta\mid\omega) \de \theta.
        \label{eq:payoff_uncerainty:utility_difference}
    \end{align}
    According to \Cref{assumption:regular_interdependence}, the term in parenthesis is single-crossing from below as a function of $\theta$.
    Since $g$ is strictly logsupermodular, we obtain:
    \begin{align}
        &\sign\left(U(y, \omega) - U(y^{\prime}, \omega)\right)
        \nonumber
        \\
        &\leq
        \sign\left(
        \int_{\Theta} \left(\tilde{u}(\theta, y, \omega) H(\bar{F}(y\mid\theta)) \bar{F}(y\mid\theta) - \tilde{u}(\theta, y', \omega) H(\bar{F}(y'\mid\theta)) \bar{F}(y'\mid\theta)\right) g(\theta\mid\omega') \de \theta \right).
        \label{eq:payoff_uncerainty:selection_state_effect}
    \end{align}
    Note that the terms $\tilde{u}(\theta, y, \omega)$ and $\tilde{u}(\theta, y', \omega)$ are still evaluated at $\omega$.
    We have
    \begin{align}
        &\tilde{u}(\theta, y, \omega) H(\bar{F}(y\mid\theta)) \bar{F}(y\mid\theta) - \tilde{u}(\theta, y', \omega) H(\bar{F}(y'\mid\theta)) \bar{F}(y'\mid\theta)
        \nonumber
        \\
        &=
        \int_{X} u(\theta, x, \omega)\left(H(\bar{F}(y\mid\theta)) \mathbbm{1}_{x\geq y} - H(\bar{F}(y'\mid\theta)) \mathbbm{1}_{x\geq y'}\right) f(x\mid\theta)\de x.
        \label{eq:payoff_uncertainty:parenthesis_direct_state_effect}
    \end{align}
    Since $y < y'$, the term in the parenthesis is weakly positive at all $x$.
    Since $u$ is weakly increasing in the state, we find
    \begin{equation*}
        \eqref{eq:payoff_uncertainty:parenthesis_direct_state_effect} \leq 
        \int_{X} u(\theta, x, \omega')\left(H(\bar{F}(y\mid\theta)) \mathbbm{1}_{x\geq y} - H(\bar{F}(y'\mid\theta)) \mathbbm{1}_{x\geq y'}\right) f(x\mid\theta)\de x.
    \end{equation*}
    Inserting this upper bound into the right side of \eqref{eq:payoff_uncerainty:selection_state_effect}, we obtain
    \begin{align*}
        &\sign\left(U(y, \omega) - U(y^{\prime}, \omega)\right)
        \\
        &\leq
        \sign\left(
        \int_{\Theta} \left(\tilde{u}(\theta, y, \omega') H(\bar{F}(y\mid\theta)) \bar{F}(y\mid\theta) - \tilde{u}(\theta, y', \omega') H(\bar{F}(y'\mid\theta)) \bar{F}(y'\mid\theta)\right) g(\theta\mid\omega') \de \theta \right) \\
        &=\sign\left(U(y, \omega') - U(y^{\prime}, \omega')\right)
        .
    \end{align*}
    Thus, $\omega\mapsto U(y, \omega) - U(y^{\prime}, \omega)$ is single-crossing from below.
    To establish the strict single-crossing property, suppose $U(y, \omega) = U(y', \omega)$.
    Then, the difference
    \begin{equation*}
        \theta\mapsto
        \tilde{u}(\theta, y, \omega) H(\bar{F}(y\mid\theta)) \bar{F}(y\mid\theta) - \tilde{u}(\theta, y', \omega) H(\bar{F}(y'\mid\theta)) \bar{F}(y'\mid\theta)
    \end{equation*}
    must cross zero at an interior point $\theta_{0} \in (\ubar{\theta}, \bar{\theta})$ since, otherwise, the integrand in \eqref{eq:payoff_uncerainty:utility_difference} would be strictly positive everywhere or strictly negative everywhere, contradicting $U(y, \omega) = U(y', \omega)$.
    Given that the above difference strictly single-crosses zero from below at an interior point, strict logsupermodularity of $g$ yields
    \begin{align*}
        &U(y, \omega) - U(y^{\prime}, \omega)
        \nonumber
        \\
        &<
        \frac{g(\theta_{0}\mid \omega)}{g(\theta_{0}\mid\omega')}
        \int_{\Theta} \left(\tilde{u}(\theta, y, \omega) H(\bar{F}(y\mid\theta)) \bar{F}(y\mid\theta) - \tilde{u}(\theta, y', \omega) H(\bar{F}(y'\mid\theta)) \bar{F}(y'\mid\theta)\right) g(\theta\mid\omega') \de \theta.
    \end{align*}
    With this strict inequality, following the remainder of earlier argument yields $U(y, \omega') - U(y', \omega') > 0$.
    Thus, $\omega\mapsto U(y, \omega) - U(y^{\prime}, \omega)$ is strictly single-crossing from below.

    Now let $\omega, \omega^{\prime}\in\Omega$ be such that $\omega^{\prime} < \omega$.
    We show $\hat{x}(\omega) \leq \hat{x}(\omega^{\prime})$.
    Let $\tilde{y} \in (\hat{x}(\omega^{\prime}), \bar{x}]$ be an arbitrary point satisfying \eqref{eq:relaxed_IC} given $\omega^{\prime}$.
    By optimality, $U(\hat{x}(\omega^{\prime}), \omega^{\prime}) \geq U(\tilde{y}, \omega^{\prime})$.
    Since $\hat{x}(\omega^{\prime}) < \tilde{y}$, the single-crossing property implies $U(\hat{x}(\omega^{\prime}), \omega) > U(\tilde{y}, \omega)$.
    Moreover, since \eqref{eq:relaxed_IC} holds for $\hat{x}(\omega^{\prime})$ and $\tilde{y}$ given $\omega^{\prime}$---i.e. $\hat{u}(\hat{x}(\omega^{\prime}), \hat{x}(\omega^{\prime}), \omega^{\prime}) \geq 0$ and $\hat{u}(\tilde{y}, \tilde{y}, \omega^{\prime}) \geq 0$---\Cref{lemma:posterior_u_SCP} and $\omega > \omega^{\prime}$ imply $\hat{u}(\hat{x}(\omega^{\prime}), \hat{x}(\omega^{\prime}), \omega) \geq 0$ and $\hat{u}(\tilde{y}, \tilde{y}, \omega) \geq 0$.
    In particular, $\hat{x}(\omega^{\prime})$ and $\tilde{y}$ also satisfy \eqref{eq:relaxed_IC} given $\omega$.
    Thus, $U(\hat{x}(\omega^{\prime}), \omega) > U(\tilde{y}, \omega)$ implies that $\tilde{y}$ cannot be optimal given $\omega$.
    Since $\tilde{y} \in (\hat{x}(\omega^{\prime}), \bar{x}]$ was arbitrary, and since $\hat{x}(\omega)$ is optimal in the relaxed problem at $\omega$, we conclude $\hat{x}(\omega) \leq \hat{x}(\omega^{\prime})$.

    \medskip
    
    \textbf{Step 3. The relaxed problem is attainable.}

    Let $\hat{x}$ solve the relaxed problem.
    Consider the induced application number, 
    \begin{equation*}
        \omega\mapsto m(\hat{x}(\omega), \omega) = \int_{\Theta} H(\bar{F}(\hat{x}(\omega)\mid\theta)) \de G(\theta\mid\omega).
    \end{equation*}
    Since $\hat{x}$ is decreasing (by the previous step), the probability $H(\bar{F}(\hat{x}(\omega)\mid\theta))$ is increasing in $\omega$.
    By affiliation of signals and types, this probability is also increasing in $\theta$.
    By affiliation of types and states, it follows that $m(\hat{x}(\omega), \omega)$ is increasing in $\omega$, strictly so whenever $\hat{x}(\omega)\in (\ubar{x}, \bar{x})$.
    Let $b(\hat{x}(\omega), \omega) = \int_{\Theta} H(\bar{F}(\hat{x}(\omega)\mid\theta)) \bar{F}(\hat{x}(\omega)\mid\theta) \de G(\theta\mid\omega)$ be the spent budget in $\omega$ given $\hat{x}(\omega)$.
    
    Now consider the budget rule $\budget$ defined via the following case distinction for the application number $a$.
    If $a = 1$, let $\budget(a) = 1$.
    If $a \in (0, 1)$ is such that there exists $\omega\in\Omega$ satisfying $m(\hat{x}(\omega), \omega) = a$ and $\hat{x}(\omega) \in (\ubar{x}, \bar{x})$, then, noting that this $\omega$ is unique, let $\budget(a) = b(\hat{x}(\omega), \omega)$.
    Otherwise, let $\budget(a) = 0$.

    It is now straightforward to verify that the following strategy profile $(\apply, q)$ is feasible given $\budget$. 
    For all $(c, \theta, x, \omega)$, let $\apply(c, \theta, \omega) = \mathbbm{1}_{c \leq \bar{F}(\hat{x}(\omega)\mid\theta)}$ and $q(x, \omega) = \mathbbm{1}_{x\geq\hat{x}(\omega)}$.

    Moreover, the strategy profile $(\apply, q)$ clearly induces a utility of $U(\hat{x}(\omega), \omega)$ in each state $\omega$.
    Thus, the strategy profile attains the value of the relaxed problem.
    It remains to verify the strategy profile is an equilibrium.
    Agents are best replying by construction.
    
    Turning to the evaluator, fix $\omega$.
    If $\hat{x}(\omega) = \bar{x}$, then no agent applies, and hence the evaluator's best-reply constraint is trivial.
    
    Next, let $\hat{x}(\omega) \in (\ubar{x}, \bar{x})$.
    The proof of \Cref{lemma:threshold_eq} implies that the evaluator's best reply conditional on $\omega$ follows an evaluation standard $y$.
    The $y$ maximizes $y\mapsto \hat{U}(\hat{x}(\omega), y, \omega)$ (where $\hat{U}$ is defined in \eqref{eq:deviation_utility})
    subject to the budget constraint
    \begin{equation*}
        \int_{\Theta} H(\bar{F}(\hat{x}(\omega)\mid\theta)) \bar{F}(y \mid\theta) \de G(\theta\mid \omega) \leq \budget(m(\hat{x}(\omega), \omega)).
    \end{equation*}
    The derivative of the objective equals $- \hat{u}(\hat{x}(\omega), y, \omega)$.
    This derivative is weakly negative at $y = \hat{x}(\omega)$ (by \eqref{eq:relaxed_IC}), and \Cref{lemma:posterior_u_SCP} tells us that $- \hat{u}(\hat{x}(\omega), \cdot, \omega)$ is single-crossing from above. Thus, $\hat{U}(\hat{x}(\omega), \cdot, \omega)$ is decreasing above $\hat{x}(\omega)$.
    Thus, it is optimal to choose the minimum standard that satisfies the budget constraint.
    By construction, this minimum equals $\hat{x}(\omega)$.
    Thus, $\hat{x}(\omega)$ represents a best reply.
    
    Finally, let $\hat{x}(\omega) = \ubar{x}$.
    Then, all agents apply and we have to verify the evaluator finds it optimal to fund all agents; this follows from an argument analogous to the case $\hat{x}(\omega) \in (\ubar{x}, \bar{x})$, using that $\hat{x}(\omega)$ satisfies \eqref{eq:feasibility} and $f$ is logsupermodular.
    \qed

\subsection{Proof of \headercref{Corollary}{{cor:baseline_superprop_optimum}}}
    The corollary follows from \Cref{lemma:superprop_award} and decreasingness of $\hat{x}$ (\Cref{prop:optimal_cs}).
    \qed
    
\subsection{Proof of \headercref{Proposition}{{prop:subprop_cs}}}

    \textbf{Step 1. Equilibrium conditions.}
    We derive necessary and sufficient conditions for an evaluation standard $\hat{x}\colon\Omega\to X$ to represent an equilibrium.

    For all $y, y'\in X$ and $\omega\in\Omega$, recall from \eqref{eq:posterior_payoff_def} and \eqref{eq:deviation_utility} that $\hat{U}(y, y', \omega)$ denotes the evaluator's utility payoff conditional on state $\omega$, when the agents expect standard $y$ and the evaluator follows standard $y'$.

    When the state is $\omega$ and the agents expect standard $y$, using standard $y'$ is budget-feasible if and only if 
    \begin{equation*}
        \int_{\Theta} H(\bar{F}(y\mid\theta)) \bar{F}(y'\mid\theta)\de G(\theta\mid\omega) \leq \budget\left(\int_{\Theta} H(\bar{F}(y\mid\theta))\de G(\theta\mid\omega)\right).
    \end{equation*}
    After dividing both sides of the budget constraint by $\int_{\Theta} H(\bar{F}(y\mid\theta))\de G(\theta\mid\omega)$, the constraint reads:
    \begin{equation*}
        A(y, y', \omega) \leq \hat{\budget}(y, \omega),
    \end{equation*}
    where
    \begin{equation*}
        \hat{\budget}(y, \omega) = \frac{\budget\left(\int_{\Theta} H(\bar{F}(y\mid\theta)) \de G(\theta\mid\omega)\right)}{\int_{\Theta} H(\bar{F}(y\mid\theta)) \de G(\theta\mid\omega)}.
    \end{equation*}
    For later reference, note the integral $\int_{\Theta} H(\bar{F}(y\mid\theta)) \de G(\theta\mid\omega)$ is decreasing in $y$ but increasing in $\omega$.
    Thus, for subproportional $\budget$, the ratio $\hat{\budget}(y, \omega)$ is increasing in $y$ but decreasing in $\omega$.

    For $\hat{x}$ to represent an equilibrium, it is necessary and sufficient that, for all $\omega$, the standard $\hat{x}(\omega)$ maximizes $y\mapsto \hat{U}(\hat{x}(\omega), y, \omega)$ subject to $A(\hat{x}(\omega), y, \omega) - \hat{\budget}(\hat{x}(\omega), \omega) \leq 0$.

    \Cref{lemma:posterior_u_SCP} asserts that for all $y'\in X$ and $\omega\in\Omega$, the map $y\mapsto \hat{U}(y', y, \omega)$ is quasiconcave and has derivative $-\hat{u}(y', y, \omega)$.
    The value $y\mapsto A(\hat{x}(\omega), y, \omega)$ is decreasing in $y$.
    Consequently, $\hat{x}$ represents an equilibrium if and only if for all $\omega\in\Omega$ the standard $\hat{x}(\omega)$ satisfies at least one of the following:
    \begin{subequations}\label{eq:subprop_eq_conditions}
        \begin{align}
            \label{eq:subprop_eq_conditions:budget}
            \hat{u}(\hat{x}(\omega), \hat{x}(\omega), \omega) \geq 0 = A(\hat{x}(\omega), \omega) - \hat{\budget}(\hat{x}(\omega), \omega)
            \\
            \label{eq:subprop_eq_conditions:IC}
            \hat{u}(\hat{x}(\omega), \hat{x}(\omega), \omega) = 0 \geq A(\hat{x}(\omega), \omega) - \hat{\budget}(\hat{x}(\omega), \omega)
        \end{align}
    \end{subequations}
    In \eqref{eq:subprop_eq_conditions:budget}, the evaluator exhausts the budget and cannot lower the standard. In \eqref{eq:subprop_eq_conditions:IC}, the evaluator does not wish to lower the standard if this were budget-feasible.

    \medskip

    \textbf{Step 2. Equilibrium uniqueness.}

    Fix $\omega\in\Omega$.
    We show there exists a unique value $\hat{x}(\omega)$ satisfying at least one of \eqref{eq:subprop_eq_conditions:budget} and \eqref{eq:subprop_eq_conditions:IC}.
    \Cref{lemma:posterior_u_SCP} implies that $y\mapsto \hat{u}(y, y, \omega)$ is strictly single-crossing from below.
    \Cref{lemma:superprop_award} asserts that $y\mapsto A(y, \omega)$ is strictly decreasing.
    We also noted in Step 1 that $y\mapsto \hat{\budget}(y, \omega)$ is increasing (as a consequence of subproportionality of $\budget$).
    Consequently, $y\mapsto A(y, \omega) - \hat{\budget}(y, \omega)$ is strictly single-crossing from above.
    It follows that there exists at most one value $\hat{x}(\omega)$ satisfying at least one of \eqref{eq:subprop_eq_conditions:budget} and \eqref{eq:subprop_eq_conditions:IC}. 

    To show existence, note \eqref{assumption:non_triviality} implies $\hat{u}(y, y, \omega) > 0$ for $y$ sufficiently close to $\bar{x}$.
    For $y\to \bar{x}$, we get $A(y, y, \omega) \to 0$, by assumption \eqref{eq:non_trivial_limit_average_allocation_probability}.
    Meanwhile, subproportionality of $\budget$ implies that $\hat{\budget}(y, \omega)$ approaches $\sup_{a\in (0, 1]} \budget(a) / a$ as $y\to\bar{x}$.
    In particular, $A(y, y, \omega) - \hat{\budget}(y, \omega) < 0$ for $y$ sufficiently close to $\bar{x}$.
    One may verify $A(\ubar{x}, \ubar{x}, \omega) = 1 \geq \hat{\budget}(\ubar{x}, \omega)$.
    Consequently, there exists $\tilde{x}_{\budget} \in [\ubar{x}, \bar{x})$ such that $A(\tilde{x}_{\budget}, \tilde{x}_{\budget}, \omega) - \hat{\budget}(\tilde{x}_{\budget}, \omega) = 0$.
    If $\hat{u}(\tilde{x}_{\budget}, \tilde{x}_{\budget}, \omega) \geq 0$, then $\tilde{x}_{\budget}$ satisfies \eqref{eq:subprop_eq_conditions:budget} and we are done.
    Thus, suppose $\hat{u}(\tilde{x}_{\budget}, \tilde{x}_{\budget}, \omega) < 0$.
    Note that \eqref{assumption:non_triviality} implies $\hat{u}(y, y, \omega) > 0$ for $y$ sufficiently close to $\bar{x}$.
    Therefore, in this case, there exists $\tilde{x}_{\IC} \in (\ubar{x}, \bar{x})$ satisfying $\hat{u}(\tilde{x}_{\IC}, \tilde{x}_{\IC}, \omega) = 0$.
    We have $\tilde{x}_{\IC} > \tilde{x}_{\budget}$ since $y\mapsto \hat{u}(y, y, \omega)$ is strictly single-crossing from below.
    Since also $y\mapsto A(y, \omega) - \hat{\budget}(y, \omega)$ is strictly single-crossing from above, we conclude $A(\tilde{x}_{\IC}, \tilde{x}_{\IC}, \omega) - \hat{\budget}(\tilde{x}_{\IC}, \omega) \leq 0$.
    In particular, $\tilde{x}_{\IC}$ satisfies \eqref{eq:subprop_eq_conditions:IC} and we are done.

    \medskip

    \textbf{Step 3. Comparative statics in the state.}

    For all $\omega$, let $\tilde{x}_{\budget}(\omega)$ solve $A(\tilde{x}_{\budget}(\omega), \omega) - \hat{\budget}(\tilde{x}_{\budget}(\omega), \omega) = 0$. Existence is proven in Step 2.
    \Cref{lemma:superprop_award} asserts that $\omega\mapsto A(y, \omega)$ is increasing, strictly so if $y\in (\ubar{x}, \bar{x})$.
    We also noted in Step 1 that $\omega\mapsto \hat{\budget}(y, \omega)$ is decreasing (as a consequence of subproportionality of $\budget$).
    Since $y\mapsto A(y, \omega) - \hat{\budget}(y, \omega)$ is strictly single-crossing from above (Step 2), it follows $\tilde{x}_{\budget}(\omega)$ is increasing in $\omega$.

    Analogously, let $\tilde{x}_{\IC}(\omega) = \inf\lbrace y\colon \hat{u}(y, y, \omega) \geq 0\rbrace$. Existence is proven in Step 2.
    \Cref{lemma:posterior_u_SCP} asserts that for fixed $y$ the payoff $\omega \mapsto \hat{u}(y, y, \omega)$ is single-crossing from below, strictly so if $y \in (\ubar{x}, \bar{x})$.
    Since for fixed $\omega$ the payoff $y \mapsto \hat{u}(y, y, \omega)$ is strictly single-crossing from below, it follows that $\tilde{x}_{\IC}(\omega)$ is decreasing in $\omega$.

    For all $\omega$, the single-crossing properties with respect to the standard imply $\hat{x}(\omega) = \max\lbrace \tilde{x}_{\budget}(\omega), \tilde{x}_{\IC}(\omega)\rbrace$.
    Since $\tilde{x}_{\budget}$ is increasing while $\tilde{x}_{\IC}$ is decreasing, it follows that $\hat{x}$ is decreasing for sufficiently low states, then strictly increasing.
    \qed

\subsection{Proof of \headercref{Proposition}{{prop:uncountably_many_eq}}}
We begin by noting that, due to \Cref{assumption:additive_states,assumption:additive_logcav}, the spent budget and application number given an arbitrary standard $x$ and state $\omega$ are pinned down by the difference $x - \omega$.
Indeed, by a change of variables:
\begin{align*}
    b(x, \omega) 
    &= \int_{\Theta} H(\bar{F}(x\mid\theta)) \bar{F}(x\mid\theta) \de G(\theta\mid\omega)
    \\
    &= \int_{\Theta} H(\bar{\Phi}_{X}(x - \theta)) \bar{\Phi}_{X}(x - \theta) \phi_{\Theta}(\theta - \omega) \de \theta
    \\
    &= \int_{\mathbb{R}} H(\bar{\Phi}_{X}(r)) \bar{\Phi}_{X}(r) \phi_{\Theta}(x - \omega - r) \de r
    .
\end{align*}
Analogously,
\begin{equation*}
    m(x, \omega) = \int_{\mathbb{R}} H(\bar{\Phi}_{X}(r)) \phi_{\Theta}(x - \omega - r) \de r
\end{equation*}
Let us write $\tilde{b}(x - \omega) = b(x, \omega)$ and $\tilde{m}(x - \omega) = m(x, \omega)$.

Let $\Delta = \lbrace \hat{x}(\omega) - \omega \colon \omega\in\Omega\rbrace$ be the possible values for the difference $\hat{x}(\omega) - \omega$ across $\omega$.
Since $\hat{x}$ is optimal, $\hat{x}$ is decreasing. (By assumption $\hat{x}(\omega)$ is finite for all $\omega$.)
Thus, the difference $\hat{x}(\omega) - \omega$ is strictly decreasing and $\Delta$ is uncountable.
Let $\hat{y}\colon\Omega\to \mathbb{R}$ be an arbitrary measurable function such that $\hat{y}(\omega) \geq \hat{x}(\omega)$ and $\hat{y}(\omega) - \omega \in\Delta$ for all $\omega\in\Omega$.
The set of such $\hat{y}$ is uncountable since $\Delta$ is uncountable.\footnote{To see this, fix arbitrary $\delta_{0} \in \Delta$ such that $\inf\Delta < \delta_{0} < \sup\Delta$, which is possible since $\Delta$ is uncountable. Since $\delta_{0} \in \Delta$ and $\hat{x} - \id$ is strictly decreasing, there is a unique $\omega_{0}$ such that $\hat{x}(\omega_{0}) - \omega_{0} = \delta_{0}$. Now, let $\hat{y}(\omega) = \omega + \max\lbrace \hat{x}(\omega) - \omega, \delta_{0}\rbrace$ for all $\omega$. Thus, $\hat{y}\geq \hat{x}$ everywhere, and strictly so for states strictly above $\omega_{0}$. Moreover, $\hat{y} - \id$ maps to $\Delta$ and $\hat{y}$ is measurable. There are uncountably many choices of the initial $\delta_{0}$ since $\Delta$ is uncountable.}

We claim all such $\hat{y}$ define a non-trivial equilibrium.
Fix arbitrary $\omega$.
We have to verify budget feasibility and that the evaluator has a best reply of using standard $\hat{y}(\omega)$.
Since $\hat{y}(\omega) $ is finite for all $\omega$ and the cost distribution has full support on $[0, 1]$, the equilibrium is non-trivial.

Consider the budget. By assumption, $\hat{y}(\omega) - \omega \in \Delta$.
Hence, there exists $\omega'\in\Omega$ such that $\hat{y}(\omega) - \omega = \hat{x}(\omega') - \omega'$.
In particular, $\tilde{m}(\hat{y}(\omega) - \omega) = \tilde{m}(\hat{x}(\omega') - \omega')$ and $\tilde{b}(\hat{y}(\omega) - \omega) = \tilde{b}(\hat{x}(\omega') - \omega')$.
Recall that $\hat{x}$ is supported by a budget rule $\budget$ that is always exhausted.
In particular, the budget is exhausted in state $\omega'$, meaning $\tilde{b}(\hat{x}(\omega') - \omega') = \budget(\tilde{m}(\hat{x}(\omega') - \omega'))$.
We immediately obtain $\tilde{b}(\hat{y}(\omega) - \omega) = \budget(\tilde{m}(\hat{y}(\omega) - \omega))$, so that the budget is exactly exhausted in state $\omega$ by $\hat{y}(\omega)$.

We now claim it is a best reply for the evaluator to exhaust the budget in state $\omega$ using $\hat{y}(\omega)$ (when agents anticipate $\hat{y}(\omega)$).
From \eqref{eq:evaluator_IC} for $\hat{x}$, we know $\hat{u}(\hat{x}(\omega), \hat{x}(\omega), \omega) \geq 0$.
Now, $\hat{y}(\omega) \geq \hat{x}(\omega)$ and \Cref{lemma:posterior_u_SCP} imply $\hat{u}(\hat{y}(\omega), \hat{y}(\omega), \omega) \geq 0$.
It follows from \Cref{lemma:posterior_u_SCP} that the evaluator wishes to set a standard weakly below $\hat{y}(\omega)$. 
Since $\hat{y}(\omega)$ exactly exhausts the budget, the evaluator has a best reply of setting standard $\hat{y}(\omega)$ exactly.
\qed

\subsection{Proof of \headercref{Proposition}{{prop:adverse_optimality}}}
    As in the proof of \Cref{prop:uncountably_many_eq}, let $\tilde{b}(x - \omega) = b(x, \omega)$ and $\tilde{m}(x - \omega) = m(x, \omega)$ for all $x\in X$ and $\omega\in\Omega$.
    It holds $\tilde{m}(\delta) > 0$ whenever $\delta\in\mathbb{R}$.
    Analogously to \Cref{lemma:superprop_award}, one can show that the ratio $\frac{\tilde{b}(\delta)}{\tilde{m}(\delta)}$ is strictly decreasing in $\delta\in\mathbb{R}$. 
    
    For all $\delta\in\mathbb{R}$, let $\gamma(\delta) = 
    \tilde{b}(\delta) - \budget(\tilde{m}(\delta))$ be the spent budget minus the available budget when the difference between standard and state equals $\delta$.

    We distinguish two cases.

    \medskip

    \textbf{Case 1.}
    In the main case, suppose there exists $\delta\in\mathbb{R}$ such that $\gamma(\delta) > 0$.    
    Let $\delta_{0} = \max\lbrace\delta\in\mathbb{R}\colon \gamma(\delta) = 0\rbrace$.
    We argue that $\delta_{0}$ is well-defined. One may verify $\lim_{\delta\to\infty} \tilde{m}(\delta) = 0$, while $\liminf_{\mu\to 0}\budget(\mu) /\mu > 0$ and $\lim_{\delta\to\infty}\tilde{b}(\delta) / \tilde{m}(\delta) = 0$ hold by assumption.
    Thus, $\gamma(\delta) < 0$ for all sufficiently large $\delta$.
    By assumption, $\gamma(\delta) > 0$ for some $\delta$.
    Since $\budget$ is continuous by assumption, also $\gamma$ is continuous. Thus, $\delta_{0}$ is well-defined.

    For later reference, the above reasoning shows $\gamma(\delta) < 0$ for all $\delta\in (\delta_{0}, \infty)$.

    Let $p_{0} = \frac{\tilde{b}(\delta_{0})}{\tilde{m}(\delta_{0})}$ (noting $p_{0} \in [0, 1]$ since $\tilde{b} \leq \tilde{m}$).
    Consider the proportional budget with slope $p_{0}$, i.e. $\budget^{\ast}(\mu) = p_{0} \mu$ for all application numbers $\mu \in [0, 1]$.
    We claim that $\budget^{\ast}$ improves on $\budget$ in every state under adverse equilibrium selection.
    For later reference, notice $\budget^{\ast}(\tilde{m}(\delta_{0})) = \budget(\tilde{m}(\delta_{0}))$.

    Following the proof of \Cref{prop:subprop_cs}, a standard $\hat{x}$ represents an equilibrium under $\budget$ if and only if for all states it holds $\hat{u}(\hat{x}(\omega), \hat{x}(\omega), \omega) \geq 0 \geq \gamma(\hat{x}(\omega) - \omega)$, with at least one inequality holding as an equality.
    Here, $\hat{u}$ is defined in \eqref{eq:posterior_payoff_def}.
    
    For all $x\in X$ and $\omega\in\Omega$, let us also express $\hat{u}(x, x, \omega)$ via difference $\delta = x - \omega$:
    \begin{align*}
        \hat{u}(x, x, \omega) 
        &= \int_{\Theta} u(\theta, x, \omega) H(\bar{F}(x \mid\theta)) f(x\mid\theta) \de G(\theta\mid\omega).
        \\
        &= \int_{\mathbb{R}} u(\theta, x, \omega) H(\bar{\Phi}_{X}(x - \theta)) \phi_{X}(x - \theta) \phi_{\Theta}(\theta - \omega) \de \theta
        \\
        &= \int_{\mathbb{R}} u(r + \omega, x, \omega) H(\bar{\Phi}_{X}(x - \omega - r)) \phi_{X}(x - \omega - r) \phi_{\Theta}(r) \de r
        \\
        &= \int_{\mathbb{R}} u(r + \omega, \delta + \omega, \omega) H(\bar{\Phi}_{X}(\delta - r)) \phi_{X}(\delta - r) \phi_{\Theta}(r) \de r
        \\
        &\overset{\mathrm{def}}{=} \tilde{u}(\delta, \omega).
    \end{align*}
    One may verify that $\delta\mapsto\tilde{u}(\delta, \omega)$ is strictly single-crossing from below; the argument is analogous to \Cref{lemma:posterior_u_SCP}.\footnote{\Cref{assumption:cost_regularity} implies that $H(\bar{\Phi}_{X}(\delta - r))$ is logsupermodular in $(\delta, r)$. Also, $\phi_{X}(\delta - r)$ is strictly logsupermodular in $(\delta, r)$ by strict logconcavity of $\phi_{X}$. Also, $u$ is increasing in its first argument. Thus, for all fixed $\delta'$, the function 
    \begin{equation*}
        \delta\mapsto\int_{\mathbb{R}} u(r + \omega, \delta' + \omega, \omega) H(\bar{\Phi}_{X}(\delta - r)) \phi_{X}(\delta - r) \phi_{\Theta}(r) \de r
    \end{equation*}
    is strictly single-crossing from below. Since $u$ is also increasing in its second argument, $\tilde{u}(\delta, \omega)$ is single-crossing from below.
    }

    In this notation, an interior standard $\hat{x}(\omega)$ represents an equilibrium under $\budget$ in state $\omega$ if and only if, denoting $\delta_{\hat{x}} = \hat{x} - \id$, all $\omega\in\Omega$ satisfy $\tilde{u}(\delta_{\hat{x}}(\omega), \omega) \geq 0 \geq \gamma(\delta_{\hat{x}}(\omega))$, with at least one inequality holding as an equality.
    Meanwhile, an interior standard $\hat{y}$ represents an equilibrium under the $\budget^{\ast}$ in state $\omega$ if and only if, denoting $\delta_{\hat{y}}(\omega) = \hat{y}(\omega) - \omega$, it holds $\tilde{u}(\delta_{\hat{y}}, \omega) \geq 0 \geq \frac{\tilde{b}(\delta_{\hat{y}})}{\tilde{m}(\delta_{\hat{y}}(\omega)} - p_{0}$, with at least one inequality holding as an equality.

    For the proportional budget $\budget^{\ast}$, one can show that in each state $\omega$ there exists a unique interior equilibrium standard $\hat{y}$; the argument is analogous to that of \Cref{prop:subprop_cs} and uses that $\delta\mapsto\tilde{u}(\delta, \omega)$ is strictly single-crossing from below, while the ratio $\delta\mapsto\frac{\tilde{b}(\delta)}{\tilde{m}(\delta)}$ is strictly decreasing.
    
    We now claim that for all $\omega$ the interior $\budget^{\ast}$-equilibrium standard $\hat{y}$ is also an interior equilibrium standard under $\budget$.
    This claim implies $\ubar{U}(\budget^{\ast}) \geq \ubar{U}(\budget)$ since $\budget^{\ast}$ admits a unique interior equilibrium standard.
    
    Let $\omega\in\Omega$ be arbitrary.
    We distinguish two cases.
    
    First, let $\tilde{u}(\delta_{0}, \omega) \geq 0$.
    The definitions of $\delta_{0}$ and $p_{0}$ imply $0 = \tilde{b}(\delta_{0}) - p_{0}\tilde{m}(\delta_{0}) = \tilde{b}(\delta_{0}) - \budget(\tilde{m}(\delta_{0}))$.
    Since $\tilde{u}(\delta_{0}, \omega) \geq 0$ and $0 = \tilde{b}(\delta_{0}) - p_{0}\tilde{m}(\delta_{0})$, it follows that $\hat{y}(\omega) = \delta_{0} + \omega$ is the unique $\budget^{\ast}$-equilibrium standard in state $\omega$.
    The equality $0 = \tilde{b}(\delta_{0}) - \budget(\tilde{m}(\delta_{0}))$ implies that $\delta_{0} + \omega$ is also a $\budget$-equilibrium standard, as promised.

    Second, let $\tilde{u}(\delta_{0}, \omega) < 0$.
    Let $\Delta(\omega)$ solve $\tilde{u}(\Delta(\omega), \omega) = 0$ (existence follows from \eqref{assumption:non_triviality}).
    Since $\tilde{u}(\cdot, \omega)$ is single-crossing from below, it holds $\Delta(\omega) > \delta_{0}$.
    Since $\delta\mapsto\frac{\tilde{b}(\delta)}{\tilde{m}(\delta)}$ is decreasing, and using the definition of $p_{0}$, we find $\frac{\tilde{b}(\Delta(\omega))}{\tilde{m}(\Delta(\omega))} - p_{0} \leq \frac{\tilde{b}(\delta_{0})}{\tilde{m}(\delta_{0})} - p_{0} = 0$.
    It follows that $\hat{y}(\omega) = \Delta(\omega) + \omega$ is the unique $\budget^{\ast}$-equilibrium standard in state $\omega$.
    We argue that $\hat{y}(\omega)$ is also a $\budget$-equilibrium standard in state $\omega$.
    Indeed, since $\Delta(\omega) > \delta_{0}$, the construction of $\delta_{0}$ implies $\gamma(\Delta(\omega)) < 0$.
    Thus, $\tilde{u}(\Delta(\omega), \omega) = 0 \geq \gamma(\Delta(\omega)) $, immediately yielding that $\hat{x}(\omega) = \Delta(\omega) + \omega$ is a $\budget$-equilibrium standard.

    \medskip
    
    \textbf{Case 2.}
    For the second case, suppose $\gamma(\delta) \leq 0$ for all $\delta\in\mathbb{R}$, i.e. no matter $\delta$ the spent budget never exceeds the budget provided by $\budget$. 
    Now define $\budget^{\ast}$ by $\budget^{\ast}(m) = m$ for all $m$. 
    Consider the unique $\budget^{\ast}$-equilibrium (existence follows from \Cref{prop:subprop_cs}).
    Since $\budget^{\ast}$ supplies enough budget to fund all applicants, in each state in this equilibrium, either all agents apply and are approved, or the evaluator's \eqref{eq:evaluator_IC} constraint binds.
    Since $\gamma(\delta) \leq 0$ for all $\delta$, the same behavior is supported state-by-state by $\budget$.
    Thus, this equilibrium is also an equilibrium under $\budget$.
    Since this equilibrium was unique (among non-trivial ones) under $\budget^{\ast}$, the guarantee under $\budget^{\ast}$ is higher.

    \medskip
    \textbf{Completing the proof.}
    It remains to show that $\ubar{U}$ admits a maximizer among proportional rules.
    A proportional rule is identified by its slope $p_{0} \in [0, 1]$.
    Using \eqref{assumption:non_triviality}, one can verify that $p_{0} = 0$ (i.e. providing no budget) cannot be optimal.
    For $p_{0}\in (0, 1)$, there is a unique non-trivial equilibrium, as one can see by adapting the proof of \Cref{prop:subprop_cs}.
    For $p_{0} = 1$, budget feasibility is irrelevant; the necessary and sufficient condition for $\hat{x}(\omega)$ to be an equilibrium standard in an arbitrary state $\omega$ is $\hat{x}(\omega) = \inf\lbrace x\colon \hat{u}(x, x, \omega) \geq 0\rbrace$.
    Thus, each proportional rule induces a unique non-trivial equilibrium provided $p_{0} \in (0, 1]$.
    Regarding this equilibrium as a function of $p_{0}$, it follows easily from Dominated Convergence that $\ubar{U}(\budget)$ is continuous in the slope $p_{0}$ of the proportional rule $\budget$.
    Thus, $\ubar{U}$ admits a maximizer among proportional rules.
\qed 
\section{Proofs for hidden-state model (\headercref{Section}{{sec:hidden_state}})}\label{appendix:hidden_state}

\subsection{Proof of \headercref{Proposition}{{thm:aggregate_uncertainty_equilibrium}}}

\textbf{Step 1. A relaxed problem.}
As in the proof of \Cref{prop:optimal_cs}, we introduce a relaxed problem.
Let $Q$ be the set of measurable $q\colon X\times\Omega \to [0, 1]$.
The relaxed problem is to choose $q\in Q$ to maximize
\begin{equation}\label{eq:hidden_state:relaxed_objective}
    \int_{\Theta} u(\theta) H(\phi(\theta, q)) \phi(\theta, q) \de F(\theta)
\end{equation}
such that for all $x\in X$ and $\omega\in\Omega$,
\begin{equation}\label{eq:hidden_state_IC}
    q(x, \omega) \int_{\Theta} u(\theta) H(\phi(\theta, q))  f(\theta, x, \omega) \de\theta \geq 0.
\end{equation}

The relaxed problem is indeed a relaxation of the problem of optimizing over equilibria.
For an equilibrium $(q, \alpha)$, the evaluator's equilibrium utility is given by \eqref{eq:hidden_state:relaxed_objective}. Meanwhile, \eqref{eq:hidden_state_IC} asserts that the evaluator's posterior conditional on allocating is weakly positive, which is necessary for the evaluator's best reply.

\medskip

\textbf{Step 2. The relaxed problem admits a solution.}
The constraint set defined by \eqref{eq:hidden_state_IC} is non-empty; e.g. take $q(x, \omega) = 0$ for all $(x, \omega)$.
Regarded as bounded subset of $L^{2}(X\times\Omega, \Leb)$, the set $Q$ is weakly sequentially compact since all $q\in Q$ map to $[0, 1]$ (e.g. \citet[Corollary 4.7.9]{bogachev2007measure}).
Using that $u$, $H$, and $f$ are all continuous, and that $u$ is bounded, it follows readily that the objective \eqref{eq:hidden_state:relaxed_objective} is weakly continuous.
We claim the set of $q\in Q$ satisfying \eqref{eq:hidden_state_IC} is closed with respect to weak convergence. Existence then follows.

For an intermediate step, let $C$ be the Lebesgue measure of the compact set $X\times \Omega$.
For all $q\in Q$ and $\theta, \theta'\in\Theta$, it holds
\begin{align*}
    \vert \phi(\theta, q) - \phi(\theta', q) \vert &= \left\vert \int_{X\times\Omega} q(x, \omega) f(x, \omega\mid\theta) - q(x, \omega) f(x, \omega\mid\theta') \de(x, \omega) \right\vert \\
    &\leq \Vert q \Vert_{2} \Vert f(\cdot\mid\theta) - f(\cdot\mid\theta')\Vert_{2}.
    \\
    &\leq \sqrt{C} \Vert f(\cdot\mid\theta) - f(\cdot\mid\theta')\Vert_{2}.
\end{align*}
Since $f$ is continuous on the compact set $X\times\Theta$, it follows that the functions $\lbrace \phi(\cdot, q)\colon q\in Q\rbrace$ are uniformly equicontinuous on $\Theta$. Since $\Theta$ is compact, the Arzel{\`a}--Ascoli Theorem yields that this family of functions is compact in the supremum norm.

Now let $(q_{n})_{n\in\mathbb{N}}$ be a sequence in $Q$ satisfying \eqref{eq:hidden_state_IC} and converging weakly to $q\in Q$.
Let $V(x, \omega, q) = \int_{\Theta} u(\theta) H(\phi(\theta, q))  f(\theta, x, \omega) \de\theta$.
We have to show $q(x, \omega) V(x, \omega, q) \geq 0$ for almost all $(x, \omega)$.
We know $q_{n}(x, \omega) V(x, \omega, q_{n}) \geq 0$ for almost all $(x, \omega)$.
Since $\lbrace \phi(\cdot, q)\colon q\in Q\rbrace$ is compact in the supremum norm, and by possibly passing to a subsequence, let $(\phi(\cdot, q_{n}))_{n}$ converge. Since $(q_{n})_{n}$ converges weakly to $q$, the limit of $(\phi(\cdot, q_{n}))_{n}$ must be $\phi(\cdot, q)$.\footnote{Indeed, for all $\theta$, it holds $\lim_{n\to\infty}\phi(\theta, q_{n}) = \lim_{n\to\infty}\int_{X\times\Omega} q_{n}(x, \omega) f(x, \omega\vert\theta) \de (x, \omega) = \int_{X\times\Omega} q(x, \omega) f(x, \omega\vert\theta) \de (x, \omega) = \phi(\theta, q)$ since $f(\cdot\vert\theta)$ is continuous.}
Since $H$ is continuous on the compact interval $[0, 1]$ and hence uniformly continuous, we also have $\Vert H(\phi(\cdot, q_{n})) - H(\phi(\cdot, q)) \Vert_{\infty}\to 0$ as $n\to\infty$.
With this and using also continuity of $u$ and $f$, we get $\Vert V(\cdot, q) - V(\cdot, q_{n})\Vert_{\infty} \to 0$ as $n\to\infty$.
For notational conciseness, let $d_{q}(\cdot) = V(\cdot, q) - \max\lbrace 0, V(\cdot, q)\rbrace$, and let $d_{q_{n}}$ be defined analogously.
By the uniform convergence for $V$, also $\Vert d_{q_{n}} - d_{q}\Vert_{\infty}\to 0$.
We also abbreviate $q\cdot d_{q} = \int_{X\times\Omega} q(x, \omega) d_{q}(x, \omega)\de (x, \omega)$.
The inequality \eqref{eq:hidden_state_IC} implies $q_{n}\cdot d_{q_{n}} = 0$ for all $n$.
To establish \eqref{eq:hidden_state_IC} for $q$, we have to show $q\cdot d_{q} = 0$.
For all $n$, adding a zero to $q\cdot d_{q}$ shows:
\begin{align*}
    q\cdot d_{q} = q_{n} \cdot d_{q_{n}} + (q - q_{n}) \cdot d_{q} + q_{n} \cdot (d_{q} - d_{q_{n}}).  
\end{align*}
We have $q_{n} \cdot d_{q_{n}} = 0$ by \eqref{eq:hidden_state_IC} for $q_{n}$.
We have $(q - q_{n}) \cdot d_{q}\to 0$ by weak convergence.
We have $q_{n} \cdot (d_{q} - d_{q_{n}}) \to 0$ since $\Vert d_{q_{n}} - d_{q}\Vert_{\infty}\to 0$ (and $q_{n}$ maps to $[0, 1]$).
Thus, $q\cdot d_{q} = 0$, which yields \eqref{eq:hidden_state_IC} for $q$.

\medskip

\textbf{Step 3. Characterizing solutions to the relaxed problem.}
Call a set $A\subseteq\mathbb{R}^{2}$ an \emph{upper set} if $(x, \omega) \geq (x', \omega')$ and $(x', \omega') \in A$ imply $(x, \omega) \in A$.

Let $q$ solve the relaxed problem.
We show there exists an upper set $A \subseteq X\times\Omega$ such that $q = \mathbbm{1}_{A}$ almost everywhere.
Assume $q$ is strictly positive on a non-zero set, as else there is nothing to prove (put $A=\emptyset$).

Fix arbitrary $\omega\in\Omega$.
Recall that $\theta_{0}$ is the type where $u$ strictly single-crosses $0$ from below.
Find $\tilde{x}(\omega)\in X$ such that
\begin{equation}\label{eq:hidden_state_rearrange}
    \int_{X}\left(\mathbbm{1}_{x\geq \tilde{x}(\omega)} - q(x, \omega)\right) f(x, \omega\mid\theta_{0}) \de x = 0.
\end{equation}
Existence follows from the Intermediate Value theorem.
Let $\tilde{q}(x, \omega) = \mathbbm{1}_{x\geq \tilde{x}(\omega)}$ for all $x$.
Since $x\mapsto \tilde{q}(x, \omega) - q(x, \omega)$ weakly single-crosses $0$ at $\tilde{x}(\omega)$ and since $f$ is logsupermodular, the map
\begin{equation*}
    \theta\mapsto \int_{X}\left(\tilde{q}(x, \omega) - q(x, \omega)\right) f(x, \omega\mid\theta) \de x
\end{equation*}
is also single-crossing from below, and crosses $0$ at $\theta_{0}$.
In fact, since $f$ is strictly logsupermodular, this map is strictly single-crossing from below if $\tilde{q}(x, \omega)\neq q(x, \omega)$ for all $x$ in a non-zero set $X(\omega)$.

Integrating over $\omega\in\Omega$, we conclude that
\begin{equation*}
    \theta\mapsto \int_{\Omega}\int_{X}\left(\tilde{q}(x, \omega) - q(x, \omega)\right) f(x, \omega\mid\theta) \de x\de\omega = \phi(\theta, \tilde{q}) - \phi(\theta, q) 
\end{equation*}
is single-crossing from below at $\theta_{0}$.
Again, the crossing is strict if $\tilde{q} \neq q$ on a non-zero set.

Since $H$ is increasing, we also find that
\begin{equation*}
    \theta\mapsto 
     H(\phi(\theta, \tilde{q})) \phi(\theta, \tilde{q}) - H(\phi(\theta, q)) \phi(\theta, q) 
\end{equation*}
is single-crossing from below at $\theta_{0}$, strictly so if $\tilde{q}\neq q$ on a non-zero set.
(Here, we used $q\neq 0$ and that $H$ has a strictly positive density to conclude $H(\phi(\theta, q)) > 0$ for all $\theta$. From $q\neq 0$ and the construction of $\tilde{q}$ we also get $H(\phi(\theta, \tilde{q}))\neq 0$ for all $\theta$.)

Finally, since $u$ is strictly increasing and $u(\theta_{0}) = 0$, we conclude that all $\theta\in\Theta$ satisfy
\begin{equation}\label{eq:hidden_state_rearrange_profit}
    u(\theta)\left(H(\phi(\theta, \tilde{q})) \phi(\theta, \tilde{q}) - H(\phi(\theta, q)) \phi(\theta, q)\right) \geq 0,
\end{equation}
with a strict inequality if $\tilde{q} \neq q$.
For later reference, note that the same argument implies that all $\theta$ satisfy
\begin{equation}\label{eq:hidden_state_rearrange_profit:2}
    u(\theta) \left(H(\phi(\theta, \tilde{q}))  - H(\phi(\theta, q))\right) \geq 0.
\end{equation}

We now show $\tilde{q}$ is feasible for the constraint \eqref{eq:hidden_state_IC}.
Let $(x, \omega) $ be such that $\tilde{q}(x, \omega) > 0$ (as else \eqref{eq:hidden_state_IC} is immediate).
Thus, $x \geq \tilde{x}(\omega)$.
By \eqref{eq:hidden_state_rearrange}, for all $n\in\mathbb{N}$ there exists $x_{n}$ such that $x_{n} \leq x + 1/n$ and $q(x_{n}, \omega) > 0$.\footnote{Otherwise, there exists $n$ such that \begin{equation*} \int_{X} q(x'', \omega) f(x'', \omega\mid\theta_{0}) \de x'' = \int_{X} \mathbbm{1}_{x'' > x + 1/n} q(x'', \omega) f(x'', \omega\mid\theta_{0}) \de x'' < \int_{X} \mathbbm{1}_{x'' > x} f(x'', \omega\mid\theta_{0}) \de x'',\end{equation*} contradicting \eqref{eq:hidden_state_rearrange}}
Now, for all $n$, we claim
\begin{align*}
    0 
    \leq &\sign \int_{\Theta} u(\theta) H(\phi(\theta, q)) f(x_{n}, \omega, \theta) \de \theta \\
    \leq &\sign \int_{\Theta} u(\theta) H(\phi(\theta, q)) f(x + 1/n, \omega, \theta) \de \theta \\
    \leq &\sign \int_{\Theta} u(\theta) H(\phi(\theta, \tilde{q})) f(x + 1/n, \omega, \theta) \de \theta
    .
\end{align*}
Indeed, the first inequality follows from \eqref{eq:hidden_state_IC} for $q$ since $q(x_{n}, \omega) > 0$; the second inequality follows since $x_{n} \leq x + 1/n$ holds, while $u$ is increasing and $f$ is logsupermodular; the third inequality follows from \eqref{eq:hidden_state_rearrange_profit:2}.
Now take $n\to \infty$ to infer 
\begin{equation*}
    0 \leq \int_{\Theta} u(\theta) H(\phi(\theta, \tilde{q})) f(x, \omega, \theta) \de \theta,
\end{equation*}
which establishes \eqref{eq:hidden_state_IC} for $(x, \omega)$ under $\tilde{q}$.

Thus, $\tilde{q}$ is feasible for the relaxed problem.
The inequality \eqref{eq:hidden_state_rearrange_profit} implies that $\tilde{q}$ yields a strictly higher value if $\tilde{q} \neq q$ on a non-zero set.
Thus, $q(x, \omega) = \tilde{q}(x, \omega) = \mathbbm{1}_{x \geq \tilde{x}(\omega)}$ almost everywhere.

By an analogous argument, there exists a function $\tilde{\omega}\colon X\to\Omega$ such that $q(x, \omega) = \mathbbm{1}_{\omega \geq \tilde{\omega}(x)}$ almost everywhere.

It follows that $q$ (is almost everywhere equal to a function that) is weakly increasing in both arguments and only takes values in $\lbrace 0, 1\rbrace$. 
Thus, $q = \mathbbm{1}_{A}$ almost everywhere for some upper set $A$.

\medskip

\textbf{Step 4. Implementing the relaxed problem in equilibrium.}
Let $q = \mathbbm{1}_{A}$ for some upper set $A$ solve the relaxed problem. We show there exists an equilibrium in which the evaluator's utility equals the value of the relaxed problem.
Assume $q \neq 0$, since else there is nothing to prove (set a constant budget of $0$).
Let $\alpha(c, \theta) = \mathbbm{1}_{c\leq \phi(\theta, q)}$.

Since $(x, \omega)\mapsto \mathbbm{1}_{(x, \omega)\in A}$ is increasing, logsupermodularity of $f$ implies that $\phi(\theta, q)$ is strictly increasing in $\theta$.
Therefore, the application number
\begin{equation*}
    m(\omega, q) = \int_{\Theta} H(\phi(\theta, q)) \de F(\theta\mid\omega)
\end{equation*}
is increasing in $\omega$.
In fact, $m(\omega, q)$ is strictly increasing in $\omega$ unless $q = 1$ almost everywhere.

Now let
\begin{equation*}
    \phi(\theta, \omega, q) = \int_{X} q(x, \omega) f(x\vert\theta, \omega) \de x
\end{equation*}
be the allocation probability conditional on type $\theta$ and state $\omega$.
Since $q$ is weakly increasing in both arguments, logsupermodularity of $f$ yields that $\phi(\theta, \omega, q)$ is weakly increasing in $\theta$ and $\omega$.

First, suppose $q = 1$ does not hold almost everywhere. In particular, $m(\omega, q)$ strictly increases in $\omega$.
From here, it is easy to see that there is a budget $\budget$ such that $(\alpha, q)$ is feasible given $\budget$.
Namely, let $b(\omega, q) = \int_{\Theta} H(\phi(\theta, q)) \phi(\theta, \omega, q) \de F(\theta\mid\omega)$ be the spent budget under $q$ in state $\omega$. For all $\mu\in m(\Omega, q)$, put $\budget(\mu) = b(m^{-1}(\mu, q), q)$, where $m(\Omega, q)$ is the image of $\Omega$ under $m(\cdot, q)$, and $m^{-1}(\cdot, q)$ is the inverse of the continuous, strictly monotone function $m(\cdot, q)$.

Clearly, $(\alpha, q)$ induces the value of the relaxed problem as the principal's utility.
We show $(\alpha, q)$ is an equilibrium given $\budget$.
By construction, $\alpha$ is a best reply.
Turning to the evaluator, fix arbitrary $\omega\in\Omega$.
Conditional on $\omega$, the available budget is $b(\omega, q)$.
We have to show the evaluator optimally allocates according to $x\mapsto \mathbbm{1}_{(x, \omega) \in A}$.
Since $A$ is an upper set, we have $\mathbbm{1}_{(x, \omega) \in A} = \mathbbm{1}_{x \geq \hat{x}(\omega)}$ (almost everywhere) for $\hat{x}(\omega) = \inf\lbrace x'\colon (x', \omega) \in A\rbrace$.
By familiar arguments, the evaluator best replies by following some standard $\tilde{x}$, i.e. allocating according to $x\mapsto \mathbbm{1}_{x\geq \tilde{x}}$.
We argue $\tilde{x} = \hat{x}(\omega)$ is optimal.
The constraint \eqref{eq:hidden_state_IC} implies that the evaluator's posterior allocation payoff is weakly positive conditional on all $x$ such that $x \geq \hat{x}(\omega)$.
By construction of the budget $b(\omega, q)$, allocating according to $\mathbbm{1}_{x \geq \hat{x}(\omega)}$ exactly exhausts the budget.
Thus, $\tilde{x} = \hat{x}(\omega)$ is optimal.

Second, suppose $q = 1$ almost everywhere. Then all agents apply, $m(\omega, q) = 1$ for all $\omega$. In this case, it is easy to see that a constant budget of $1$ yields an equilibrium with the claimed properties.

\medskip

\textbf{Step 5. Superproportionality.}
It remains to show that the supporting budget constructed in the previous step is superproportional.
Since applications $m(\omega, q)$ are strictly increasing in the state, we may equivalently show that $b(\omega, q) / m(\omega, q)$ weakly increases in the state.
For all $\omega$, we have
\begin{align*}
    \frac{b(\omega, q)}{m(\omega, q)} &= \frac{\int_{\Theta} H(\phi(\theta, q)) \phi(\theta, \omega, q) f(\theta\mid\omega) \de \theta}{\int_{\Theta} H(\phi(\theta, q)) f(\theta\mid\omega) \de \theta}.
\end{align*}
In view of, e.g. Theorem 2.2. of \citet{karlin1980classes}, this ratio weakly increases in $\omega$ since $f$ is logsupermodular while, as observed earlier, $\phi(\theta, q)$ and $\phi(\theta, \omega, q)$ are increasing in $(\theta, \omega)$.
\qed

\section{Multiple groups}\label{appendix:multiple_group}

Here, we introduce and discuss a setting with multiple groups where the evaluator faces a global budget constraint. We analyze optimal budgets and contrast them with a class of subproportional budgets (defined in \Cref{appendix:multiple_groups:subproportional_budgets}).

\subsection{Setup}\label{appendix:multiple_groups:setup}
There is a unit mass of agents split across $n\in \mathbb{N}$ groups, where $n\geq 2$. Let $[n] = \lbrace 1, \ldots, n\rbrace$. 
Let $p_{i} \in (0, 1)$ denote the share of agents in group $i$, so that $\sum_{i\in [n]} p_{i} = 1$.
We use $u_{i}$, $F_{i}$, $G_{i}$, and $H_{i}$, respectively, to denote the evaluator's payoffs and the distributions of signals, types, and costs in group $i$, respectively.
States, types, and signals are independent across groups.

Two important differences to the baseline model are as follows.
First, for all $i\in [n]$, we assume that the type $\theta_{i}\in\Theta_{i}$ pins down the evaluator's payoff $u_{i}(\theta_{i})$.
Moreover, $u_{i}(\theta_{i}) \geq 0$, so that the evaluator wishes to fund all agents. As in the baseline, $u_{i}$ is strictly increasing in the type.

Second, the evaluator faces a budget constraint of $\kappa \in (0, 1)$ across groups. A budget rule is a function $\budget\colon [0, 1]^{n} \to [0, 1]^{n}$ such that all $m\in [0, 1]^{n}$ satisfy $\sum_{i\in [n]} p_{i} \budget_{i}(m) \leq \kappa $.
Here, $\budget_{i}(m)$ is the budget made available for distribution \emph{within} group $i$ when the profile of application numbers across groups is $m$.

As a convenient assumption, we impose that for every group $i$,
\begin{equation}\label{eq:multiple_groups:large_groups}
    \kappa \leq p_{i}.
\end{equation}
That is, each group is so large as to be able to exhaust the global budget.
This assumption is easily relaxed, but several definitions would be more tedious due to boundary conditions (e.g. when defining evaluation standards that exhaust a certain budget). 

Given that the evaluator's payoff $u$ is weakly positive, the evaluator will exhaust the budget within each group, and there allocates to the agents receiving the highest signals.
Equilibrium is therefore characterized by evaluation standards $\hat{x}\colon \times_{i\in [n]} \Omega_{i} \to \times_{i\in [n]} X_{i}$.

Expecting a generic evaluation standard $y_{i}\in X_{i}$, a $\theta_{i}$-type agent applies with ex-ante probability $H_{i}(\bar{F}_{i}(y_{i}\mid\theta_{i}))$.
Therefore, in state $\omega_{i}\in\Omega_{i}$, the standard $y_{i}$ induces the following application number $m_{i}(y_{i}, \omega_{i})$ and spent budget $b_{i}(y_{i}, \omega_{i})$:
\begin{align*}
    \hat{m}_{i}(y_{i}, \omega_{i}) &= \int_{\Theta_{i}} H_{i}(\bar{F}_{i}(y_{i}\mid\theta_{i})) \de G_{i}(\theta_{i}\mid\omega_{i})
    ;
    \\
    \hat{b}_{i}(y_{i}, \omega_{i}) &= \int_{\Theta_{i}} H_{i}(\bar{F}_{i}(y_{i}\mid\theta_{i})) \bar{F}_{i}(y_{i}\mid\theta_{i}) \de G_{i}(\theta_{i}\mid\omega_{i})
    .
\end{align*}

The evaluation standards $\hat{x}$ form an \emph{equilibrium} given $\budget$ if the budget is exhausted in each group and each state profile: for all $i\in [n]$ and $\omega\in \times_{j\in [n]} \Omega_{j}$,
\begin{equation*}
    p_{i} \hat{b}_{i}(\hat{x}_{i}(\omega), \omega_{i}) = p_{i} B_{i}\left( (\hat{m}_{j}(\hat{x}_{j}(\omega), \omega_{j}))_{j\in [n]} \right)
    .
\end{equation*}
Naturally, $\hat{x}_{i}(\omega)$ may depend on the entire state profile $\omega$.

The evaluator's payoff from group $i\in [n]$ given standard $y_{i}\in X_{i}$ and state $\omega_{i}\in\Omega_{i}$ equals
\begin{equation*}
    U_{i}(y_{i}, \omega_{i}) = 
    \int_{\Theta_{i}}\int_{X_{i}} u_{i}(\theta_{i})  H_{i}(\bar{F}_{i}(y_{i} \mid \theta_{i})) \mathbbm{1}_{x_{i} \geq y_{i}} \de F_{i}(x_{i}\mid\theta_{i}) \de G_{i}(\theta_{i}\mid\omega_{i}).
\end{equation*}
The evaluator's equilibrium utility thus equals $\mathbb{E}_{\bm{\omega}}[\sum_{i\in [n]} p_{i} U_{i}(\hat{x}_{i}(\bm\omega), \bm\omega_{i})]$.
A budget with associated equilibrium standards is optimal if it maximizes the evaluator's equilibrium utility across equilibria.

We define a class of subproportional budget rules in \Cref{appendix:multiple_groups:subproportional_budgets} further ahead.

\subsection{Assumptions}\label{appendix:multiple_groups:assumptions}
Here, we collect some additional assumptions on the distributions of signals and types that we will invoke as needed.
Not all upcoming results depend on all of these assumptions; we will indicate the individual dependence.

We assume throughout that all optimal equilibria are interior: for all $i$ and $\omega$,
\begin{equation}\label{eq:multiple_groups:optimal_interiority_assumption}
    0 < \hat{b}_{i}(\hat{x}_{i}(\omega), \omega_{i}) < \min\lbrace 1, \kappa / p_{i}\rbrace.
\end{equation}
This rules out optimally providing the entire budget to a single group, which can be relaxed without additional insights, but some steps would be more tedious due to boundary constraints.
Our other assumption \eqref{eq:multiple_groups:large_groups} implies that \eqref{eq:multiple_groups:optimal_interiority_assumption} is equivalent to $0<\hat{b}_{i}(\hat{x}_{i}(\omega), \omega_{i}) <1$.

We shall use the next assumption to argue that the problem of choosing an optimal budget is concave, in a suitable sense.
For all $i\in [n]$ and $p \in [0, 1]$, let $\psi_{i}(p) = H_{i}(p) + p h_{i}(p)$.
\begin{assumption}\label{assumption:strong_cost_regularity}
    For all $i\in [n]$, the term $\psi_{i}(\bar{F}_{i}(y_{i}\mid\theta_{i})) f_{i}(y_{i}\mid\theta_{i})$ is strictly logsupermodular in $(y_{i}, \theta_{i}) \in X_{i}\times\Theta_{i}$. 
\end{assumption}

A sufficient condition for \Cref{assumption:strong_cost_regularity} is that $\psi_{i}$ is geometrically concave, since in this case $\psi_{i}(\bar{F}_{i}(y_{i}\mid\theta_{i}))$ is weakly logsupermodular
and $f_{i}(y_{i}\mid\theta_{i})$ is already strictly logsupermodular.
To give a concrete example, consider a power distribution, $H_{i}(p) = p^{\rho_{i}}$ for some $\rho_{i} \in (0, \infty)$ and all $p \in [0, 1]$. In this case, $H_{i}(p) + p h_{i}(p) = (1 + \rho_{i}) p^{\rho_{i}}$, which is geometrically linear.

The next two assumptions are the analogues of \Cref{assumption:additive_logcav,assumption:additive_states} for multiple groups.
\begin{assumption}\label{assumption:additive_logcav_restated}
    For all $i\in [n]$ and all $\omega_{i}\in\Omega_{i}$, the type density $g_{i}(\cdot\mid\omega_{i})$ is strictly logconcave.
    For all $i\in [n]$ there exists a CDF $\Phi_{i, X_{i}}$ with a strictly positive, strictly logconcave density $\phi_{i, X_{i}}$ such that $F_{i}(y_{i}\mid\theta_{i}) = \Phi_{i, X_{i}}(y_{i} - \theta_{i})$ for all $y_{i}\in X_{i}$ and $\theta_{i}\in\Theta_{i}$.
\end{assumption}

\begin{assumption}\label{assumption:additive_states_restated}
    For all $i\in [n]$, let states $\bm{\omega}_{i}$ and $\bm{\theta}_{i}$ be additively related, i.e. there exists a CDF $\Phi_{i, \Theta_{i}}$ with a strictly positive, strictly logconcave density $\phi_{i, \Theta_{i}}$ such that all $\theta_{i}\in\Theta_{i}$ and $\omega_{i}\in\Omega_{i}$ satisfy $G_{i}(\theta_{i}\mid\omega_{i}) = \Phi_{i, \Theta_{i}}(\theta_{i} - \omega_{i})$.
\end{assumption}
\Cref{assumption:additive_logcav_restated,assumption:additive_states_restated} are used to gain traction when analyzing optimal budgets as well as when analyzing a given subproportional rule. Moreover, the assumptions will guarantee equilibrium uniqueness for subproportional rules.

Finally, we impose a condition on the limit average allocation probability in each field. Specifically, when $m_{i}(y_{i}, \omega_{i}) > 0$, let
\begin{equation*}
    A_{i}(y_{i}, \omega_{i}) = \frac{\hat{b}_{i}(y_{i}, \omega_{i})}{\hat{m}_{i}(y_{i}, \omega_{i})}
\end{equation*}
be the average allocation probability in field $i$ with standard $y_{i}$ and state $\omega_{i}$. We shall impose
\begin{equation}\label{eq:limit_group_nontrivial_average_allocation_probability}
    \forall i\in [n],\omega_{i}\in\Omega_{i},\quad \limsup_{y_{i}\to\bar{y}_{i}} A_{i}(y_{i}, \omega_{i}) = 0.
\end{equation}
This condition is useful for proving existence of interior equilibria.

\subsection{Optimal budgets}\label{appendix:multiple_groups:optimal_budgets}

We characterize how optimal budgets respond to states.
As a first step, we argue it is without loss to consider a relaxed problem in which the budget can be conditioned directly on the profile of states.
The advantage of this relaxation is that the evaluator can maximize independently for each state profile $\omega$.

We next describe the relaxed problem.
Given $\omega \in \times_{i\in [n]} \Omega_{i}$ and arbitrary budget profile $b \in [0, 1]^{n}$ such that $\sum_{i\in [n]} p_{i} b_{i} \leq \kappa$, the evaluator's payoff $\hat{U}_{i}(b_{i}, \omega_{i})$ from each group $i$ is given by $\hat{U}_{i}(b_{i}, \omega_{i}) = U_{i}(z_{i}(b_{i}, \omega_{i}), \omega_{i})$, where $z_{i}(b_{i}, \omega_{i})$ is the standard that exhausts the budget in group $i$:\footnote{The standard exists, by continuity and since the integral evaluates to $0$ and $1$, respectively, for a standard of $\bar{x}_{i}$ and $\ubar{x}_{i}$, respectively. The standard is unique, by strict monotonicity of the integral.}
\begin{equation*}
    \int_{\Theta_{i}} H_{i}(\bar{F}_{i}(z_{i}(b_{i}, \omega_{i})\mid \theta_{i})) \bar{F}_{i}(z_{i}(b_{i}, \omega_{i})\mid \theta_{i}) \de G_{i}(\theta_{i}\mid\omega_{i}) = b_{i}
    .
\end{equation*}
In the relaxed problem, the evaluator chooses a Borel-measurable function $b^{\ast}\colon\times_{i}\Omega_{i}\to [0, 1]^{n}$ to maximize $\mathbb{E}_{\bm{\omega}}[\sum_{i\in [n]} p_{i} \hat{U}_{i}(b_{i}^{\ast}(\bm{\omega}), \bm{\omega}_{i})$ subject to $\sum_{i\in [n]} p_{i} b_{i}^{\ast}(\omega) \leq \kappa$ for all $\omega$. The relaxed problem has a solution since the objective can be maximized separately for each state profile, while at each profile a standard continuity-compactness argument applies.

It is clear that the evaluator is weakly better off in the relaxed problem than in equilibrium. Indeed, an equilibrium standard $\hat{x}$ induces the profile of spent budgets $(\hat{b}_{i}(\hat{x}_{i}(\omega), \omega_{i}))_{i}$ for each state profile $\omega_{i}$, and the function $\omega\mapsto (\hat{b}_{i}(\hat{x}_{i}(\omega), \omega_{i}))_{i}$ is feasible in the relaxed problem.

The next lemma verifies that, conversely, the evaluator can also attain solutions to the relaxed problem. 
\begin{lemma}\label{lemma:multiple_groups_relaxed_attainment}
    If \Cref{assumption:additive_states_restated,assumption:additive_logcav_restated} hold, then there exists a budget rule and an associated equilibrium in which the evaluator's utility equals the evaluator's optimal utility in the relaxed problem. 
\end{lemma}
The argument does not rely on optimality.
Instead, as already noted in the main text, under \Cref{assumption:additive_states_restated,assumption:additive_logcav_restated}, in a given field $i$ both the spent budget and application number are pinned down by the difference $\delta_{i} = x_{i} - \omega_{i}$ of the standard $x_{i}$ and state $\omega_{i}$. Moreover, the application number is strictly monotonically decreasing in this difference. Therefore, if multiple state profiles induce the same application number in field $i$, then the associated difference $\delta_{i}$ must be constant across those state profiles. Therefore, also the spent budget (in field $i$) must be constant across those state profiles. This allows to reverse engineer a budget rule (that may only condition on the profile of application numbers) to provide the spent budget levels in each field and at each state profile.

The relaxed problem is most tractable if $\hat{U}_{i}(b_{i}, \omega_{i})$ is a concave function of $b_{i}$, for each $i$.
We establish concavity in the next lemma using \Cref{assumption:strong_cost_regularity}.
\begin{lemma}\label{lemma:multiple_group:concavity}
    If \Cref{assumption:strong_cost_regularity} holds, then for all $i \in [n]$  the payoff $\hat{U}_{i}(b_{i}, \omega_{i})$ is supermodular in $(b_{i}, \omega_{i})$ and strictly concave in $b_{i}$.
\end{lemma}

\Cref{lemma:multiple_group:concavity} allows a first-order approach to optimal budgets.
We can then establish:
\begin{proposition}\label{prop:multiple_group:optimal_cs}
    Let \Cref{assumption:strong_cost_regularity,assumption:additive_states_restated,assumption:additive_logcav_restated} hold.
    If $(\budget, \hat{x})$ is optimal, then for all $i, j\in [n]$ such that $i\neq j$ the spent budget $b_{i}(\omega)$ is strictly increasing in $\omega_{i}$ but decreasing in $\omega_{j}$; meanwhile, the standard $\hat{x}_{i}(\omega)$ $(= z_{i}(b_{i}(\omega), \omega_{i}))$ is increasing in $\omega_{j}$.
\end{proposition}

\subsection{Subproportional budgets}\label{appendix:multiple_groups:subproportional_budgets}
We contrast optimal rules with a class of \emph{subproportional} $\budget$.
Specifically, $\budget$ is \emph{subproportional} if each of the following hold.
\begin{enumerate}
    \item In each field $i$, the budget-per-applicant is bounded away from zero:
    \begin{equation}
        \liminf_{\mu_{i}\to 0}\inf_{\mu_{-i}\in (0, 1]^{n-1}} \frac{\budget_{i}(\mu)}{\mu_{i}} > 0.
    \end{equation}
    \item $\budget$ is continuous on $[0, 1]^{n}$ and differentiable on $(0, 1]^{n}$. For all $\mu\in(0, 1]^{n}$, let $\beta(\mu) = \left(\partial_{\mu_{j}} (\budget_{i}(\mu) / \mu_{i})\right)_{i, j}$ be the Jacobian of the budget-per-applicant $(\budget_{i}(\mu) / \mu_{i})_{i}$.
    \item For each subset $I\subseteq [n]$, let $\det\left(-\beta(\mu)_{I}\right)$ be weakly positive, where $\beta(\mu)_{I}$ is the submatrix of $\beta(\mu)$ corresponding to the rows and columns $I$.
\end{enumerate}
This definition relaxes the multivariate subproportionality notion of \citet[see their Online Appendix]{adda2024grantmaking}.
The third condition is key and generalizes subproportionality from the single-group model (see \Cref{sec:public_state:subproportional}) to this multivariate setting.

A leading a leading example, for weights $(\rho_{i})_{i}\in \R_{++}^{n}$ for each field and a cap $\kappa' \in [0, \kappa]$, consider a \emph{weighted proportional rule}:
\begin{equation*}
    \budget_{i}^{\rho, \kappa'}(m) =  \frac{\rho_{i} m_{i}}{\sum_{j\in[n]} \rho _{j} p_{j} m_{j}} \kappa'
\end{equation*}
for all $m$ and $i$ whenever $m\neq 0$, and $\budget_{i}^{\rho, \kappa'}(0)=0$ otherwise.
This rule allocates a portion of $\kappa'$ to each field that is proportional to the number of applications in that field.
(The assumption \eqref{eq:groups_weighted_budget} implies $\budget_{i}^{\rho, \kappa'}(m) \leq 1$, so that $\budget^{\rho, \kappa'}$ is indeed a budget rule as defined above.)

Say an equilibrium $(\budget, \hat{x})$ is \emph{non-trivial} if for all state profiles $\omega\in\times_{i\in [n]} \Omega_{i}$ and in all groups $i\in [n]$ a non-zero mass of agents apply, $m_{i}(\hat{x}_{i}(\omega), \omega_{i})$.  
The following proposition can be extended to equilibria in which in some states and in some group no agents apply, but with more tedious notation and no additional insights.

\begin{proposition}\label{prop:multiple_group:proportional}
    Let \Cref{assumption:additive_logcav_restated,assumption:additive_states_restated} and \eqref{eq:limit_group_nontrivial_average_allocation_probability} hold.
    Let $\budget$ be subproportional.
    Then, $\budget$ admits a unique non-trivial equilibrium $\hat{x}$.
    For all $i\in [n]$, the difference $\hat{x}_{i}(\omega) - \omega_{i}$, the budget $b_{i}(\hat{x}_{i}(\omega), \omega_{i})$, and the application number $m_{i}(\hat{x}_{i}(\omega), \omega_{i})$ are all constant in the state profile $\omega\in\times_{i\in [n]}\Omega_{i}$.
\end{proposition}

\subsection{Equilibrium multiplicity and adverse selection}

As in the single-group model, we first show that optimal budgets may induce severe equilibrium multiplicity.

\begin{proposition}\label{prop:group_multiplicity}
    Let \Cref{assumption:additive_logcav_restated,assumption:additive_states_restated,assumption:strong_cost_regularity} hold.
    If $(B, \hat{x})$ is optimal, then $B$ admits uncountably many non-trivial equilibria.
\end{proposition}

Next, we show that a weighted proportional rule, defined below, emerges as optimal if one evaluates budgets via an adversely selected (non-trivial) equilibrium.
Say a budget $B$ is \emph{admissible} if it is continuous and satisfies, for each $i\in[n]$,
\begin{equation*}
    \liminf_{\mu_i\searrow 0}
    \inf_{\mu_{-i}\in(0,1]^{n-1}}
    \frac{B_i(\mu)}{\mu_i}>0.
\end{equation*}
The existence argument in the proof of \Cref{prop:multiple_group:proportional} shows that every admissible budget has a non-trivial equilibrium.
Let $\hat{X}(B)$ be the set of standards belonging to such equilibria. Define the guarantee
\begin{equation*}
    \ubar{U}(B)
    =
    \inf_{\hat{x}\in\hat{X}(B)}
    \mathbb{E}\left[
        \sum_{i\in[n]}p_i U_i(\hat{x}_i(\omega),\omega_i)
    \right].
\end{equation*}

For weights $(\rho_{i})_{i}\in \R_{++}^{n}$ for each field and a cap $\kappa' \in [0, \kappa]$, recall the \emph{weighted proportional rule}:
\begin{equation}\label{eq:groups_weighted_budget}
\budget_{i}^{\rho, \kappa'}(m) =  \frac{\rho_{i} m_{i}}{\sum_{j\in[n]} \rho _{j} p_{j} m_{j}} \kappa'
\end{equation}
whenever $m\neq 0$, and $\budget_{i}^{\rho, \kappa'}(0)=0$ otherwise.

\begin{proposition}\label{prop:groups_adverse}
    Let \Cref{assumption:additive_logcav_restated,assumption:additive_states_restated,assumption:strong_cost_regularity} hold.
    There exists an admissible weighted proportional budget $\budget^{\rho,\kappa'}$ that maximizes $\ubar{U}$ across admissible budgets.
\end{proposition}

\subsection{Proofs for \headercref{Appendix}{appendix:multiple_group}}\label{appendix:multiple_group_proofs}

\subsubsection{Proof of \headercref{Lemma}{{lemma:multiple_groups_relaxed_attainment}}.}
Fix $i\in [n]$, $y_{i} \in X_{i}$, and $\omega_{i}\in \Omega_{i}$.
We begin by noting that, due to \Cref{assumption:additive_states_restated,assumption:additive_logcav_restated}, the spent budget and application number in group $i$ given standard $y_{i}$ and state $\omega_{i}$ are pinned down by the difference $\delta_{i} = y_{i} - \omega_{i}$.
Indeed, by a change of variables:
\begin{align*}
    \hat{b}_{i}(y_{i}, \omega_{i}) 
    &= \int_{\Theta_{i}} H_{i}(\bar{F}_{i}(y_{i}\mid\theta_{i})) \bar{F}_{i}(y_{i}\mid\theta_{i}) \de G_{i}(\theta_{i}\mid\omega_{i})
    \\
    &= \int_{\Theta_{i}} H_{i}(\bar{\Phi}_{i, X_{i}}(y_{i} - \theta_{i})) \bar{\Phi}_{i, X_{i}}(y_{i} - \theta_{i}) \phi_{i, \Theta_{i}}(\theta_{i} - \omega_{i}) \de \theta_{i}
    \\
    &= \int_{\mathbb{R}} H_{i}(\bar{\Phi}_{i, X_{i}}(r)) \bar{\Phi}_{i, X_{i}}(r) \phi_{i, \Theta_{i}}(y_{i} - \omega_{i} - r) \de r
    .
\end{align*}
Analogously,
\begin{equation*}
    \hat{m}_{i}(y_{i}, \omega_{i}) = \int_{\mathbb{R}} H_{i}(\bar{\Phi}_{i, X_{i}}(r)) \phi_{i, \Theta_{i}}(y_{i} - \omega_{i} - r) \de r
\end{equation*}
We thus write $\tilde{b}_{i}(\delta_{i}) = \hat{b}_{i}(y_{i}, \omega_{i}) $ and $\tilde{m}_{i}(\delta_{i}) = \hat{m}_{i}(y_{i}, \omega_{i})$ for $\delta_{i} = y_{i} - \omega_{i}$.
Let $\tilde{b} = (\tilde{b}_{i})_{i}$ and $\tilde{m} = (\tilde{m}_{i})_{i}$.

For each $i$, we next verify that $\tilde{m}_{i}(\delta_{i})$ is strictly decreasing in $\delta_{i}$.
Indeed, 
\begin{equation*}
    \tilde{m}_{i}(\delta_{i}) = \int_{\mathbb{R}} H_{i}(\bar{\Phi}_{i, X_{i}}(r)) \phi_{i, \Theta_{i}}(\delta_{i} - r) \de r
\end{equation*}
is strictly decreasing in $\delta_{i}$ since $H_{i}(\bar{\Phi}_{i, X_{i}}(r))$ is strictly decreasing in $r$ while $\phi_{i, \Theta_{i}}(\delta_{i} - r) $ is strictly logsupermodular in $(\delta_{i}, r)$ (since $\phi_{i, \Theta_{i}}$ is strictly logconcave).

Now let $b^{\ast}\colon\times_{i}\Omega_{i}\to [0, 1]^{n}$ be a solution to the relaxed problem.
Recall that, under this solution, the standard in group $i$ at state profile $\omega$ is $z_{i}(b^{\ast}_{i}(\omega), \omega_{i})$.
Let $\delta^{\ast}_{i}(\omega) = z_{i}(b^{\ast}_{i}(\omega), \omega_{i}) - \omega_{i}$, so that we can write the budget and application number in the same situation as $\tilde{b}_{i}(\delta^{\ast}_{i}(\omega))$ and $\tilde{m}_{i}(\delta^{\ast}_{i}(\omega))$.
Abbreviate $\delta^{\ast}(\omega) = (\delta^{\ast}_{i}(\omega))_{i}$.
Importantly, for any two state profiles $\omega$ and $\omega'$, if $\delta^{\ast}(\omega) = \delta^{\ast}(\omega')$, then $\omega$ and $\omega'$ agree in terms of the spent budget and application numbers.

The idea of constructing $\budget$ is as follows: since for each $i$ the application number $\tilde{m}_{i}(\delta_{i})$ is strictly monotone in $\delta_{i}$, a given profile of application numbers $m$ (in the image $\tilde{m}(\mathbb{R}^{n})$) identifies a unique profile $\delta \in \mathbb{R}^{n}$ such that $m = \tilde{m}(\delta)$. 
Now, $\delta$ may be in the image of distinct states---$\delta = \delta^{\ast}(\omega) = \delta^{\ast}(\omega')$ for distinct $\omega$ and $\omega'$---but for the purpose of specifying a budget this distinction is irrelevant since $\delta$ pins down the budget, too---$b^{\ast}(\omega) = b^{\ast}(\omega') = \tilde{b}(\delta)$.

Formally, for all $m\in\tilde{m}(\mathbb{R}^{n})$ let $\tilde{m}^{-1}(m)$ be the unique $\delta\in\mathbb{R}^{n}$ such that $m = \tilde{m}(\delta)$; such a point exists since $m\in\tilde{m}(\mathbb{R}^{n})$, and it is unique since each entry $\tilde{m}_{i}(\delta_{i})$ depends only on $\delta_{i}$ and is strictly monotone.
Thus, $\tilde{m}^{-1}$ is indeed the inverse of $\tilde{m}$.
Finally, for all $m\in\tilde{m}(\mathbb{R}^{n})$ let $\budget(m) = \tilde{b}(\tilde{m}^{-1}(m))$.\footnote{The budget $\budget$ should also be Borel-measurable. To see that this is the case, note that since $\tilde{m}$ is a continuous function on a subset of Euclidean space, its inverse $\tilde{m}^{-1}$ is measurable. Meanwhile, $\tilde{b}$ is continuous.}\footnote{This budget may violate the budget constraint $\sum_{i} p_{i} \budget_{i}(m) \leq \kappa$ for $m$ that are not in the image $(\tilde{m}_{i}(\delta_{i}^{\ast}(\omega)))_{i}$ for any $\omega$. We can redefine the budget for those off-path $m$ to be $0$ to restore the budget constraint. This does not disrupt the remainder of the argument.}

Now take an arbitrary state $\omega$. If the evaluator sets standard $z_{i}(b^{\ast}_{i}(\omega), \omega_{i})$ in each field $i$, then the induced application number equals $\tilde{m}_{i}(\delta^{\ast}_{i}(\omega))$ in each field $i$. Accordingly, the budget rule $\budget$ would provide each field $i$ a budget of $\tilde{b}(\tilde{m}^{-1}(\tilde{m}_{i}(\delta^{\ast}_{i}(\omega)))) = \tilde{b}(\delta^{\ast}_{i}(\omega)) = b^{\ast}_{i}(\omega)$. Moreover, by definition the standard $z_{i}(b^{\ast}_{i}(\omega), \omega_{i})$ exhausts this budget in state $\omega_{i}$. Thus, under the rule $\budget$ there is an equilibrium in which at each state profile each group receives exactly the budget from the relaxed solution.
\qed

\subsubsection{Proof of \headercref{Lemma}{{lemma:multiple_group:concavity}}.}
We begin with concavity.
Abbreviate $\psi_{i}(p) = H_{i}(p) + p h_{i}(p)$ for all $p \in [0, 1]$.
Let $i\in [n]$, $\omega_{i} \in \Omega_{i}$, and $b_{i}\in (0, 1)$.
We first calculate the partial derivative $\partial_{b_{i}} \hat U_{i}(b_{i}, \omega_{i})$.
Abbreviating $y_{i} = z_{i}(b_{i}, \omega_{i})$, we have $y_{i} \in (\ubar{x}_{i}, \bar{x}_{i})$.
Then,
\begin{equation*}
    \partial_{b_{i}} z_{i}(b_{i}, \omega_{i})
    =
    - \left( \int_{\Theta_{i}} \psi_{i}(\bar{F}_{i}(y_{i}\mid\theta_{i})) f_{i}(y_{i}\mid\theta_{i}) \de G_{i}(\theta_{i}\mid\omega_{i})\right)^{-1}
    < 0
    ,
\end{equation*}
where we have used that the integral is strictly positive since $y_{i} \in (\ubar{x}, \bar{x})$.
Therefore, 
\begin{equation}\label{eq:lemma:multiple_group:concavity:derivative}
    \partial_{b_{i}} \hat U_{i}(b_{i}, \omega_{i})
    =
    \frac
        {\int_{\Theta_{i}} u_{i}(\theta_{i}) \psi_{i}(\bar{F}_{i}(y_{i}\mid\theta_{i})) f_{i}(y_{i}\mid\theta_{i}) \de G_{i}(\theta_{i}\mid\omega_{i})}
        {\int_{\Theta_{i}} \psi_{i}(\bar{F}_{i}(y_{i}\mid\theta_{i})) f_{i}(y_{i}\mid\theta_{i}) \de G_{i}(\theta_{i}\mid\omega_{i})}
    ,
\end{equation}
for $y_{i} = z_{i}(b_{i}, \omega_{i})$.

Before arguing concavity and supermodularity, we collect three observations.

First, the ratio in \eqref{eq:lemma:multiple_group:concavity:derivative}, regarded as a function of $y_{i}$, is strictly increasing; i.e.
\begin{equation*}
    y_{i}\mapsto \frac
        {\int_{\Theta_{i}} u_{i}(\theta_{i}) \psi_{i}(\bar{F}_{i}(y_{i}\mid\theta_{i})) f_{i}(y_{i}\mid\theta_{i}) \de G_{i}(\theta_{i}\mid\omega_{i})}
        {\int_{\Theta_{i}} \psi_{i}(\bar{F}_{i}(y_{i}\mid\theta_{i})) f_{i}(y_{i}\mid\theta_{i}) \de G_{i}(\theta_{i}\mid\omega_{i})} \quad\mbox{is strictly increasing.}
\end{equation*}
This claim simply follows from strict increasingness of $u_{i}$ and since $ \psi_{i}(\bar{F}_{i}(y_{i}\mid\theta_{i})) f_{i}(y_{i}\mid\theta_{i}) $ is strictly logsupermodular in $(y_{i}, \theta_{i})$ (\Cref{assumption:strong_cost_regularity}).

Second, \eqref{eq:lemma:multiple_group:concavity:derivative}, regarded as a function of $\omega_{i}$, is strictly increasing; i.e.
\begin{equation*}
    \omega_{i}\mapsto \frac
        {\int_{\Theta_{i}} u_{i}(\theta_{i}) \psi_{i}(\bar{F}_{i}(y_{i}\mid\theta_{i})) f_{i}(y_{i}\mid\theta_{i}) \de G_{i}(\theta_{i}\mid\omega_{i})}
        {\int_{\Theta_{i}} \psi_{i}(\bar{F}_{i}(y_{i}\mid\theta_{i})) f_{i}(y_{i}\mid\theta_{i}) \de G_{i}(\theta_{i}\mid\omega_{i})} \quad\mbox{is strictly increasing.}
\end{equation*}
This claim follows from strict increasingness of $u_{i}$ and since $g_{i}$ is strictly logsupermodular.

Third, the standard $z_{i}(b_{i}, \omega_{i})$ is strictly increasing in $\omega_{i}$ for all fixed $b_{i} \in (0, 1)$; that is, to exhaust a given budget, the standard must be higher in higher states.
Indeed, recall that $z_{i}(b_{i}, \omega_{i})$ is the unique value $y_{i} \in X_{i}$ solving:
\begin{equation*}
    \int_{\Theta_{i}} H_{i}(\bar{F}_{i}(y_{i}\mid \theta_{i})) \bar{F}_{i}(y_{i}\mid \theta_{i}) \de G_{i}(\theta_{i}\mid\omega_{i}) = b_{i}
    .
\end{equation*}
The probability $H_{i}(\bar{F}_{i}(z_{i}(b_{i}, \omega_{i})\mid \theta_{i})) \bar{F}_{i}(z_{i}(b_{i}, \omega_{i})\mid \theta_{i})$ is strictly increasing in $\theta_{i}$ whenever $z_{i}(b_{i}, \omega_{i}) \in (\ubar{x}_{i},\bar{x}_{i})$ (which is the case whenever $b_{i} \in (0, 1)$).
Thus, strict logsupermodularity of $g_{i}$ implies that the integral on the left is strictly increasing in $\omega_{i}$.
Thus, $z_{i}(b_{i}, \omega_{i})$ is strictly increasing in $\omega_{i}$.

Collecting these observations it follows that the ratio with $y_{i} = z_{i}(b_{i}, \omega_{i})$ plugged in,
\begin{equation*}
    \frac
        {\int_{\Theta_{i}} u_{i}(\theta_{i}) \psi_{i}(\bar{F}_{i}(z_{i}(b_{i}, \omega_{i})\mid\theta_{i})) f_{i}(z_{i}(b_{i}, \omega_{i})\mid\theta_{i}) \de G_{i}(\theta_{i}\mid\omega_{i})}
        {\int_{\Theta_{i}} \psi_{i}(\bar{F}_{i}(z_{i}(b_{i}, \omega_{i})\mid\theta_{i})) f_{i}(z_{i}(b_{i}, \omega_{i})\mid\theta_{i}) \de G_{i}(\theta_{i}\mid\omega_{i})}
\end{equation*}
is strictly decreasing in $b_{i}$ (since $z_{i}(b_{i}, \omega_{i})$ is strictly decreasing in $b_{i}$) but is strictly increasing in $\omega_{i}$.
Since $b_{i}\in (0, 1)$ was arbitrary, these properties establish that $\hat{U}_{i}(\cdot, \omega_{i})$ is strictly concave, while $\hat{U}_{i}$ is strictly supermodular.
\qed

\subsubsection{Proof of \headercref{Proposition}{{prop:multiple_group:optimal_cs}}.}
In light of \Cref{lemma:multiple_groups_relaxed_attainment}, it suffices to characterize an arbitrary given solution $b^{\ast} = (b^{\ast}_{i})_{i}$ to the relaxed problem. As mentioned in \Cref{appendix:multiple_groups:assumptions}, an assumption on the environment is that optimal budgets induce equilibria in which the spent budget is interior in each group and at each state profile. In light of \Cref{lemma:multiple_groups_relaxed_attainment}, also $0 < b^{\ast}_{i}(\omega) < \min\lbrace 1, \kappa / p_{i}\rbrace$ for all $i$ and $\omega$.

For all $i\in [n]$ and $\omega\in\times_{i\in [n]} \Omega_{i}$ and $\kappa^{\prime} \in [0, \kappa]$, let
\begin{equation*}
    W_{i}(\kappa^{\prime}, \omega_{-i}) =
    \max_{(b_{j})_{j\neq i}\colon \sum_{j\neq i} p_{j} b_{j} \leq \kappa^{\prime}} \sum_{j\neq i} p_{j} \hat U_{j}(b_{j}, \omega_{j})
\end{equation*}
be the optimal contribution from all groups other than $i$ when the evaluator can allocate at most $\kappa^{\prime}$ among those groups.
Since $\hat U_{j}(\cdot, \omega_{j})$ is concave for all $j$ (\Cref{lemma:multiple_group:concavity}) and the constraint in the above maximum is linear, also $W_{i}(\cdot, \omega_{-i})$ is concave.
Given $b_{i}$ such that $p_{i} b_{i} \leq \kappa$, let $\partial_{\kappa^{\prime}} W_{i}(\kappa - p_{i} b_{i}, \omega_{-i})$ be the partial derivative of $W_{i}(\kappa^{\prime}, \omega_{-i})$ with respect to the first argument evaluated at $\kappa^{\prime} = \kappa - p_{i} b_{i}$.

Fixing $\omega$, the necessary and sufficient conditions for an interior optimal budget allocation $(b_{i}^{\ast}(\omega))_{i\in [n]}$ is therefore: for all $i\in [n]$,
\begin{align}\label{eq:multiple_group:optimal_FOCs:1}
    \forall i\in [n],\quad
    \partial_{b_{i}} \hat U_{i}(b_{i}^{\ast}(\omega), \omega_{i}) =  \partial_{\kappa^{\prime}} W_{i}(\kappa - p_{i} b_{i}^{\ast}(\omega), \omega_{-i})
\end{align}
Equivalently, for all $i, j \in [n]$ such that $i\neq j$,
\begin{align}\label{eq:multiple_group:optimal_FOCs:2}
    \partial_{b_{i}} \hat U_{i}(b_{i}^{\ast}(\omega), \omega_{i}) = \partial_{b_{j}} \hat U_{j}(b_{j}^{\ast}(\omega), \omega_{j})
    .
\end{align}

From \Cref{lemma:multiple_group:concavity}, the partial derivative $\partial_{b_{i}} \hat U_{i}(b_{i}^{\prime}, \omega_{i})$ is increasing in $\omega_{i}$ for fixed $b_{i}^{\prime}$, while $\partial_{b_{i}} \hat U_{i}(\cdot, \omega_{i})$ is decreasing in the first argument for fixed $\omega_{i}$.
We also recall that $W_{i}(\cdot, \omega_{-i})$ is concave and, hence, $\partial_{\kappa^{\prime}} W_{i}(\kappa - p_{i} b_{i}^{\prime}, \omega_{-i})$ is increasing in $b_{i}^{\prime}$.
These observations and \eqref{eq:multiple_group:optimal_FOCs:1} together with the conditions for the boundary solutions imply that $b_{i}^{\ast}(\omega_{i}, \omega_{-i})$ is increasing in $\omega_{i}$.

For all $i, j\in [n]$ such that $i\neq j$, we now establish that $b_{j}^{\ast}(\omega_{i}, \omega_{-i})$ is decreasing in $\omega_{i}$.
Since $b_{i}^{\ast}(\omega_{i}, \omega_{-i})$ is increasing in $\omega_{i}$, we conclude that $\partial_{\kappa^{\prime}} W_{i}(\kappa - p_{i} b_{i}(\omega), \omega_{-i})$ is increasing in $\omega_{i}$.
Therefore, \eqref{eq:multiple_group:optimal_FOCs:1} implies that also $\partial_{b_{i}} \hat U_{i}(b_{i}^{\ast}(\omega), \omega_{i}) $ is increasing in $\omega_{i}$.
Now, \eqref{eq:multiple_group:optimal_FOCs:2} implies that $\partial_{b_{j}} \hat U_{j}(b_{j}^{\ast}(\omega), \omega_{j})$ is increasing in $\omega_{i}$.
By concavity of $\hat U_{j}(\cdot, \omega_{j})$, it follows that $b_{j}^{\ast}(\omega)$ is decreasing in $\omega_{i}$.

Finally, for all $i\neq j$, the induced evaluation standard $z_{j}(b_{j}^{\ast}(\omega), \omega_{j})$ increases in $\omega_{i}$ since $b_{j}^{\ast}(\omega)$ decreases in $\omega_{i}$.
\qed

\subsubsection{Proof of \headercref{Proposition}{{prop:multiple_group:proportional}}.}

    The necessary and sufficient condition for equilibrium is: for all $i$ and $\omega$,
\begin{equation*}
    \hat{b}_{i}(\hat{x}_{i}(\omega), \omega_{i}) = \budget_{i}((\hat{m}_{j}(\hat{x}_{j}(\omega), \omega_{j}))_{j\in [n]})
    .
\end{equation*}

    Fix $i\in [n]$, $y_{i} \in X_{i}$, and $\omega_{i}\in \Omega_{i}$.
    As in the proof of \Cref{lemma:multiple_groups_relaxed_attainment}, we note that the spent budget and application number in group $i$ given standard $y_{i}$ and state $\omega_{i}$ are pinned down by the difference $\delta_{i} = y_{i} - \omega_{i}$.
    We thus write $\tilde{b}_{i}(\delta_{i}) = \hat{b}_{i}(y_{i}, \omega_{i}) $ and $\tilde{m}_{i}(\delta_{i}) = \hat{m}_{i}(y_{i}, \omega_{i})$ for $\delta_{i} = y_{i} - \omega_{i}$.
    Accordingly, also $\tilde{A}_{i}(\delta_{i}) = \tilde{b}_{i}(\delta_{i}) / \tilde{m}_{i}(\delta_{i})$ (when the denominator is non-zero).

    Moreover, we observe that, for all $i$, both $\tilde{m}_{i}(\delta_{i})$ and $\tilde{A}_{i}(\delta_{i})$ are strictly decreasing in $\delta_{i}$. For $\tilde{m}_{i}$, this was proven in the proof of \Cref{lemma:multiple_groups_relaxed_attainment}. The proof for $\tilde{A}_{i}$ is analogous.\footnote{
    Indeed, 
    \begin{equation*}
        \tilde{A}_{i}(\delta_{i}) = \frac{\int_{\mathbb{R}} H_{i}(\bar{\Phi}_{i, X_{i}}(r)) \bar{\Phi}_{i, X_{i}}(r) \phi_{i, \Theta_{i}}(\delta_{i} - r) \de r}{\int_{\mathbb{R}} H_{i}(\bar{\Phi}_{i, X_{i}}(r)) \phi_{i, \Theta_{i}}(\delta_{i} - r) \de r}
    \end{equation*}
    is strictly decreasing in $\delta_{i}$ since $\bar{\Phi}_{i, X_{i}}(r)$ is strictly decreasing in $r$ while $\phi_{i, \Theta_{i}}(\delta_{i} - r) $ is strictly logsupermodular in $(\delta_{i}, r)$.}

    We now restate the equilibrium condition.
    Given $\hat{x}$ and $\hat{\delta}_{i}(\omega) = \hat{x}_{i}(\omega) - \omega_{i}$ for all $i\in [n]$ and $\omega\in\times_{j\in [n]}\Omega_{j}$, we have that $\hat{x}$ represents a non-trivial equilibrium if and only if, for all $i\in [n]$ and $\omega\in\times_{j\in [n]}\Omega_{j}$,
    \begin{equation*}
        \tilde{b}_{i}(\hat{\delta}_{i}(\omega)) = \budget_{i}((\tilde{m}_{j}(\hat{\delta}_{j}(\omega)))_{j\in [n]}).
    \end{equation*}
    and $(\tilde{m}_{j}(\hat{\delta}_{j}(\omega)))_{j\in [n]} \in (0, 1]^{n}$.

    We now argue that there exists a unique vector $\delta \in (\mathbb{R}\cup\lbrace-\infty\rbrace)^{n}$ such that, for all $i\in [n]$,
    \begin{equation}\label{eq:multiple_fields:unique_delta}
        \tilde{b}_{i}(\delta_{i}) = \budget_{i}((\tilde{m}_{j}(\delta_{j}))_{j\in [n]})
        \quad\mbox{and}\quad (\tilde{m}_{j}(\delta_{j}))_{j\in [n]} \in (0, 1]^{n}.
    \end{equation}
    Here and below, we allow $\delta_i=-\infty$ for any, using the boundary values $\tilde{m}_i(-\infty)=\tilde{b}_i(-\infty)=1$, i.e. $\delta_{i}=-\infty$ corresponds to the case where the standard is $-\infty$ and hence in this field all apply and all are approved.
    (The focus on non-trivial equilibria means we exclude the opposite case $\delta_{i} = \infty$.)
    Consequently, the unique non-trivial equilibrium is represented by $\hat{x}_{i}(\omega) = \delta_{i} + \omega_{i}$ for all $i$ and $\omega$.
    It follows that in this equilibrium applications and the spent budget are constant in the state. 

    Recall that $\tilde{m}_{i}$ is strictly monotone, for all $i$. Call the inverse $\tilde{m}_{i}^{-1}$.
    Existence of a unique solution to \eqref{eq:multiple_fields:unique_delta} is equivalent to existence of a unique $\mu \in (0, 1]^{n}$ such that all $i\in [n]$ satisfy $\tilde{b}_{i}(\tilde{m}_{i}^{-1}(\mu_{i})) = \budget_{i}(\mu)$.
    Define $\Gamma\colon (0, 1]^{n}\to (\mathbb{R}\cup\lbrace-\infty\rbrace)^{n}$ by
    \begin{equation*}
        \Gamma(\mu) = \left(\tilde{A}_{i}(\tilde{m}_{i}^{-1}(\mu_{i})) - \frac{\budget_{i}(\mu)}{\mu_{i}}\right)_{i\in [n]}.
    \end{equation*}
    Dividing both sides of the equation $\tilde{b}_{i}(\tilde{m}_{i}^{-1}(\mu_{i})) = \budget_{i}(\mu)$ by $\mu_{i}$ for all $i$, the equation becomes $\Gamma(\mu) = 0$.
    Thus, we show existence of a unique solution to $\Gamma(\mu) = 0$.

    We first show existence of $\mu \in (0, 1]^{n}$ such that $\Gamma(\mu) = 0$.
    Fix $i\in [n]$.
    One may verify $\tilde{A}_{i}(\tilde{m}_{i}^{-1}(1)) = 1$. The assumption \eqref{eq:limit_group_nontrivial_average_allocation_probability} implies $\lim_{\mu_{i}\to 0}\tilde{A}_{i}(\tilde{m}_{i}^{-1}(\mu_{i})) = 0$. Meanwhile, by definition of subproportionality, it holds $\liminf_{\mu_{i}\to 0}\inf_{\mu_{-i}\in (0, 1]^{n-1}}\budget_{i}(\mu) / \mu_{i} > 0$. It follows that there exists $\ubar{\mu}\in (0, 1]^{n}$ such that, for all $i$ and $\mu\in (0, 1]^{n}$, if $\mu_{i} = \ubar{\mu}_{i}$, then $\Gamma_{i}(\mu) < 0$, and if $\mu_{i} = 1$, then $\Gamma_{i}(\mu) \geq 0$.
    Since $\Gamma$ is continuous, the Poincar{\'e}--Miranda theorem implies the existence of $\mu$ such that $\ubar{\mu} \leq \mu$ and $\Gamma(\mu) = 0$.\footnote{The Poincar{\'e}--Miranda theorem (see e.g. \citet{kulpa1997poincare}) asserts the following. Let $f\colon [0, 1]^{n} \to \mathbb{R}^{n}$ be continuous and such that, for all $i$ and $x$, (i) if $x_{i} = 0$, then $f_{i}(x) \leq 0$, and (ii) if $x_{i} = 1$, then $f_{i}(x) \geq 0$. Then, there exists $x\in [0, 1]^{n}$ such that $f(x) = 0$.}
    
    We next show uniqueness of $\mu$ such that $\Gamma(\mu) = 0$.
    From the previous paragraph, we know any $\mu \in (0, 1]^{n}$ satisfying $\Gamma(\mu) = 0$ must be in the rectangle $\lbrace \mu^{\prime}\colon \ubar{\mu} \leq \mu^{\prime} \leq 1\rbrace$.
    Thus, we show uniqueness of a solution on this rectangle.
    Uniqueness shall follow from the Univalence theorem of \citet{gale1965jacobian} if we can show that for all $\mu$, all principal minors of the Jacobian of $\Gamma$ at $\mu$ are positive.
    Let $\beta(\mu) = \left(\partial_{\mu_{j}} (\budget_{i}(\mu) / \mu_{i})\right)_{i, j}$ be the Jacobian of the budget-per-applicant $(\budget_{i}(\mu) / \mu_{i})_{i}$ at $\mu$.
    The Jacobian of $\Gamma$ at $\mu$ is given by
    \begin{equation*}
        D\Gamma(\mu) = \diag \partial_{\mu_{i}} \tilde{A}_{i}(\tilde{m}_{i}^{-1}(\mu_{i})) - \beta(\mu).
    \end{equation*}
    For all $I\subseteq [n]$, let $\beta(\mu)_{I}$ be the submatrix of $\beta(\mu)$ corresponding to the rows and columns $I$.
    For all non-empty $I\subseteq [n]$, the principal minor of $ D\Gamma(\mu)$ corresponding to $I$ is
    \begin{equation*}
        \det(D\Gamma(\mu)_{I}) = \sum_{J\subseteq I} \left(\prod_{i\in J} \partial_{\mu_{i}} \tilde{A}_{i}(\tilde{m}_{i}^{-1}(\mu_{i})) \right)  \det\left(- \beta(\mu)_{I\setminus J}\right).
    \end{equation*}
    As already argued, $\partial_{\mu_{i}} \tilde{A}_{i}(\tilde{m}_{i}^{-1}(\mu_{i})) > 0$ for all $i\in [n]$.
    By the definition of subproportionality, moreover, each determinant $\det\left(-\beta(\mu)_{I\setminus J}\right)$ is weakly positive. 
    Finally, the summand for $J = I$ reads $\prod_{i\in J} \partial_{\mu_{i}} \tilde{A}_{i}(\tilde{m}_{i}^{-1}(\mu_{i})) > 0$.
    Thus, $\det(D\Gamma(\mu)_{I}) > 0$.
    Thus, for all $\mu$, all principal minors of the Jacobian $D\Gamma(\mu)$ are strictly positive.
\qed

\subsubsection{Proof of \headercref{Proposition}{{prop:group_multiplicity}}.}
As in the proof of \Cref{lemma:multiple_groups_relaxed_attainment}, for all $i$, $y_{i}$, and $\omega_{i}$, let
\begin{equation*}
    \tilde{b}_i(y_i-\omega_i)=\hat{b}_i(y_i,\omega_i),
    \quad\mbox{and}\quad
    \tilde{m}_i(y_i-\omega_i)=\hat{m}_i(y_i,\omega_i).
\end{equation*}
Both $\tilde{b}_{i}$ and $\tilde{m}_{i}$ are strictly decreasing.
Further, let $\delta_i(\omega)=\hat{x}_i(\omega)-\omega_i$ and $\Delta=\{\delta(\omega):\omega\in\times_{j\in[n]}\Omega_j\}$.
Also as in the proof of \Cref{lemma:multiple_groups_relaxed_attainment}, since under $(\budget,\hat{x})$ the evaluator will exhaust the available budget, for all $\delta\in\Delta$ and $i$ we have
\begin{equation}\label{eq:groups-equilibrium-difference}
    \tilde{b}_i(\delta_i)
    =
    \budget_i\left((\tilde{m}_j(\delta_j))_{j\in[n]}\right)
    .
\end{equation}
We also have $(\tilde{m}_j(\delta_j))_{j\in[n]}\in(0,1]^n$ since $(\budget, \hat{x})$ is optimal and the assumption \eqref{eq:multiple_groups:optimal_interiority_assumption}, therefore, implies that a non-zero mass of agents applies in each field in every state.

By \Cref{prop:multiple_group:optimal_cs}, the spent budget $\tilde{b}_i(\delta_i(\omega))$ is strictly increasing in $\omega_i$, holding $\omega_{-i}$ fixed.
Since $\tilde{b}_i$ is strictly decreasing, $\delta_i(\omega)$ is strictly decreasing in $\omega_i$.
Thus, $\Delta$ is uncountable.

Fixing some $\delta\in\Delta$, define $\hat{y}_i(\omega)=\omega_i+\delta_i$ for all $i$ and $\omega$.
By definition, there is $\omega^{0}$ such that $\delta_{i} = \hat{x}_{i}(\omega^{0}) - \omega_{i}^{0}$ for all $i$.
Since $\delta$ arises at some state profile in the original equilibrium, it satisfies \eqref{eq:groups-equilibrium-difference}.
In particular, for an arbitrary state profile $\omega$, also $(\hat{y}_{i}(\omega) - \omega_{i})_{i}$ satisfies \eqref{eq:groups-equilibrium-difference}, i.e. if the standards are set to $(\hat{y}_{i}(\omega))_{i}$ then for the induced applications the budget is exactly exhausted in every field.
Thus, $\hat{y}$ is an equilibrium of $\budget$.
In this equilibrium, group $i$ has applications $\tilde{m}_i(\delta_i)$ and spent budget $\tilde{b}_i(\delta_i)$ at every state profile.
We already noted that $(\tilde{m}_j(\delta_j))_{j\in[n]}\in(0,1]^n$, so the equilibrium is non-trivial. 
Since $\tilde{m}_{i}$ and $\tilde{b}_{i}$ are strictly monotonic, distinct choices of $\delta$ yield distinct equilibria.
Since $\Delta$ is uncountable, $\budget$ admits uncountably many non-trivial equilibria.
\qed

\subsubsection{Proof of \headercref{Proposition}{{prop:groups_adverse}}.}

Let $\budget$ be admissible, and let $\hat{x}$ be an associated non-trivial equilibrium.
We begin by defining a weighted proportional rule.
Fix a state profile $\omega^0$.
Let
\begin{equation*}
    \delta_i^0=\hat{x}_i(\omega^0)-\omega_i^0,
    \qquad
    m_i^0=\tilde{m}_i(\delta_i^0),
    \qquad
    b_i^0=\tilde{b}_i(\delta_i^0).
\end{equation*}
So, $m_{i}^{0}$ and $b_{i}^{0}$ are the application numbers and spent budget under $\hat{x}$.
Since $\hat{x}$ is non-trivial, $m_{i}^{0} > 0$ and $b_{i}^{0} > 0$.
The proof of \Cref{prop:group_multiplicity} shows that $\hat{y}_i(\omega)=\omega_i+\delta_i^0$ defines an equilibrium $\hat{y}$ of $B$.
As in an earlier proof, we allow $\delta_i^0=-\infty$, using the boundary values
$\tilde{m}_i(-\infty)=\tilde{b}_i(-\infty)=1$.
We now define the weights and the cap of the candidate weighted proportional rule as:
\begin{equation*}
    \forall i,\quad\rho_i=\frac{b_i^0}{m_i^0},
    \qquad
    \kappa'=\sum_{i\in[n]}p_i b_i^0.
\end{equation*}
Feasibility of $\budget$ implies $\rho_{i}\leq 1$ for all $i$ and $\kappa' \leq \kappa$. (We also know $\rho_{i} > 0$ and $\kappa' > 0$ since $m_{i}^{0} > 0$ and $b_{i}^{0} > 0$.)
At the application profile $m^0$, the rule $\budget^{\rho, \kappa'}$ provides exactly $b_i^0$ to each group.
Thus, $\hat{y}$ is also an equilibrium of $\budget^{\rho, \kappa'}$. 
This equilibrium is non-trivial since $\hat{y}$ ensures that no matter the state profile each field $i$ is allocated $b_{i}^{0} > 0$.
\Cref{prop:multiple_group:proportional} implies this equilibrium is unique among non-trivial ones.
Thus, $\budget^{\rho, \kappa'}$ admits a weakly higher guarantee than $\budget$.

It remains to show that the guarantee admits a maximizer. 
The previous step shows that to maximize the guarantee it suffices to consider (weighted proportional rules but also) state-independent budgets.
The evaluator's expected utility from setting a state-independent budget $(b_{i})_{i}$ equals $\sum_{i\in[n]}p_i\mathbb{E}_{\bm{\omega_{i}}}[\hat{U}_i(b_i,\bm{\omega_i})]$, where $\hat{U}_i(b_i,\omega_i)$ is defined in \Cref{appendix:multiple_groups:optimal_budgets}. We thus consider the problem
\begin{equation}\label{eq:groups-fixed-optimum}
    \max_{b\in[0,1]^n}
    \sum_{i\in[n]}p_i \mathbb{E}_{\bm{\omega_{i}}}[\hat{U}_i(b_i,\bm{\omega_i})] \quad\mbox{s.t.}\quad \sum_{i\in[n]}p_i b_i\leq\kappa.
\end{equation}
A maximizer $b^*$ exists by continuity and compactness.
Since payoffs are nonnegative and strictly increasing in the type, the objective is strictly increasing in each $b_i$.
Thus, $\sum_i p_i b_i^*=\kappa$.
We have to show that the maximizer is non-trivial, i.e. $b_i^{\ast} > 0$ for all $i$.
This turns out to follow from the maintained assumption \eqref{eq:multiple_groups:optimal_interiority_assumption}.
By \Cref{lemma:multiple_group:concavity}, the objective in \eqref{eq:groups-fixed-optimum} is concave.
Let $\lambda$ be a multiplier on the budget constraint.
For any $i$, we pick a state $\omega_{i}^{\ast}$ according to one of three cases.
If $b_{i}^{\ast} \in (0, 1)$, then the marginal expected payoff $\partial_{b_{i}} \mathbb{E}_{\bm{\omega_{i}}}[\hat{U}_i(b_i^{\ast},\bm{\omega_i})]$ equals $\lambda$.
So, in this case, there exists a state $\omega_i^{\ast}$ at which the marginal payoff $\partial_{b_{i}}\hat{U}_i(b_i^{\ast},\omega_i^{\ast})$ equals $\lambda$.
If $b_i^{\ast}=0$, the expected right derivative is at most $\lambda$, so there exists a state $\omega_i^{\ast}$ where the right derivative is at most $\lambda$.
If $b_i^{\ast}=1$, the expected left derivative is at least $\lambda$, so there exists a state $\omega_i^{\ast}$ where the left derivative is at least $\lambda$.
Repeating this for all $i$, we obtain a state profile $\omega^{\ast}$ at which the vector of marginal payoffs $\partial_{b_{i}}(\hat{U}_i(b_i^{\ast},\omega_i^{\ast}))_{i}$ satisfies the necessary conditions for $(b_{i}^{\ast})_{i}$ to be a maximizer of $(b_{i})\mapsto \sum_{i\in[n]}p_i \hat{U}_i(b_i,\omega_i^{\ast})$ subject to $b\in[0,1]^n$ and $\sum_{i\in[n]}p_i b_i\leq\kappa$.
By concavity, these conditions are sufficient, so that $(b_{i}^{\ast})_{i}$ is indeed a maximizer of this auxiliary objective.
We now invoke the assumption \eqref{eq:multiple_groups:optimal_interiority_assumption} that this maximizer is interior, i.e. $b_{i}^{\ast} > 0$ for all $i$, as desired.
\qed

\section{Commitment}\label{appendix:commitment}

This appendix discusses an extension where the evaluator has full commitment power.
The solution for the public-state case turns out to follow rather easily from the hidden-state case, so we begin with the latter.

To avoid technical details, we assume here that the set of types, $\Theta$, is finite.
Moreover, the evaluator's payoff $u(\theta)$ is pinned down by the type, where $u$ is strictly increasing. Let $\theta_{0}$ be the unique type such that $u(\theta_{0}) = 0$.

\subsection{Hidden state}\label{appendix:commitment:hidden_state}

\subsubsection{Setup.}

Agents simultaneously decide whether to apply.
The evaluator observes a signal about each applicant.
The evaluator's allocation can contract upon each applicant's signal realization and the application number.
Note, the state is not itself contractible.
Nevertheless, we will see that optimal mechanisms already allow the evaluator to, effectively, contract upon the state through the application number.

Rather than work with direct mechanisms in which agents send messages (such as reports of their type or application cost), we work with an equivalent menu representation.
An \emph{allocation} is measurable function $q\colon X\times [0, 1]\to [0, 1]$, specifying an allocation probability $q(x, m)$ for each signal realization $x$ and application number $m$.
A \emph{menu} is a set of allocations.

The timing is as follows.
The evaluator commits to a menu. Privately knowing their types and application costs, agents simultaneously choose to apply. Each applicant chooses an allocation $q$ from $Q$. Given an applicant's signal realization $x$ and the application number $m$, the applicant is allocated with probability $q(x, m)$.
Throughout, each agent only observes their type and application cost.

To define equilibria, fix a menu $Q$.
An application strategy is a measurable function $\apply\colon C\times\Theta\to [0, 1]$.
The number of applications in state $\omega$ equals 
\begin{equation*}
    m(\omega, \apply) = \int_{C}\int_{\Theta}\apply (c, \theta) \de F(\theta\mid\omega) \de H(c).
\end{equation*}
Now suppose a type $\theta$ agent has applied.
This type updates from $\theta$ about the state $\omega$ and, hence, about the application number $m(\omega, \apply)$.
Type $\theta$'s expected utility from $q\in Q$ equals
\begin{equation*}
    \phi(\theta, \apply, q) = \int_{X\times\Omega} q(x, m(\omega, \apply)) \de F(x, \omega\mid\theta).
\end{equation*}
We identify equilibria with the application strategy.
Specifically, $\apply$ is an \emph{equilibrium given $Q$} if for all $\theta$ the set $\argmax_{q\in Q} \phi(\theta, \apply, q)$ is non-empty, and if the application strategy is optimal, i.e. 
\begin{equation*}
    \apply(c, \theta) \in \argmax_{a\in [0, 1]} a \left(\max_{q\in Q} \phi(\theta, \apply, q) - c\right).
\end{equation*}
Let $\phi(\theta, \apply, Q) = \max_{q\in Q} \phi(\theta, \apply, q)$ be type $\theta$'s expected allocation probability. 
The exact allocation that any $\theta$ chooses from the menu is irrelevant to the extent that the agent's and the evaluator's utility from interacting with this agent are pinned down by $\phi(\theta, \apply, Q)$.

Since $H$ admits a density, the ex-ante probability that a type $\theta$ applies is therefore given by $H(\phi(\theta, \apply, Q))$.
Accordingly, the application number in state $\omega$ equals
\begin{equation*}
    m(\omega, \apply) = \int_{\Theta} H(\phi(\theta, \apply, Q)) \de F(\theta\mid\omega).
\end{equation*}
The evaluator's utility from $(\apply, Q)$ equals
\begin{equation*}
    U(\apply, Q) = \int_{\Theta} u(\theta) H(\phi(\theta, \apply, Q)) \phi(\theta, \apply, Q) \de F(\theta).
\end{equation*}
A pair $(\apply, Q)$ consisting of a menu and associated equilibrium $\apply$ is \emph{optimal} if it maximizes $U$ across such pairs.
The proof of the upcoming \Cref{thm:hidden_state_mechanisms} shows that an optimum exists.

The problem differs from the original problem (\Cref{sec:hidden_state}) in that the evaluator has no budget constraint, nor an incentive constraint. Further, agents self-select via their choice from the menu. The evaluator can do at least as well as in the original problem. 

\subsubsection{Characterization.}
A menu $Q$ is \emph{monotone} if for all $q\in Q$ there exists an upper set $A\subseteq X\times [0, 1]$ such that $q = \mathbbm{1}_{A}$.
\begin{theorem}\label{thm:hidden_state_mechanisms}
    There exists an optimal pair $(\apply, Q)$ such that $Q$ is monotone. Moreover, $\phi(\theta, \apply, Q)$ is increasing in $\theta$, so that applications are monotone.
\end{theorem}
In words, for each allocation in the menu, the evaluator is more likely to allocate if the application number and realized signal is higher. The equilibrium incentives are then similar to the no-commitment case: conjecturing that other high types are more likely to apply, an agent believes the allocation probability is higher when competition is strong, i.e. the state is high. This makes the given agent more likely to apply when their type is also high. Since a higher type also results in higher signals, applications are monotone. The evaluator can infer the state from applications, allowing the mechanism to effectively contract upon the state.

\subsubsection{Proof of \headercref{Theorem}{{thm:hidden_state_mechanisms}}.}
The proof strategy is to consider a relaxed problem in which the state is contractible.
A \emph{relaxed allocation} is a measurable function $q\colon X\times\Omega\to [0, 1]$.
We abbreviate $\phi(q, \theta) = \int_{X\times\Omega} q(x, \omega) \de F(x, \omega\mid\theta)$. 
A \emph{relaxed menu} is a set of relaxed allocations such that for all $\theta$ the set $\argmax_{q\in Q} \phi(q, \theta)$ is non-empty.
Let $\phi(Q, \theta) = \max_{q\in Q} \phi(q, \theta)$.
The evaluator's utility from $Q$ equals
\begin{equation*}
    U(Q) = \int_{\Theta} u(\theta) H(\phi(Q, \theta)) \phi(Q, \theta) \de F(\theta).
\end{equation*}
A moment's thought reveals that the relaxed problem is indeed a relaxation.
Take a menu $Q$ and associated equilibrium $\apply$. For all $\theta$, find $q^{\theta}\in\argmax_{q\in Q} \phi(\theta, \apply, q)$, which exists by the definition of equilibrium. Now define a relaxed allocation $\bar{q}^{\theta}(x, \omega) = q^{\theta}(x, m(\omega, \apply))$ for all $(x, \omega)$. Finally, let $\bar{Q} = \lbrace \bar{q}^{\theta}\rbrace_{\theta\in\Theta}$. Then, $\bar{Q}$ is a relaxed menu such that $U(\bar{Q}) = U(\apply, Q)$.

In the sequel, we shall refer to relaxed allocations and relaxed menus simply as allocations and menus. No confusion should arise.

Let $S = X\times\Omega$.
For generic $s\in S$, we write $s_{1}$ to mean the signal, $s_{2}$ to mean the state.
We then abbreviate $f(x, \omega\mid\theta) = f(s\mid\theta)$.

We show the relaxed problem admits a monotone solution.
Then, we show that monotone solutions to the relaxed problem induce application numbers that reveal the state, which will imply that such a solution is feasible in the original problem.

\medskip

\textbf{Step 1. The relaxed problem admits a solution.}
The set of measurable $q\colon S\to [0, 1]$ is weakly sequentially compact, and the set of types is finite. Existence now follows routinely from continuity of $u$, $f$, and boundedness of $u$.

\medskip

Say a menu $Q$ \emph{dominates} a menu $Q^{\prime}$ if $\theta\mapsto \phi(Q, \theta) - \phi(Q^{\prime}, \theta)$ weakly single-crosses $0$ from below at $\theta_{0}$.
The following observation is useful: if $Q$ dominates $Q'$, then the evaluator's utility is type-by-type higher under $Q$, i.e. for all $\theta\in\Theta$,
\begin{equation*}
    u(\theta)\left(H(\phi(Q, \theta))\phi(Q, \theta) - H(\phi(Q', \theta)) \phi(Q', \theta)\right)\geq 0.
\end{equation*}
To see this, fix $\theta$. By dominance $\phi(Q, \theta) - \phi(Q', \theta)$ is weakly positive (resp. weakly negative) if $\theta\geq \theta_{0}$ (resp. $\theta\leq\theta_{0})$.
Since $H$ is increasing, also $H(\phi(Q, \theta))\phi(Q, \theta) - H(\phi(Q', \theta)) \phi(Q', \theta)$ is weakly positive (resp. weakly negative) if $\theta\geq \theta_{0}$ (resp. $\theta\leq\theta_{0})$.
Since $u$ single-crosses $0$ from below at $\theta_{0}$, the claim follows.

\medskip

\textbf{Step 2. There is an optimal menu $Q$ in the relaxed problem that is monotone.}
    Let $Q'$ be optimal.
    For all $\theta > \theta_{0}$, find $q^{\theta} \in \argmax_{q\in Q'} \phi(q, \theta)$.
    Consider the finite set $Q = \lbrace q^{\theta}\colon \theta > \theta_{0}\rbrace$.
    Since $\Theta$ is finite, $Q$ is finite and therefore a menu.

    We claim $Q$ is an optimal menu.
    Since $Q$ is a subset of the menu $Q'$, we find $\phi(Q, \theta) \leq \phi(Q', \theta)$ for all $\theta \leq \theta_{0}$.
    Meanwhile, $\phi(Q, \theta) = \phi(Q', \theta)$ for all $\theta > \theta_{0}$ since $\theta$ can still pick their preferred allocation $q^{\theta}$ from $Q'$.
    Thus, $Q$ dominates $Q'$.
    Thus, also $Q$ is optimal.
    We show that $Q$ is monotone.
    That is, for all $\theta > \theta_{0}$, the allocation $q^{\theta}$ is the indicator of an upper set.
    Note, for all $\theta > \theta_{0}$ the preferred allocation from $Q$ is $q^{\theta}$, i.e. $\phi(Q, \theta) = \phi(q^{\theta}, \theta)$ for all $\theta > \theta_{0}$.
    Fix $\theta > \theta_{0}$.
    Fix $i\in \lbrace 1, 2\rbrace$.
    (Recall that for $s\in S$, the entry $s_{1}$ means the signal, $s_{2}$ means the state.)
    For all $s_{-i}\in S_{-i}$, find $\sigma_{i}(s_{-i})\in S_{i}$ such that 
    \begin{equation*}
        \int_{S_{i}} (\mathbbm{1}_{s_{i} \geq \sigma_{i}(s_{-i})} - q^{\theta}(s_{i}, s_{-i})) f(s_{i}, s_{-i}\mid\theta_{0}) \de s_{i} = 0.
    \end{equation*}
    Put $p(s) = \mathbbm{1}_{s_{i} \geq \sigma_{i}(s_{-i})}$ for all $s$.
    We claim $p = q^{\theta}$ almost everywhere.
    Towards a contradiction, suppose not.
    By logsupermodularity, 
    \begin{equation*}
        \theta^{\prime}\mapsto
        \int_{S_{i}} (\mathbbm{1}_{s_{i} \geq \sigma_{i}(s_{-i})} - q^{\theta}(s_{i}, s_{-i})) f(s_{i}, s_{-i}\mid\theta^{\prime}) \de s_{i}
    \end{equation*}
    is single-crossing from below at $\theta_{0}$.
    In fact, the crossing is strict if $\mathbbm{1}_{s_{i} \geq \sigma_{i}(s_{-i})} \neq q^{\theta}(s_{i}, s_{-i})$ on a non-zero set of $s_{i}$.
    Integrating across $s_{-i}$, we get that 
    \begin{equation}\label{eq:hidden_state_mechanisms:SC}
        \theta^{\prime} \mapsto \phi(p, \theta^{\prime}) - \phi(q^{\theta}, \theta^{\prime})
    \end{equation}
    single-crosses $0$ from below at $\theta_{0}$.
    In fact, the crossing is strict since $p = q^{\theta}$ does not hold almost everywhere.
    In particular, since $\theta> \theta_{0}$, we have $\phi(p, \theta) > \phi(q^{\theta}, \theta)$.
    Now consider the menu $\tilde{Q} = \lbrace p\rbrace \cup Q$.
    For types $\theta'$ such that $\theta' < \theta_{0}$, the single-crossing property \eqref{eq:hidden_state_mechanisms:SC} implies that $\theta'$ has no strict preference for picking $p$, implying $\phi(\tilde{Q}, \theta') - \phi(Q, \theta') = 0$.
    Types $\theta'$ such that $\theta'\geq \theta_{0}$ can still pick their preferred allocation from $Q$, implying $\phi(\tilde{Q}, \theta') - \phi(Q, \theta') \geq 0$.
    Thus, $\theta'\mapsto\phi(\tilde{Q}, \theta') - \phi(Q, \theta') $ weakly single-crosses $0$ from below at $\theta_{0}$.
    In particular, $\tilde{Q}$ dominates $Q$.
    Thus, 
    \begin{equation*}
        \forall \theta', 
        u(\theta')\left(H(\phi(\tilde{Q}, \theta')) \phi(\tilde{Q}, \theta') - H(\phi(Q, \theta')) \phi(Q, \theta')\right)\geq 0.
    \end{equation*}
    Importantly, type $\theta$ strictly prefers $p$ to $q^{\theta}$, since $\phi(p, \theta) > \phi(q^{\theta}, \theta)$.
    Therefore, $\phi(\tilde{Q}, \theta) > \phi(q^{\theta}, \theta) = \phi(Q, \theta)$, where the equality uses that $q^{\theta}$ was $\theta$'s preferred allocation from $Q$.
    Since $u(\theta) > 0$, we get
    \begin{equation*}
        u(\theta)\left(H(\phi(\tilde{Q}, \theta)) \phi(\tilde{Q}, \theta) - H(\phi(Q, \theta)) \phi(Q, \theta)\right) > 0.
    \end{equation*}
    Since $\Theta$ is finite, $Q$ is not optimal in the relaxed problem, contradiction.
    Thus, $p = q^{\theta}$ almost everywhere. Since $i\in \lbrace 1, 2\rbrace$ was arbitrary and $s_{i}\mapsto \mathbbm{1}_{s_{i} \geq \sigma_{i}(s_{-i})}$ is increasing in $s_{i}$, it follows that $q^{\theta}$ only takes values in $\lbrace 0, 1\rbrace$ and is increasing in each dimension. Thus, $q^{\theta} = \mathbbm{1}_{A}$ for some upper set $A$.
\medskip

\textbf{Step 3. Implementing solutions to the relaxed problem.}
Let $Q$ be an optimal monotone solution to the relaxed problem.
If $Q$ contains the allocation that is constantly $1$, then all agents apply and pick that allocation. Clearly, this is attainable in the original problem.
If $Q$ only contains the $0$-allocation, then this is clearly also attainable.
If $Q$ contains the $0$-allocation and other allocations, nothing changes from removing the $0$ allocation.
Thus, in what follows suppose $Q$ contains neither the $0$- nor the $1$-allocation.

We show that $Q$ induces application numbers that are strictly increasing in the state. From here, it is easy to see that the solution is attainable in the original problem.
Fix arbitrary $\omega\in\Omega$.
In state $\omega$, the application number is given by
\begin{equation*}
    \int_{\Theta} H(\phi(Q, \theta)) \de G(\theta\mid\omega).
\end{equation*}
(Note, type $\theta$ does not observe the state when applying or picking the allocation, so that application probability is $H(\phi(Q, \theta))$.)
Recall, $\phi(Q, \theta) = \max_{q\in Q} \int_{S} q(s) \de F(s\mid\theta)$. Since each $q\in Q$ is monotone and not constantly $0$ or $1$, and since $f$ is strictly logsupermodular, for each $q\in Q$ the probability $\theta\mapsto\int_{S} q(s) \de F(s\mid\theta)$ is strictly increasing. Thus, $\theta\mapsto \phi(Q, \theta)$ is also strictly increasing.
Finally, since $g$ is logsupermodular, and $\theta\mapsto H(\phi(Q, \theta))$ is strictly increasing, application numbers strictly increase in $\omega$.
\qed

\subsection{Public state}

Consider the environment from \Cref{sec:public_state}.
The definitions of allocations and menus, as well as the timing, are as in \Cref{appendix:commitment:hidden_state}.
Applications $\apply(c, \theta, \omega)$ may condition on $\omega$.
Given $\apply$, the number of applications in state $\omega$ equals 
\begin{equation*}
    m(\omega, \apply) = \int_{C}\int_{\Theta}\apply (c, \theta, \omega) \de F(\theta\mid\omega) \de H(c).
\end{equation*}
Given $\omega$, type $\theta$'s expected utility from $q\in Q$ equals\footnote{Here, we are using the running assumption of the public-state environment that signals are independent of the state conditional on the type.}
\begin{equation*}
    \phi(\theta, \omega, \apply, q) = \int_{X} q(x, m(\omega, \apply)) \de F(x\mid\theta).
\end{equation*}
We identify equilibria with the application strategy.
Specifically, $\apply$ is an \emph{equilibrium given $Q$} if for all $\theta$ the set $\argmax_{q\in Q} \phi(\theta, \omega, \apply, q)$ is non-empty and
\begin{equation*}
    \apply(c, \theta, \omega) \in \argmax_{a\in [0, 1]} a \left(\max_{q\in Q} \phi(\theta, \omega, \apply, q) - c\right).
\end{equation*}
Let $\phi(\theta, \omega, \apply, Q) = \max_{q\in Q} \phi(\theta, \omega, \apply, q)$ be type $\theta$'s expected allocation probability. 
When applications are best replies, the application number in state $\omega$ equals
\begin{equation*}
    m(\omega, \apply) = \int_{\Theta} H(\phi(\theta, \omega, \apply, Q)) \de F(\theta\mid\omega).
\end{equation*}
The evaluator's utility from $(\apply, Q)$ equals
\begin{equation*}
    U(\omega, Q, \apply) = \int_{\Theta} u(\theta) H(\phi(\theta, \omega, \apply, Q)) \phi(\theta, \omega, \apply, Q) \de F(\theta\mid\omega).
\end{equation*}
A pair $(\apply, Q)$ consisting of a menu and associated equilibrium $\apply$ is \emph{optimal} if it maximizes $\mathbb{E}_{\bm{\omega}}[U(\bm\omega, Q, \apply)]$ across such pairs.

As in \Cref{appendix:commitment:hidden_state}, it is instructive to consider a relaxed problem where allocations can directly condition on the state. 
Since agents observe the state, the relaxed problem can be solved state-by-state.
Within each state, an allocation thus only depends on the signal.
Within each state, the solution to the relaxed problem consists of a menu of allocations $q$, each of which is an indicator of an upper set $A\subseteq X$, i.e. $q = \mathbbm{1}_{A}$. Note, these upper sets are subsets of $X$. Thus, each upper set is of the form $A = [y, \bar{x}]$ for some cutoff $y$. In particular, the upper sets are ordered by $y$. It follows that each agent will pick the same allocation from the menu (corresponding to the smallest $y$ to maximize the allocation probability).
Thus, within each state, the evaluator optimally commits to a single evaluation standard $\hat{x}(\omega)$ in the relaxed problem.
The optimal comparative statics of $\hat{x}$ can be derived analogously to \Cref{prop:optimal_cs}, i.e. $\hat{x}$ is decreasing.
Again analogous to \Cref{prop:optimal_cs}, it follows that applications reveal the state, allowing the solution to be obtained in the original problem with commitment.

\addcontentsline{toc}{section}{References}
\newrefcontext[sorting=nyt]
\printbibliography
\end{document}